\documentclass[10pt, twocolumn,superscriptaddress,prx]{revtex4-2}
\usepackage[utf8]{inputenc}
\usepackage[T1]{fontenc}
\usepackage{amsmath}
\usepackage{physics}
\usepackage{amsthm}
\usepackage{amsfonts}
\usepackage{amssymb}
\usepackage{bbm}
\usepackage{xcolor}
\usepackage{booktabs}
\usepackage{tabularx}
\usepackage{graphicx}
\usepackage{placeins}
\usepackage[normalem]{ulem}
\usepackage{cancel}
\usepackage{comment}

\usepackage[colorlinks=true,linkcolor=teal,citecolor=purple]{hyperref}
\usepackage{cleveref}

\usepackage{dsfont}
\newcommand{\id}{\mathds{1}}

\newcommand{\jmax}{j_{\mathrm{max}}}

\newcommand{\spr}{\operatorname{spr}}

\newcommand{\gradingquestion}[1]{\begin{center}\itshape #1\end{center}}

\theoremstyle{plain}

\theoremstyle{definition}

\newcommand{\dx}{\delta x}                % centred state

\usepackage{xcolor}

\usepackage{dsfont}
\newcommand{\T}{\mathcal{T}}

\newcommand{\Rcal}{\mathcal{R}}
\newcommand{\Hcal}{\mathcal{H}}

\newcommand{\E}{\mathbb{E}}

\theoremstyle{definition}

\usepackage{tikz}
\usetikzlibrary{arrows.meta,angles,quotes}

\definecolor{Gcol}{HTML}{7F7F7F}   % grey: task space, grid, guides
\definecolor{Rcol}{HTML}{2C7FB8}   % computational subspace R
\definecolor{Rdrk}{HTML}{1B4F72}   % R outline and labels
\definecolor{Fcol}{HTML}{D95F02}   % target f
\definecolor{Kcol}{HTML}{7570B3}   % highlighted sector H_k
\newcommand{\figpanel}[3]{%
  \begin{minipage}[t]{#1}\vspace{0pt}\raggedright%
  {\small\textbf{(#2)}}\\[-1pt]%
  \includegraphics[width=\linewidth]{#3}%
  \end{minipage}}
\makeatletter
\newcommand{\startsupplement}{%
  \clearpage
  \setcounter{section}{0}\setcounter{figure}{0}\setcounter{table}{0}%
  \setcounter{equation}{0}\counterwithout{equation}{section}%
  \renewcommand{\thesection}{S\arabic{section}}%
  \renewcommand{\theequation}{S\arabic{equation}}%
  \renewcommand{\thefigure}{S\arabic{figure}}%
  \renewcommand{\thetable}{S\arabic{table}}%
  \renewcommand{\theHsection}{S\arabic{section}}%
  \renewcommand{\theHequation}{S\arabic{equation}}%
  \renewcommand{\theHfigure}{S\arabic{figure}}%
  \renewcommand{\theHtable}{S\arabic{table}}%
  \def\@sectioncntformat##1{\csname the##1\endcsname}% drop the word Appendix
}
\makeatother

\newcommand{\vect}[1]{\boldsymbol{#1}}   % generic bold vector
\newcommand{\bx}{\boldsymbol{x}}         % state of the SAS
\newcommand{\bu}{\boldsymbol{u}}         % input sequence
\newcommand{\bphi}{\boldsymbol{\varphi}} % features
\newcommand{\bw}{\boldsymbol{w}}         % readout weights
\newcommand{\bv}{\boldsymbol{v}}         % another vector
\newcommand{\bc}{\boldsymbol{c}}         % correlation vectors
\newcommand{\bb}{\boldsymbol{b}}         % source of the SAS
\newcommand{\bn}{\boldsymbol{n}}         % multi-index
\providecommand{\Nshots}{N_{\mathrm{shots}}}

\begin{document}

\title{%Calculating task-independent learning capacity for quantum reservoir computing \\
%What can a reservoir compute? From quantum dynamics to computational capabilities \\
What can a reservoir compute?\\ Revealing computational structure from quantum dynamics
}

%\gh{I prefer in fact the second one in red as it more clearly distinguishes our work from Dambre. What our framework does through the gradings is really to reveal the computational structure of the reservoir, and we express it in terms of its dynamics.}
%\mj{both are fine for me. We can go with the second}

\author{Maxime Jeanfavre}
\affiliation{Department of Applied Physics, University of Geneva, 1211 Geneva, Switzerland}
\affiliation{Geneva Quantum Centre, University of Geneva, 1211 Geneva, Switzerland}

\author{Danijela Markovi\'{c}}
\affiliation{Laboratoire Albert Fert, CNRS, Thales, Université Paris Saclay}

\author{Géraldine Haack}
\affiliation{Department of Applied Physics, University of Geneva, 1211 Geneva, Switzerland}
\affiliation{Geneva Quantum Centre, University of Geneva, 1211 Geneva, Switzerland}

\date{\today}

\begin{abstract}

Quantum reservoir computing harnesses the dynamics of quantum systems to process temporal information. Beyond task-specific benchmarks, information processing capacities offer a principled characterization of what a reservoir can compute. Yet, their evaluation generally relies on statistical estimates from long trajectories, limiting our understanding of how computational capabilities arise from physical dynamics. Here we develop a framework for deriving the computational capabilities of reservoirs directly and exactly from their dynamics. We introduce \textit{gradings}, partitions of the space of functions of the input sequence into orthogonal sectors sharing a chosen property. Gradings probe, for instance, how far into the past a reservoir reaches, how many input times it combines, and how nonlinear it is. For state-affine systems driven by independent inputs, a class encompassing finite-dimensional quantum reservoirs with classical inputs, we show that capacities and their graded profiles are determined by covariance matrices satisfying Lyapunov equations, to all orders in the input and at all delays, without generating trajectories. Applied to dissipative quantum reservoirs, our framework distinguishes computational regimes invisible to the total capacity, reveals symmetry-imposed limits, and quantifies the impact of restricted observables and shot noise. These results establish a conceptual and mathematical foundation for understanding the intrinsic computational structure of physical reservoirs. They open a route towards elucidating how the laws of physics shape the computational capabilities of dynamical systems and how these capabilities can be engineered from first principles.
\end{abstract}

\maketitle

\section{Introduction}

Physical systems can process information by transforming external inputs through their dynamics, offering an alternative to implementing these transformations on digital hardware \cite{Markovic2020physics,Wright2022,Wanjura2024,LipkaBartosik2024, LipkaBartosik2026, SudermanRubino2026}. A central challenge in physical computing is to understand how the properties of a physical system can be harnessed for computation and learning \cite{Momeni2025}. Reservoir computing provides a particularly simple strategy for processing temporal data: inputs drive a fixed dynamical system, and only a linear readout is trained \cite{Jaeger2001,Maass2002,Tanaka2019}. Because this readout is static and linear, memory of past inputs and nonlinearity must both come from the reservoir dynamics \cite{Jaeger2002,Dambre2012}.
%Physical systems can process information by transforming external inputs through their dynamics, offering an alternative to implementing these transformations on digital hardware~\cite{Markovic2020physics,Wright2022}.  Harnessing this response for machine learning requires both useful computational features and a practical training strategy. Reservoir computing provides such a strategy for temporal data: inputs drive a fixed dynamical system, and only a linear readout is trained~\cite{Jaeger2001,Maass2002,Tanaka2019}. Because this readout is static and linear, memory of the past inputs and nonlinearity must both come from the reservoir dynamics~\cite{Jaeger2002,Dambre2012}.

Quantum reservoir computing (QRC) extends this principle to quantum systems, whose measured observables provide the features used for learning~\cite{Fujii2017,Markovic2020,Mujal2021}. Dissipation, or reset, provides the fading memory that unitary dynamics alone cannot~\cite{Sannia2024}. As only the readout is trained, the central challenge shifts from training to physical design: the input encoding, reservoir dynamics, and measured observables jointly determine which functions of the input sequence can be learned. In the past decade, QRC has attracted considerable interest, supported by universal approximation results showing that, under suitable conditions, families of quantum reservoirs can approximate arbitrarily well broad classes of input--output maps with fading memory~\cite{MartinezPenaOrtega2023,Sannia2024}. QRC has also been demonstrated experimentally, including on superconducting, photonic and neutral-atom platforms~\cite{Carles2026,Senanian2024,Paparelle2026,Kornjaca2024}. Yet reservoir design remains guided by benchmarks on a few selected tasks, such as short-term memory~\cite{Jaeger2002}, nonlinear autoregressive moving-average (NARMA)~\cite{AtiyaParlos2000}, or chaotic time-series prediction~\cite{MackeyGlass1977,Lorenz1963}, and its optimization relies on empirical parameter exploration~\cite{Tariq2026}. These evaluations tell how well a reservoir performs on the chosen tasks, but little about what it can compute in general or which physical mechanisms are responsible for its computational capabilities.

A task-independent alternative was introduced by Dambre et al.~\cite{Dambre2012}. Instead of a few selected tasks, it evaluates the reservoir on a complete orthonormal basis of polynomial functions of the past inputs, scoring each with the same quantity as a benchmark, the capacity, which measures how accurately a linear readout reconstructs a function. The capacities of the basis functions are the information processing capacities (IPCs). Since the basis spans every function of the input sequence, the IPCs characterize the reservoir itself rather than its performance on particular tasks, and their sum, the total capacity, is a measure of expressivity equal to the number of linearly independent features~\cite{Dambre2012}. %However, the IPCs are infinitely many, which is why they are usually summed by polynomial degree~\cite{Kubota2021,MartinezPena2021}. 
While the individual IPCs provide a detailed characterization of the reservoir, their potentially infinite number makes it difficult to extract interpretable information about its computational structure. Grouping capacities by polynomial degree, as commonly done in the literature~\cite{Kubota2021,MartinezPena2021,ChenLIPC2026}, provides one way of addressing this difficulty. More generally, one would like to identify how the total capacity is distributed among classes of functions sharing a computationally meaningful property.

Here, we develop a conceptual and mathematical framework for resolving the computational structure of reservoirs directly from their underlying dynamics. Central to this framework is the notion of a \textit{grading}, an orthogonal decomposition of the function space into sectors in which functions share a chosen property. The capacities of the sectors of a grading form its profile: the grading asks one question about the reservoir, and its profile answers it.
%In the same spirit, we develop a framework that probes specific properties of the reservoir, independently of any task. \sout{Instead of a basis of the function space, we use a partition of this space into orthogonal sectors that share a chosen property, which we call a \emph{grading}} \gh{Rather than focusing on individual basis functions, we consider orthogonal decompositions of the function space into sectors sharing a chosen property, which we call \textit{gradings}.}. A grading can thus be seen as a coarse-grained version of the IPCs. The capacities of the sectors of a grading form its \emph{profile}: the grading asks one question about the reservoir, and its profile answers it.
Summing the IPCs by the polynomial degree corresponds to one grading, which asks how nonlinear the reservoir is. We introduce two other gradings, which ask how far into the past the reservoir reaches and how many input times it combines. These three gradings are only examples of computational properties that can be probed within our framework, and they illustrate the generality of the concept. The challenge is then to determine the capacities of entire sectors of function space. %as it may involve infinitely many individual IPCs.

In practice, individual capacities are generally estimated statistically from long simulated or measured trajectories, with one regression per target function. Recent work has addressed the limitations of such estimators and developed data-efficient methods for the experimental characterization of physical computing systems \cite{Saito2025,RamachandranMassar2026,Kotoku2026,Benavoli2026}. These approaches are particularly valuable when the underlying dynamics are not fully known. Krylov-based measures also give a trajectory-free proxy of the total capacity~\cite{Cindrak2025Krylov,Cindrak2025Observability}. However, even with accurate estimates of individual capacities, the characterization of entire sectors generally requires truncating sums over infinitely many target functions.
%In practice, individual capacities are generally estimated statistically from long simulated or measured trajectories, with one regression per target function. The characterization of entire sectors thus requires truncating the sum over their constituent functions.} \sout{Of course, these partitions are of practical use only if they can be efficiently computed. Recent works have addressed the limitations of such estimators and developed data-efficient methods for the experimental characterization of physical computing systems \cite{Saito2025,RamachandranMassar2026,Kotoku2026,Benavoli2026}. These approaches are particularly valuable when the underlying dynamics are not fully known.} 
%State-of-the-art practice consists in statistically estimating capacities from long simulated or measured trajectories, with one regression per target function; the finite trajectory length biases each estimate~\cite{Saito2025}, and reliable estimation has become a research topic of its own~\cite{RamachandranMassar2026,Kotoku2026,Benavoli2026}. 
Existing analytical results remain tied to a specific architecture or class of dynamics~\cite{Gonon2020,Grigoryeva2015,Soh2026,Nokkala2026,Schutte2025,ZhangSNAP2026,ZhangYin2026}, to low orders in the input~\cite{CaoGong2026}, to Volterra kernels rather than capacities~\cite{Hu2024NISQRC,WerlangValente2026}, to a particular family of targets~\cite{CaoXiaLi2026}, or to large reservoirs with Haar-random internal dynamics~\cite{Wang2026}. %\gh{What remains missing is a general framework for deriving the computational structure of reservoirs directly from their underlying dynamics.}
These limitations motivate a description that resolves computational capability directly from the dynamics, which we provide under mild assumptions.

To develop such a general framework, we exploit a mathematical structure common to finite-dimensional quantum reservoirs driven by classical inputs. Their discrete dynamics are described by a quantum channel that depends on the input at every time step. Martínez-Peña and Ortega established that these dynamics admit an exact representation as a state-affine system (SAS): written in a basis of observables, the reservoir state obeys an affine recursion whose coefficients depend on the input~\cite{MartinezPenaOrtega2023, MartinezPenaOrtega2025}. Our derivation relies on this state-affine structure rather than on the quantum nature of the dynamics and therefore applies to classical reservoirs admitting the same representation. We consider independent and identically distributed inputs, excluding temporal correlations in the drive as a source of memory, and a restarting protocol, in which measurement back-action plays no role~\cite{Mujal2023}. Instead of the uniform contraction usually assumed~\cite{Grigoryeva2018,ChenNurdin2019,MartinezPenaOrtega2023}, we prove that we only require a weaker stability condition.

Under those assumptions, our central result expresses every capacity, including the graded capacities introduced to assess specific properties of the reservoir, through covariance matrices of the features. We demonstrate that these covariance matrices are the solutions of Lyapunov-type equations, for a broad class of gradings. These equations yield capacities and their profiles directly from the dynamics, to all orders in the input and at all delays, without generating reservoir trajectories or fitting separate regressions for each target. %They thus provide an analytical relation between the physical space, where the system, its parameters, the input encoding and the measured observables are defined, and the computational space of functions of the input sequence.
These equations thus provide an analytical description of how the physical space, where the system, its parameters, the input encoding and the measured observables are defined, maps onto the computational space of functions of the input sequence. This description constitutes a starting point for the inverse problem of engineering physical dynamics to realize desired computational properties. Normalized by the total capacity, each profile defines a distribution, whose moments are also exactly computable from Lyapunov equations. 

We apply and illustrate this framework on two paradigmatic quantum reservoir computers, a dissipative Ising reservoir~\cite{Sannia2024}, and a state-reset reservoir~\cite{Fujii2017}. We first validate the covariance-based closed forms for the capacities  against trajectory-based estimates. We then characterize a reference reservoir through its profiles, and show how they reveal changes in its computational capabilities as control parameters vary, while the total capacity stays fixed. Varying control parameters amounts to considering different reservoirs, allowing us to exploit our framework to conduct insightful comparisons and discussions. We also show that symmetries within the reservoir, for instance the exchange of the qubits in a symmetric two-qubit reservoir, bind the total capacity, providing further mathematical insights about how much a reservoir can compute. Finally, we show that our framework allows us to account for experimentally motivated limitations~\cite{Hu2023,Polloreno2025,Li2026,KimBangKim2026}, such as a finite number of observables and shot noise in the readout process. Again, we illustrate these results with a dissipative Ising network. %\gh{Although our motivation and applications concern quantum reservoir computing, the mathematical framework developed here does not rely on the quantum nature of the reservoir.}

The paper is organized as follows. Section~\ref{sec:capacities} introduces graded capacities as key tools for assessing the performance of a reservoir in a task-independent way and expresses them through closed forms involving covariance matrices of the features. Section~\ref{sec:computation} obtains these matrices from the dynamics of state-affine systems, as solutions of Lyapunov-type equations. Section~\ref{sec:applications} applies the framework to the dissipative Ising reservoir, Sec.~\ref{sec:readout} treats restricted and noisy readouts, and Sec.~\ref{sec:discussion} concludes.

\section{%Capacities in terms of covariance matrices of reservoir observables 
How to characterize a reservoir in a task-independent way ? }
\label{sec:capacities}

%\sout{A reservoir is usually assessed on a task of reconstructing a target function $f$ of the input sequence from a linear readout trained on the measured features, and the resulting reconstruction error. Such a benchmark characterizes the reservoir together with the task: two reservoirs that agree on one benchmark may disagree on the next, and no finite list of benchmarks settles the comparison. A characterization of the reservoir alone should \emph{predict} the performance on any task without returning to the reservoir, and \emph{describe} the reservoir in an unambiguous manner how far into the past it remembers, whether it combines several input times, and how nonlinear the functions it produces are. The first requirement needs a single object, the subspace of task space that the reservoir produces exactly (Sec.~\ref{sec:one_task}); the second follows from how this subspace is spread across families of tasks (Sec.~\ref{sec:graded}); and both come down to covariance matrices of the reservoir observables (Sec.~\ref{sec:covariances}), the form in which Sec.~\ref{sec:computation} computes them.}

\subsection{Definitions}\label{sec:definitions}

We start by recalling basic definitions and notations to fix the framework and validity of our results derived hereafter. \\

We consider a reservoir, quantum or classical, whose state at time $t$ is $\rho_t$. At each time step, a scalar input $u_t$ is injected and drives the state from $\rho_t$ to $\rho_{t+1}$. The state at time $t$ thus depends in general on its initial condition and on the past inputs $\bu_t:=(u_{t-1},u_{t-2},\dots)$. However, assuming the echo-state and fading-memory properties~\cite{Jaeger2001,BoydChua1985,GrigoryevaOrtega2018}, the state no longer depends on its initial condition and its time dependence only comes from the input sequence:
\begin{equation}
\rho_t=\rho(\bu_t).
\end{equation}
We note that the map $\bu_t\mapsto\rho(\bu_t)$ is the same at every time step. In the language of reservoir computing theory, it is the functional associated with the causal, time-invariant filter defined by the reservoir~\cite{GrigoryevaOrtega2018,GononOrtega2020}.

%\sout{We assume that the reservoir satisfies the echo-state and fading-memory properties~\cite{Jaeger2001,BoydChua1985,GrigoryevaOrtega2018}. After a washout period, or ideally, after an infinite sequence of inputs, the state no longer depends on its initial condition \gh{and} its only time dependence comes from the input sequence.}\\

Throughout this work, we assume independent and identically distributed (i.i.d.) inputs, characterized by their probability distribution or input law, labeled by $\mu$. The input sequence $\bu_t$ then has the same law at every time step, and so does the state $\rho(\bu_t)$. Nothing below depends on the observation time $t$, corresponding to the %\sout{which we therefore omit. We call this the 
\emph{stationary regime}. For the sake of simplification, we  therefore introduce the notation
\begin{equation}
\bu=(u_{-1},u_{-2},\dots) \quad \text{with} \quad u_{-j}\equiv u_{t-j},
\end{equation}
with $u_{-j}$ corresponding to the input received $j$ steps before the observation. The corresponding state $\rho_t \equiv \rho$ is also stationary. It is a time-invariant function of the input sequence, not a fixed point of the dynamics.\\

The input law $\mu$ fixes the function space. The latter corresponds to the space of centered square-integrable functions of the input sequence $\bu$, which we denote $\Hcal$:
\begin{equation}
\Hcal:=L_0^2\big(\mu^{\otimes\mathbb N}\big)\quad \text{with} \quad \dim{\mathcal{H}}=\infty.
\end{equation}
Here the subindex $0$ denotes the centered property of the functions $f\in \Hcal$. Restricting to centered functions is without loss of generality, since the bias of the readout absorbs the mean of any target (App.~\ref{app:centring}). $\Hcal$ is a Hilbert space with the inner product of $L^2\big(\mu^{\otimes\mathbb N}\big)$, defined for two functions $f,g$ as
\begin{equation}
    \langle f,g\rangle_{L^2}:=\E_{\bu}[fg],
    \label{eq:inner-product}
\end{equation}
where $\E_{\bu}$ denotes the average over the whole input sequence $\bu$. This also defines the norm $\|f\|^2:=\|f\|_{L^2}^2=\E_{\bu}[f^2]=\mathrm{Var}(f)$. For an input law $\mu$ that is compactly supported or has a finite exponential moment, there exists a basis of $L^2(\mu)$ formed by a set of orthonormal polynomials $\{P_n\}_{n\ge0}$, with $P_0=1$ ~\cite{Ernst2012}. Well-known examples are for instance the Legendre polynomial basis for uniform inputs and the Hermite polynomial basis for Gaussian inputs. Since the inputs are independent, the products of these polynomials over the past inputs, 
\begin{equation}
P_{\bn}(\bu)=\prod_{j\ge1}P_{n_j}(u_{-j}),
\end{equation}
form an orthonormal basis of $L^2(\mu^{\otimes\mathbb N})$, known as the polynomial chaos basis~\cite{Wiener1938,CameronMartin1947,Ernst2012}. For compactness, we have introduced $\bn=(n_1,n_2,\dots)$, the multi-indices with finitely many nonzero entries. We note that the polynomial chaos basis of $\Hcal$ is given by $\{P_{\bn}\}_{\bn\neq\mathbf 0}$, since $P_{\mathbf 0}=1$ is a constant and is therefore not in $\Hcal$.

\noindent Any function $f\in \Hcal$ can then be written as
\begin{equation}
\begin{aligned}
f(\bu) &= \sum_{\bn} f_{\bn} P_{\bn}(\bu)\\
&= \sum_{n_1=0}^\infty \sum_{n_2=0}^\infty \cdots\, f_{\bn}\, P_{n_1}(u_{-1})\, P_{n_2}(u_{-2}) \cdots,
\end{aligned}
\label{eq:poly_expansion}
\end{equation}
with $f_{\bn} = \langle f, P_{\bn} \rangle$ the coefficients of the decomposition, the sums running over the multi-indices with finitely many nonzero entries and the term $\bn=\mathbf 0$ vanishes since $f$ is centered. Each input $u_{-j}$ is associated with a given polynomial $P_{n_j}(u_{-j})$ of degree $n_j$. \\

For a target function $f(\bu) \in \Hcal$, its reconstruction $\hat{f}(\bu)$ by the reservoir is a linear combination of $m$ features denoted by the vector $\bphi(\bu) = (\varphi_1(\bu), \dots,\varphi_m(\bu))^\top$: 
\begin{equation}
\label{eq:f_reconst}
\hat{f}(\bu) = \bw_f^\top \bphi(\bu).
\end{equation}
Here, $\bw_f \in\mathbb R^m$ are the readout weights that minimize the mean square error, introduced below in Eq.~\eqref{eq:NMSE}. %\mj{In the reservoir computing literature, a task specifies both an input process and a target. Since the input law $\mu$ is fixed throughout, a task is here fully specified by its target $f\in\Hcal$, and we speak of targets, and more generally of functions of the input sequence, rather than of tasks.} %
%The readout is trained on $m$ features extracted from the state. In the stationary regime, they are square-integrable functions of the input sequence. 
Without loss of generality, we assume in the rest of this work centered features $\bphi(\bu)\in\mathbb R^m$. Indeed, as shown in App.~\ref{app:centring}, an affine readout of uncentered features is equivalent to a linear readout of centered ones. \\

With the previous definitions, we can now define the reservoir subspace. The features $\varphi_a$, components of $\bphi = (\varphi_1, \dots,\varphi_m)^\top$, are elements of $\Hcal$, and so is any linear combination of them. They span the \textit{reservoir subspace}
\begin{equation}
  \Rcal :=\mathrm{span}\{\varphi_a\}_{a=1}^m\subset\Hcal\quad \text{with} \quad
  \dim\Rcal := R \le m .
  \label{eq:Rspace}
\end{equation}
Its dimension $R$ is equal to the number of features $m$ if and only if all features are linearly independent. We emphasize that the reservoir subspace $\mathcal R$ contains all the functions $\hat{f}$ that the reservoir can reconstruct through a linear readout. It is fixed by the reservoir and the input law $\mu$, independently of any target $f$.\\

Following established practice and literature, the performance of a given reservoir on a target $f$ is characterized via the capacity introduced in Ref.~\cite{Dambre2012},
\begin{equation}
C(f):=1-\mathrm{NMSE}(f)\in[0,1],
\end{equation}
with the normalized mean square error defined as
\begin{equation}
  \mathrm{NMSE}(f)=\min_{\bw}\frac{\E_{\bu}\big[(f-\bw^\top \bphi)^2\big]}{\|f\|^2}.
  \label{eq:NMSE}
\end{equation}
The minimization is performed over the readout weights $\bw$, which corresponds to the training of the readout; its minimizer is $\bw_f$, see Eq.~\eqref{eq:f_reconst}.

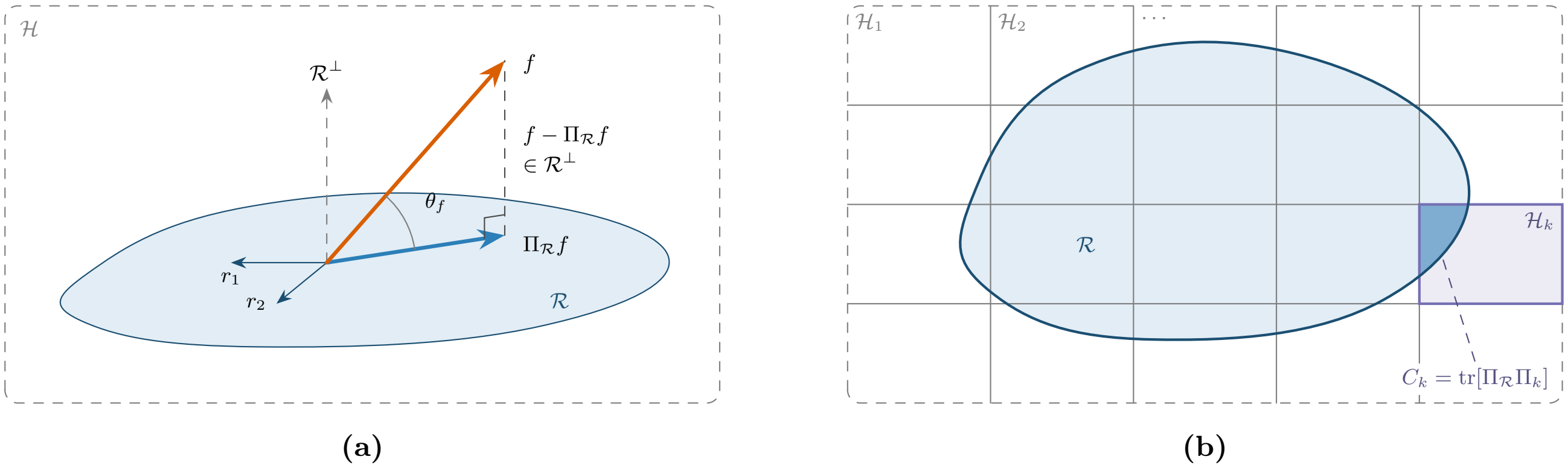
\begin{figure*}[t]
\centering
% Shape of the computational subspace, shared by both panels
\def\Rblob{plot[smooth cycle,tension=0.75] coordinates
    {(1.575,2.6) (2.925,4.2) (5.625,4.4) (7.7625,3.0) (6.75,1.3) (3.825,0.8) (1.8,1.4)}}
\begin{minipage}[t]{0.485\textwidth}
\centering
\begin{tikzpicture}[>=Stealth,line cap=round,scale=0.75,
                    baseline=(current bounding box.south),
                    every node/.style={transform shape}]
  \useasboundingbox (-0.7,-0.9) rectangle (9.74,4.9);
  \coordinate (O) at (4.0,1.15);
  \coordinate (P) at (6.6,1.55);
  \coordinate (F) at (6.6,4.10);

  \draw[Gcol,dashed,rounded corners=4pt] (-0.7,-0.9) rectangle (9.74,4.9);
  \node[Gcol,anchor=north west] at (-0.6,4.8) {$\Hcal$};

  % same blob as in (b), flattened and slanted to read as a plane in perspective
  \begin{scope}[shift={(4.6,1.0)},xslant=0.5,xscale=1.35,yscale=0.6,shift={(-4.6,-2.6)}]
    \fill[Rcol,opacity=0.14] \Rblob;
    \draw[Rdrk,thin] \Rblob;
  \end{scope}
  \node[Rdrk,anchor=center] at (7.4,0.60) {$\Rcal$};

  \draw[->,Gcol,thin,dashed] (O) -- (4.0,3.70) node[above,black] {$\Rcal^{\perp}$};

  \draw[Rdrk,thin,->] (O) -- (2.60,1.15)
        node[anchor=north,black,inner sep=4pt] {$r_1$};
  \draw[Rdrk,thin,->] (O) -- (3.265,0.549)
        node[anchor=east,black,inner sep=4pt] {$r_2$};

  \draw[dashed,Gcol!60!black,thin] (P) -- (F);

  \draw[Rcol,very thick,->] (O) -- (P);
  \draw[Fcol,very thick,->] (O) -- (F);

  \node[anchor=west] at (6.75,4.05) {$f$};
  \node[anchor=west] at (6.75,1.40) {$\Pi_{\Rcal}f$};
  \node[anchor=west,align=left] at (6.75,2.80)
       {$f-\Pi_{\Rcal}f$\\[2pt] $\in\Rcal^{\perp}$};

  \pic[draw,Gcol,angle radius=1.3cm,angle eccentricity=1.40,
       "$\theta_f$"{black}] {angle=P--O--F};
  \pic[draw,Gcol!60!black,angle radius=0.3cm] {right angle=O--P--F};
\end{tikzpicture}\\[6pt]
\textbf{(a)}
\end{minipage}%
\hfill
\begin{minipage}[t]{0.485\textwidth}
\centering

\begin{tikzpicture}[>=Stealth,line cap=round,scale=0.87,
                    baseline=(current bounding box.south),
                    every node/.style={scale=0.75}]
  \useasboundingbox (0,0) rectangle (9,5);

  \def\Kcell{(7.2,1.25) rectangle (9,2.5)}

  \fill[Rcol,opacity=0.14] \Rblob;
  \fill[Kcol,opacity=0.13] \Kcell;

  \begin{scope}
    \clip \Kcell;
    \fill[Rcol,opacity=0.5] \Rblob;
  \end{scope}

  \foreach \x in {1.8,3.6,5.4,7.2} \draw[Gcol,thin] (\x,0) -- (\x,5);
  \foreach \y in {1.25,2.5,3.75}   \draw[Gcol,thin] (0,\y) -- (9,\y);
  \draw[Gcol,dashed,rounded corners=4pt] (0,0) rectangle (9,5);
  \draw[Kcol,thick] \Kcell;

  \draw[Rdrk,thick] \Rblob;

  \node[Gcol,anchor=north west,inner sep=3pt] at (0,5)   {$\Hcal_1$};
  \node[Gcol,anchor=north west,inner sep=3pt] at (1.8,5) {$\Hcal_2$};
  \node[Gcol,anchor=north west,inner sep=3pt] at (3.6,5) {$\cdots$};
  \node[Kcol!70!black,anchor=north east,inner sep=3pt] at (9,2.5) {$\Hcal_k$};

  \node[Rdrk,anchor=center] at (3.0,2.0) {$\Rcal$};

  \node[Kcol!70!black,anchor=south east,fill=white,inner sep=2pt] (ck) at (8.9,0.1)
        {$C_k=\tr[\Pi_{\Rcal}\Pi_k]$};
  \draw[Kcol!70!black,thin,dashed] (7.5,1.8) -- (ck.north);
\end{tikzpicture}\\[6pt]
\textbf{(b)}
\end{minipage}
\caption{Geometry of the capacities in the function space $\Hcal$.
(a)~The trained readout is the orthogonal projection $\Pi_\Rcal f$ of the target $f$ on the reservoir subspace $\Rcal$; the capacity is $C(f)=\cos^2\theta_f$.
(b)~A grading partitions the function space $\Hcal$ into orthogonal sectors $\Hcal_k$. The graded capacity $C_k=\tr[\Pi_\Rcal\Pi_k]$ measures the overlap between the reservoir subspace $\Rcal$ and the sector $\Hcal_k$.}
\label{fig:geometry}
\end{figure*}

\subsection{Geometric interpretation of the capacity}
\label{sec:one_task}
The capacity associated with a target $f$ admits a geometric interpretation, introduced in the Supplementary Material of Ref.~\cite{Dambre2012}. The argument goes as follows. From the definition $\E_{\bu}[(f-\bw^\top \bphi)^2]=\|f-\bw^\top \bphi\|^2$, the least-squares training of $\bw$ amounts to selecting the element of $\Rcal$ closest to $f$, that is, the orthogonal projection of $f$ onto $\mathcal R$, denoted $\hat{f}$. This can be formally written in terms of the projector $\Pi_{\Rcal}$ as $\hat{f}= \bw_f^\top \bphi= \Pi_{\Rcal} f$, see App.~\ref{app:projection} for the detailed derivation. The capacity $C(f)$ can then be expressed as
\begin{equation}
  C(f)=\frac{\|\Pi_{\mathcal R}f\|^2}{\|f\|^2} =\cos^2\theta_f ,
  \label{eq:angle}
\end{equation}
where, for $f\neq0$, $\theta_f\in[0,\pi/2]$ is the angle between $f$ and the subspace $\mathcal R$, with $\theta_f=\pi/2$ when $\Pi_{\mathcal{R}} f=0$. Thus, the capacity measures the fraction of the target's squared norm captured by the reservoir subspace. In other words, the capacity of $f$ is a measure of the alignment between $\Rcal$ and $f$, as illustrated in Fig.~\ref{fig:geometry}(a). \\

Following this geometric interpretation, it becomes intuitive that a target $f$ that fully belongs to the reservoir subspace, $f \in \Rcal$, can be exactly reconstructed ($\Pi_\mathcal{R}f = f$ corresponding to $C(f)=1$), while a target orthogonal to $\mathcal R$ ($\Pi_{\mathcal{R}} f=0$) remains invisible to the reservoir (corresponding to $C(f)=0$). The trace of the projector is the dimension of the reservoir subspace,
\begin{equation}
R = \dim\Rcal=\tr[\Pi_\Rcal] \leq m,
\label{eq:C_proj}
\end{equation}
which corresponds to the \emph{total capacity} introduced in Refs.~\cite{Dambre2012,Kubota2021,Hu2023}. %, defined there as the sum of the capacities over a complete orthonormal set of tasks (Sec.~\ref{sec:graded}).
%\sout{which is the \emph{total capacity} of Refs.~\cite{Dambre2012,Kubota2021,Hu2023}, defined there as the sum of the capacities over a complete orthonormal set of tasks (Sec.~\ref{sec:graded}).}

The projector $\Pi_{\Rcal}$ is thus a complete and task-independent characterization of the overall performance of the reservoir. It possesses the full predictive power: the capacity of any target $f$ follows from it. In practice, however, it is not a usable object. It is an operator on the infinite-dimensional space $\Hcal$, which cannot be computed exactly without truncation.
Furthermore, its trace $\tr[\Pi_\Rcal]$ counts how many independent functions the reservoir computes, but does not tell us which. In particular, the dimension $R$ provides no information on specific properties of the reservoir, such as its memory or nonlinearity. This lack of interpretability motivates the introduction of \textit{graded capacities}. The full information contained in the projector $\Pi_\Rcal$ is too rich to be read, and its trace too coarse to characterize in a useful way the reservoir. The graded capacities introduced below lie between these two extremes.

\subsection{Gradings and graded capacities}
\label{sec:graded}

\subsubsection{Definition}

To resolve the total capacity into interpretable information, we assume a partition of the function space $\Hcal$ into orthogonal subspaces $\Hcal_k$ as illustrated in Fig.~\ref{fig:geometry}(b):
\begin{equation}
  \Hcal=\bigoplus_k\Hcal_k ,
  \label{eq:partition}
\end{equation}
with the associated projectors $\Pi_k$ satisfying
\begin{equation}
     \sum_k\Pi_k=\id .
\end{equation}

\noindent We call such a decomposition a \emph{grading}: it sorts functions according to one property, and is defined independently of the reservoir. An example is the grouping by polynomial degree, familiar from the IPC framework~\cite{Dambre2012,Kubota2021}. For the IPC, each basis function $P_{\bn}$ is assigned with its own capacity and the capacities of a given degree are summed afterwards. \\

Here, in contrast to IPC, we treat each sector as an object in its own right, and define its \emph{graded capacity}, which extends the capacity of a single function to a sector $\Hcal_k$. This graded capacity can be written as the sum of the capacities over an orthonormal basis $\{e_{k,\alpha}\}_\alpha$ of a given sector $\Hcal_k$, as well as in terms of the projector $\Pi_\Rcal$ \cite[Suppl.~Mat.]{Dambre2012},
\begin{equation}
  C_k:=\sum_\alpha C(e_{k,\alpha})=\tr[\Pi_\Rcal\Pi_k].
  \label{eq:Ck_def}
\end{equation}
The graded capacity measures the overlap between the sector $\Hcal_k$ and the reservoir subspace. For a single sector, we have $\Hcal_k=\Hcal$ characterized by the total capacity, $\tr[\Pi_\Rcal]=R$. \\

\noindent Since $\sum_k\Pi_k=\id$, a grading distributes the total capacity among its sectors,
\begin{equation}
    \sum_k C_k = R.
    \label{eq:sumrule}
\end{equation}

%An example of grading (or partition) is given by the grouping in terms of the polynomial degree, familiar to the IPC framework \cite{Dambre2012}. Here, we generalize this approach: each grading allows us to probe a property of the reservoir. Following Eq.~\eqref{eq:C_proj}, we define the graded capacity $C_k$ as:
%\begin{equation}
%  C_k:=\tr[\Pi_{\Rcal}\Pi_k].
     % =\sum_\alpha C(e_{k,\alpha}),
%  \label{eq:Ck_def}
%\end{equation}
%This graded capacity $C_k$ is defined independently of the task $f$ and describes how the reservoir distributes its total capacity $C$ among the sectors $k$.Due to the orthogonal partitioning of $\Hcal$ into $k$ sectors, the $C_k$ capacities satisfy:
%\begin{equation}
%    \sum_k C_k = C = R \leq m.
%\end{equation}

\noindent Conceptually, a grading asks one question about the reservoir, and its \emph{profile} $\{C_k\}_k$ answers it by localizing $\Rcal$ in function space along the probed property. In Fig.~\ref{fig:geometry}(b), $\Rcal$ is drawn as a blob extending over several sectors, and $C_k$ measures its overlap with the sector $\Hcal_k$: a large $C_k$ means that a substantial part of $\Rcal$ lies in this sector. Once a grading is chosen, its sectors depend only on the input law, so that the profiles of different reservoirs, or of one reservoir at different parameters, can be compared directly. Below, we explain how to mathematically construct such gradings probing specific properties of the reservoir.

\subsubsection{How to construct the gradings from the polynomial chaos basis}
\label{sec:gradings-basis}

All the gradings considered in this work can be built on the polynomial chaos basis. Such a grading is specified by a \emph{condition} $\ell$, which selects the multi-indices $\bn$ satisfying the property associated with the sector $k$:
\begin{equation}
  \Pi_kP_{\bn}=\begin{cases}
    P_{\bn} & \text{if } \ell(\bn)=k,\\
    0 & \text{otherwise.}
  \end{cases}
  \label{eq:Pik-Pn}
\end{equation}
The condition $\ell(\bn)=k$ therefore defines the partition in Eq.~\eqref{eq:partition}: the sector $\Hcal_k$ is spanned by the basis elements $P_{\bn}$ such that $\ell(\bn)=k$: % by the basis tasks of label $k$,
\begin{equation}
  \Hcal_k=\mathrm{span}\{P_{\bn} \, \vert \, \ell(\bn)=k\},
  \label{eq:sector-basis}
\end{equation}
and the sectors $\{\Hcal_k\}_{k\ge1}$ form the partition of Eq.~\eqref{eq:partition}.
%\sout{Since the basis tasks are orthonormal and each of them has exactly one label, the sectors are mutually orthogonal and together span $\Hcal$.} 
\\

\noindent The mathematical expression of the projector $\Pi_k$ is obtained by exploiting the expression of an arbitrary function in the polynomial chaos basis, see Eq.~\eqref{eq:poly_expansion}. By linearity and Eq.~\eqref{eq:Pik-Pn}, only the terms satisfying $\ell(\bn)=k$ survive and we get,
  \begin{equation}
    \begin{aligned}
      \Pi_kf&=\sum_{\bn}f_{\bn}\,\Pi_kP_{\bn}
             =\sum_{\bn\vert\ell(\bn)=k}f_{\bn}\,P_{\bn}\\
            &=\sum_{\bn\vert\ell(\bn)=k}\langle P_{\bn},f\rangle\,P_{\bn}.
    \end{aligned}
    \label{eq:Pik-f}
  \end{equation}
Since this holds for every $f\in\Hcal$, we obtain the definition of the projector onto a sector $k$ in terms of the $P_{\bn}$:
\begin{equation}
  \Pi_k=\sum_{\bn\vert\ell(\bn)=k}P_{\bn}\,\langle P_{\bn},\cdot\,\rangle .
  \label{eq:Pik-basis}
\end{equation}
We now provide few paradigmatic examples of gradings that we make explicit and then illustrate with specific examples of reservoir computing in the following sections.

\subsection{Examples of gradings for characterizing a reservoir}\label{sec:gradings}

\subsubsection{Polynomial chaos basis and IPCs}

The first and simplest example of gradings is the finest one: the partition of $\Hcal$ into one-dimensional sectors $\Hcal_{\bn}$, one for each basis function $P_{\bn}$ of the polynomial chaos basis,
\begin{equation}
\Hcal_{\bn}=\mathrm{span}\{P_{\bn}\},\qquad C_{\bn}:=\tr[\Pi_\Rcal\Pi_{\bn}]=C(P_{\bn}).
  \label{eq:finest}
\end{equation}
This grading underlies the standard information processing capacities (IPCs) of Ref.~\cite{Dambre2012}. The graded capacity of each sector is then the capacity of a single basis function, and the sum rule, Eq.~\eqref{eq:sumrule}, reduces to the well kown result of Ref.~\cite{Dambre2012} that the IPCs add up to the total capacity, $\sum_{\bn\neq\mathbf 0}C_{\bn}=R$.

%The first and simplest example of gradings is the finest one: the partition of $\Hcal$ into one-dimensional sectors corresponding to each vector of the polynomial chaos basis $P_{\bn}$. This grading underlies the standard information processing capacities (IPCs) of Ref.~\cite{Dambre2012}. Indeed, the IPCs are then the capacities of the individual polynomial basis functions of $\Hcal$\mj{, and the sum rule, Eq.~\eqref{eq:sumrule}, reduces to the result of Ref.~\cite{Dambre2012} that they add up to the total capacity, $\sum_{\bn\neq\mathbf 0}C(P_{\bn})=R$}. \sout{Coarser gradings add them up: sorting the basis functions by polynomial degree and summing the IPCs of each degree gives \mj{the degree profile, the standard summary of IPC studies}~\cite{Dambre2012,Kubota2021,MartinezPena2021}.}

%where each IPC is estimated separately from trajectories. Section~\ref{sec:computation} computes $C_k$ for a broad class of gradings without enumerating a single task.} \gh{In the following, we provide three examples of gradings, which we show to be particularly useful for characterizing a given reservoir and its ability to achieve certain tasks.}
We now introduce three coarser gradings, which probe complementary properties of the reservoir. For each of them, we give the condition $\ell(\bn)=k$, from which the sectors $\Hcal_k$ follow by Eq.~\eqref{eq:sector-basis}.

%\begin{enumerate}
%\item[i)] its memory (or delay) through the label $J$ of the oldest input entering the features the reservoir produces;
%\item[ii)] its ability to combine information from multiple inputs through the label $s$ (multi-time order);
%\item[iii)] its nonlinearity through the polynomial degree of the features it produces labeled $d$.
%\end{enumerate}

\subsubsection{A grading corresponding to the delay $J$}

\noindent The delay grading sorts functions according to the maximum delay (i.e., their oldest input) they depend on, which we denote by $J$. This grading therefore characterizes the reservoir according to the question:
\gradingquestion{How far into the past does the reservoir reach?}

\noindent To build the expression of the condition $\ell_J(\bn)=J$, we first introduce the function returning the position of the oldest input of a basis function $P_{\bn}$,
\begin{equation}
  \jmax(\bn):=\max\{j\,\vert\,n_j\neq0\},
\end{equation}
and the condition of the delay grading is simply
\begin{equation}
    J=\ell_J(\bn):=\jmax(\bn).
    \label{eq:label-J}
\end{equation}
The sectors $\Hcal_J$ are then defined by Eq.~\eqref{eq:sector-basis}, i.e., $\Hcal_J$ is the span of all basis functions $P_{\bn}$ satisfying $\ell_J(\bn)=J$. As an example, the sector $\Hcal_{J=1}$ contains the functions depending on the most recent input $u_{-1}$ alone; $\Hcal_{J=2}$ contains the functions depending on $u_{-1}$ and $u_{-2}$ and that are orthogonal to all functions in $\Hcal_{J=1}$. The corresponding graded capacity, $C_J$, thus measures the capacity allocated to functions whose oldest input is $u_{-J}$.

\subsubsection{A grading corresponding to multi-time order $S$}

The multi-time order grading $S$ sorts functions according to how many past inputs they combine. It characterizes the reservoir according to the question:
\gradingquestion{How many input times does the reservoir combine?}
The multi-time order of a basis function $P_{\bn}$ is the number of its active inputs, and the condition $\ell_S(\bn)=S$ of the multi-time order grading is %\sout{condition \mj{$\ell_S(\bn)=S$} therefore selects the multi-indices $\bn$ with $S$ active inputs:} 
\begin{equation}
    S = \ell_S(\bn) := \text{card} \{j \vert n_j\neq 0\}.
    \label{eq:label-S}
\end{equation}
For instance, $P_1(u_{-1})+P_1(u_{-2})$ is a sum of two single-input functions and lies in $\Hcal_{S=1}$, whereas $P_1(u_{-1})P_1(u_{-2})$ lies in $\Hcal_{S=2}$. The associated graded capacity is noted $C_S$. 

%The \gh{graded} capacity $C_S$ thus answers to: \gradingquestion{How many input times does the reservoir combine?}

\subsubsection{A grading corresponding to the total polynomial degree $D$}

The degree grading $D$ sorts functions according to their total polynomial degree. It characterizes the reservoir according to the question:
\gradingquestion{How nonlinear is the reservoir?}
The condition $\ell_D(\bn)=D$ of the degree grading selects all multi-indices for which the sum of the degrees of the polynomials with active inputs is equal to $D$,
\begin{equation}
  D = \ell_D(\bn):=\sum_j n_j .
  \label{eq:label-D}
\end{equation}
For instance, $P_2(u_{-1})$ and $P_1(u_{-1})P_1(u_{-2})$ both lie in $\Hcal_{D=2}$. The associated graded capacity is denoted $C_D$. Unlike the delay $J$ and the multi-time order $S$, the degree needs the polynomial basis to be defined.\\

Let us emphasize two remarks with respect to state-of-the-art. First, the degree grading is the standard grouping in the literature, obtained by summing the individual IPCs of each degree~\cite{Dambre2012,Kubota2021,MartinezPena2023}. Second, the memory--nonlinearity trade-off~\cite{Dambre2012,Inubushi2017,Cindrak2026} is just an instance of the trade-off imposed by the sum rule~\eqref{eq:sumrule} between the sectors of a grading. In this trade-off, memory is understood as the linear memory capacity~\cite{Jaeger2002}, that is, the capacity of the sector $D=1$, $C_{D=1}=\sum_{j\ge1}C\big(P_1(u_{-j})\big)$. The sum rule of the degree grading then directly gives $C_{D=1}=R-\sum_{D\ge2}C_D$~\cite{Koster2020,Goldmann2020}. This trade-off is therefore mathematically exact. In practice, the individual capacities are statistically estimated from finite trajectories, and are therefore biased and truncated in delay and degree, so that the trade-off holds only approximately~\cite{Dambre2012,Saito2025}.
\\

The three gradings probe different properties of the same subspace $\Rcal$. They are complementary but not independent: a basis function never combines more input times than its delay or its degree, $\ell_S\le\ell_J$ and $\ell_S\le\ell_D$. These three gradings are those we find most informative, but they do not constitute an exhaustive list. Any other partition of $\Hcal$ defines a grading, corresponding to a property of the reservoir that can be probed.

\subsection{Graded capacities as a probability distribution}
\label{sec:moments}

Since each grading partitions $\Hcal$, the graded capacities obey the sum rule $\sum_kC_k=R$. It does not measure independent abilities, but how the reservoir allocates a fixed budget $R$ among the sectors $k$, so that the capacity gained in one sector is lost in the others. We can therefore define a probability distribution $p_k$ defined as
\begin{equation}
    p_k = C_k / R,
\end{equation}
satisfying $\sum_k p_k =1$. With explicit examples discussed below, we show that this probability distribution can be exploited to define the grading moments (average, variance, etc...), facilitating the comparison of reservoirs. The moments of order $q$ of a grading are then defined as
\begin{equation}\label{eq:grading-moments}
    \langle k^q \rangle = \frac{1}{R} \sum_k k^q C_k,
\end{equation}
the average corresponding to $q=1$ and the second moment to $q=2$, from which follows the variance $\sigma_k^2=\langle k^2\rangle-\langle k\rangle^2$.

%\sout{
%\noindent For a feature of the reservoir characterized by its finite-dimensional vector $\bn = (n_1, \ldots, n_J)$ (which remains independent of a task $f$), these gradings are defined as follows:}
%\begin{eqnarray}
%  \text{i)} \,\, && J(n_1, \ldots, n_j, \ldots, n_J) = J \\
%  \text{ii)} \,\, && s(n_1, \ldots, n_J)=\#\{j:n_j\neq0\} \\
%  \text{iii)} \,\, && d(n_1, \ldots, n_J)= \sum_j n_j ,
%  \label{eq:labels}
%\end{eqnarray}

%\sout{
%\noindent As an explicit example, let us consider a reservoir characterized by a single feature expressed in the polynomial chaos basis of $\Hcal$ introduced above:}
%\begin{equation}
%    \varphi = P_2(u_{-1}) \, P_{1} (u_{-4}).
%\end{equation}
%\sout{
%This feature would be characterized by the indices ($J=4$, s=2, d=3). Indeed, the oldest input appearing in $\varphi$ happened at $t-4$ ($J=4$), the feature combines at most two different inputs ($s=2$) and the highest polynomial degree of this feature is $d=2+1=3$. A more formal definition of these three gradings will be provided later in the manuscript when investigating specific examples of reservoirs. Here, we insist on the fundamental motivation and meaning of these gradings to characterize in an operational way the reservoir, independently of a given task $f$.\\
%}

\subsection{From covariance matrices to graded capacities}
\label{sec:covariances}

The information contained in the total capacity $R$ versus the graded capacities $C_k$ is clear from their geometric interpretation, see Eqs.~\eqref{eq:angle} and \eqref{eq:Ck_def}. In this section, we derive expressions of the graded capacities in terms of covariance matrices of the features. These expressions will allow us in the next section (Sec.~\ref{sec:computation}) to provide analytical expressions of the graded capacities when considering  state-affine reservoirs.\\

\noindent We introduce the correlation operator $\mathcal X$:
\begin{equation}
  \begin{aligned}
    \mathcal X:\ \Hcal&\to\mathbb R^m,\\
    f&\mapsto\mathcal Xf=\E_{\bu}[\bphi f]=:\bc_f,
  \end{aligned}
  \label{eq:corrop}
\end{equation}
which maps each function $f$ to its overlaps with the reservoir features. This also defines the adjoint operator $\mathcal X^*\bw = \bw^\top \bphi$, which sends a readout vector to the function it produces. Using these definitions, we show in App.~\ref{app:projection} that the covariance matrix of the features $\Sigma$ takes the form
\begin{equation}
\Sigma:=\E_{\bu}[\bphi\bphi^\top]=\mathcal X\mathcal X^* .
  \label{eq:Sigma}
\end{equation}
\noindent In addition, we use the standard optimal readout of a least-squares regression for a target $f$: the weights $\bw_f$ that minimize the mean square error, Eq.~\eqref{eq:NMSE}, solve the equation $\Sigma\,\bw=\bc_f$~\cite{Hastie2009,Penrose1956} (App.~\ref{app:optimal}), so that
\begin{equation}
  \bw_f=\Sigma^+\bc_f,
  \label{eq:wopt}
\end{equation}
with $\Sigma^+$ the Moore--Penrose pseudoinverse, which accounts for linearly dependent features ($R < m$) and reduces to $\Sigma^{-1}$ when all features are linearly independent ($R=m$). Since the trained readout is the orthogonal projection of $f$ onto $\Rcal$ (Sec.~\ref{sec:one_task}), we can write for any $f \in \Hcal$:
\begin{equation}
\Pi_\Rcal f = \bw_f^\top\bphi=\mathcal X^*\bw_f=\mathcal X^*\Sigma^+ \bc_f = \mathcal X^*\Sigma^+\mathcal Xf.
\end{equation}
This leads us to the expression of the projector $\Pi_\Rcal$:
\begin{equation}
  \Pi_{\Rcal}=\mathcal X^*\Sigma^+\mathcal X .
  \label{eq:projector}
\end{equation}
Equation \eqref{eq:projector} is remarkable because it connects the geometric picture of Sec.~\ref{sec:one_task} to the covariances of the features. It allows us to express all capacities, the total and the graded, in terms of covariance matrices. For the total capacity $R$, we get:
%All capacities now follow from Eq.~\eqref{eq:projector}. The total capacity is obtained with the cyclicity:
\begin{equation}
    R = \tr[\Pi_\Rcal] = \tr[\mathcal X^*\Sigma^+\mathcal X] = \tr[\Sigma^+ \Sigma] = \rank\Sigma.
    \label{eq:R_rank}
\end{equation}
We note that this expression corresponds to the known result that the total capacity equals the number of linearly independent features \cite{Dambre2012}, written as a matrix rank in Ref.~\cite{Hu2023}.\\

\noindent In a straightforward way, using that $\Pi_\Rcal$ is an orthogonal projector, the capacity of a target function $f$ as defined in Eq.~\eqref{eq:angle} takes the form: 
\begin{equation}
    C(f) = \frac{\|\Pi_\Rcal f\|^2}{\|f\|^2} = \frac{\langle f,\mathcal X^*\Sigma^+\mathcal Xf\rangle}{\|f\|^2} = \frac{\bc_f^\top \Sigma^+ \bc_f}{\|f\|^2} ,
    \label{eq:capacity}
\end{equation}
which is the standard closed form of Ref.~\cite{Dambre2012} (see also App.~\ref{app:optimal} for the detailed derivation).\\

To derive similar expressions of the graded capacities in terms of the feature covariance, we first need to introduce a new quantity, the feature covariance for a specific sector $k$.
%derivation for the graded capacities requires resolving the covariance matrix of the features \gh{sector?} by sector. %in \sout{the same way} \gh{in terms of the covariance matrix of the features}, we resolve the feature covariance by sector. 
Applying $\Pi_k$ to each feature $\bphi$ keeps only its component in $\Hcal_k$, and we define the graded covariances as the covariances of these components,
\begin{equation}
  \Sigma_k:= \E_{\bu} \big[(\Pi_k \bphi)(\Pi_k \bphi)^\top\big].
  \label{eq:Sigmak_def}
\end{equation}

After some algebraic manipulations which are detailed in App.~\ref{app:graded}, we obtain:
\begin{equation}
  \Sigma_k= \mathcal X\,\Pi_k\,\mathcal X^*.
  \label{eq:Sigmak}
\end{equation}

Inserting this expression into the definition of the graded capacity $C_k$, Eq.~\eqref{eq:Ck_def}, we obtain in a straightforward manner:
\begin{equation}
\begin{aligned}
C_k=\tr\big[\Pi_{\Rcal}\Pi_k\big]
&=\tr\big[\mathcal X^*\Sigma^+\mathcal X\,\Pi_k\big]\\
&=\tr\big[\Sigma^+\mathcal X\,\Pi_k\,\mathcal X^*\big]
=\tr\big[\Sigma^+\Sigma_k\big] .
\end{aligned}
\label{eq:Ck}
\end{equation}
Equation~\eqref{eq:Ck} is a central result of this work. While the expressions of the total capacity $R$, Eq.~\eqref{eq:R_rank} and the capacity for a single target $C(f)$ Eq.~\eqref{eq:capacity} as a function of covariance matrices were known from the literature~\cite{Dambre2012}, Eq.~\eqref{eq:Ck} provides a covariance-based expression for the graded capacity, \textit{i.e.} for a whole sector (grading) $k$. Without Eq.~\eqref{eq:Ck}, a standard way to assess the capacity of a given sector $k$ is to sum the individual capacities of its basis functions, Eq.~\eqref{eq:Ck_def}. However, because the sectors are in general infinite-dimensional, this sum must be truncated in practice,  usually at a maximal delay and degree, and the capacity beyond that truncation remains unknown. In contrast, Eq.~\eqref{eq:Ck} requires no such truncation, it yields an exact result for $C_k$. Indeed, it expresses the capacity of a whole sector as the trace of the product of two $m\times m$ covariance matrices, rather than of the projectors acting on the infinite-dimensional space $\Hcal$. This holds for any reservoir and any features.\\

%Equations~\eqref{eq:R_rank} and~\eqref{eq:capacity} are known from Ref.~\cite{Dambre2012}, for the whole reservoir subspace and for a single target, but Eq.~\eqref{eq:Ck} extends them to a whole sector. The standard way to obtain the capacity of a sector is to sum the individual capacities of its basis functions, Eq.~\eqref{eq:Ck_def}. Since the sectors considered here are in general infinite-dimensional, this sum must then be truncated, in practice at a maximal delay and degree, and the capacity beyond the truncation remains unknown. In contrast, Eq.~\eqref{eq:Ck} requires no such truncation: the capacity of a whole sector is the trace of the product of two $m\times m$ covariance matrices, rather than of projectors on the infinite-dimensional space $\Hcal$. This holds for any reservoir and any features.\\

Altogether, Eqs.~\eqref{eq:R_rank}-\eqref{eq:capacity} and Eq.~\eqref{eq:Ck} form a complete and elegant set of expressions, reducing the calculations of the capacities to the calculations of the covariances $\Sigma$ and $\Sigma_k$, and the correlation vectors $\bc_f$. %all these quantities which are so far only defined as averages over the infinite input sequence. 
This has to be contrasted with the usual approach that consists in estimating those capacities statistically from long simulated or measured trajectories. This process then suffers from estimation noise and bias, and misses any analytical relation with the dynamical map of the reservoir.  %between the equations of motion of the reservoir and its capacities. 
Our goal is instead to assess the capacities from the dynamics of the reservoir exactly. In Sec.~\ref{sec:computation}, we show that, for state-affine systems, $\Sigma$ and $\Sigma_k$ for the three gradings introduced above follow from the one-step map of the reservoir, without generating any trajectory.

\section{How to compute these covariance matrices for QRC?}
\label{sec:computation}

In Sec.~\ref{sec:capacities}, we showed how to express every graded capacity $C_k$ in terms of 3 key quantities, the covariances $\Sigma$, $\Sigma_k$ and the correlation function $\bc_f$. We now derive explicit equations to compute them directly from the dynamical map of the reservoir, without generating trajectories. We show that this is possible in the stationary operating regime of the reservoir.

In this work, we consider quantum reservoirs driven by classical inputs, whose dynamical maps are quantum channels, or CPTP (completely positive and trace-preserving) maps, $\rho_{t+1}=\Phi_{u_t}(\rho_t)$, referred to as the one-step maps. It was shown in Refs.~\cite{MartinezPenaOrtega2023, MartinezPenaOrtega2025} that such a reservoir acts affinely on the generalized Bloch vector of its state: it is exactly a state-affine system (SAS). Details for proving this statement are provided in App.~\ref{app:quantum}. Since the derivation below only uses this structure, it applies to any SAS, quantum or classical.

We denote by $\bx_t\in\mathbb R^N$ the state of the SAS at time $t$. We first consider maximal knowledge of the state, as provided by its full tomography, and use $\bx_t=(x_{t,1},\dots,x_{t,N})^\top$ itself as features, $\bphi=\bx$; restricted readouts are treated in Sec.~\ref{sec:readout}. We assume that the feature extraction has no back-action on the reservoir: either its effect is included in the one-step map, or the reservoir is restarted after each measurement~\cite{Mujal2023}.

\subsection{Centered state-affine systems as reservoirs}
\label{sec:sas}

%\gh{tout CPTP map peut s'écrire comme un SAS + centered SAS}

%\mj{Without loss of generality,} we consider a centered state-affine system (SAS), whose state evolves as
%$\bx_t\in\mathbb R^N$ evolves as
%\begin{equation}
%  \bx_{t} = A(u_{t-1})\,\bx_{t-1} + \bb(u_{t-1}),
%  \qquad u_{t-1} \overset{\text{i.i.d.}}{\sim} \mu,
%  \label{eq:sas}
%\end{equation}
%with $\E_u[\bb(u)]=0$ by definition of a centered SAS, where $\E_u$ denotes the average over a single input $u\sim\mu$. \mj{Indeed, under the stability condition~\eqref{eq:stability} introduced below, any SAS can be centered by a constant shift of its state (App.~\ref{app:centering-shift}).} 
%We emphasize that the state $\bx_{t}$ at time $t$ depends on the single input $u_{t-1}$ through $A$ and $b$, while the dependence on all past inputs $\bu_{t-2} = \{ u_{t-2}, u_{t-3}, \ldots \}$ is taken into account into the previous state $\bx_{t-1}$. Hence, the matrix $A$ and vector $b$ only depend on a single input,  by $u$ in the following for the sake of simplicity. 

Without loss of generality, we consider a centered state-affine system, whose state evolves as
\begin{equation}
  \bx_{t} = A(u_{t-1})\,\bx_{t-1} + \bb(u_{t-1}),
  \qquad u_{t-1} \overset{\text{i.i.d.}}{\sim} \mu.
  \label{eq:sas}
\end{equation}
We call $A(u)\in\mathbb R^{N\times N}$ the propagator and $\bb(u)\in\mathbb R^N$ the source; both are functions of a single input $u$. The state $\bx_t$ depends on the most recent input $u_{t-1}$ only through $A$ and $\bb$, and on all the earlier inputs, $\bu_{t-1}=(u_{t-2},u_{t-3},\dots)$, only through the previous state $\bx_{t-1}$. The SAS is centered when its source has zero mean,
\begin{equation}
  \E_u[\bb(u)]=0,
\end{equation}
where $\E_u$ denotes the average over a single input $u\sim\mu$. Under the stability condition Eq.~\eqref{eq:stability} introduced below, any SAS can be centered by a constant shift of its state (App.~\ref{app:centring-sas}).

Iterating Eq.~\eqref{eq:sas} $J$ times separates the state into the contributions of the last $J$ inputs and the state at time $t-J$,
\begin{equation}
  \bx_t=\sum_{j=1}^{J}\vect{\xi}_{t,j}+A(u_{t-1})\cdots A(u_{t-J})\,\bx_{t-J},
  \label{eq:unroll}
\end{equation}
with
\begin{equation}
  \vect{\xi}_{t,j}:=A(u_{t-1})\cdots A(u_{t-j+1})\,\bb(u_{t-j}).
  \label{eq:xi}
\end{equation}
The term $\vect{\xi}_{t,j}$ is the contribution of the input received $j$ steps earlier, propagated through the $j-1$ more recent steps: $\vect{\xi}_{t,1}=\bb(u_{t-1})$, $\vect{\xi}_{t,2}=A(u_{t-1})\,\bb(u_{t-2})$, and so on. To determine whether the reservoir forgets its state at time $t-J$ and how much each past input contributes, we compute two quantities: the mean square of the remainder, $\E\big[\|A(u_{t-1})\cdots A(u_{t-J})\,\bx_{t-J}\|_2^2\big]$, with $\|\cdot\|_2$ the Euclidean norm on $\mathbb R^N$, and the second moments $\E[\vect\xi_{t,j}\vect\xi_{t,k}^\top]$ of the contributions of the individual inputs. Since the inputs are independent, one only needs to average over one input at a time, starting from the oldest. In addition, because the source is centered, we directly have $\E[\vect{\xi}_{t,j}]=0$. As a consequence, those quantities can be elegantly expressed in terms of only two single-input averages,  
\begin{equation}
  \begin{aligned}
    \T[X]&:=\E_u\big[A(u)\,X\,A(u)^{\top}\big],\\
    Q&:=\E_u\big[\bb(u)\,\bb(u)^{\top}\big],
  \end{aligned}
  \label{eq:TQ}
\end{equation}
where $\T$ is a superoperator acting on $N\times N$ matrices and $Q$ a positive semidefinite matrix.\\

%\sout{\noindent For a preparation $\bx_{t-J}$ independent of the subsequent inputs \gh{GH: to reformulate, does not read very well}, \gh{we can therefore write:}} 
For $\bx_{t-J}$ independent of the subsequent inputs, we obtain
\begin{equation}
  \begin{aligned}
    &\E\big[\|A(u_{t-1})\cdots A(u_{t-J})\,\bx_{t-J}\|_2^2\big]\\
    &\qquad=\tr\Big[\T^J\big[\E[\bx_{t-J}\bx_{t-J}^{\top}]\big]\Big],\\
    &\E\big[\vect{\xi}_{t,j}\vect{\xi}_{t,k}^{\top}\big]=\delta_{jk}\,\T^{\,j-1}[Q].
  \end{aligned}
  \label{eq:moments}
\end{equation}
These identities hold for any time $t$ and any preparation: they only use the independence of the inputs and the centered source (App.~\ref{app:stationary-state}). We emphasize that these averages are taken over a single input $u$. This is a simplification over the previously used quantities which had to be averaged over the whole sequence $\bu$. As shown below, these single-input averages are at the heart of the analytical and tractable expressions for the covariance matrices we present below.

\subsection{Stationary state and convergence criterion}
\label{sec:stationary_state}

We now show that a single criterion is sufficient to construct the stationary state of the reservoir, and that it implies the echo-state and fading-memory properties needed for reservoir computing,
\begin{equation}
    \spr(\T) <1 ,
    \label{eq:stability}
\end{equation}
with $\spr(\cdot)$ the spectral radius. This is the standard mean-square stability condition of linear systems with i.i.d.\ random coefficients~\cite{KubruslyCosta1985}. Since $\T$ acts on a finite-dimensional space, this is equivalent to $\T^j[X]\to0$ as $j\to\infty$ for every $X\in\mathbb R^{N\times N}$.

We sketch the argument here and the full proof is given in App.~\ref{app:stationary-state}. To construct the stationary state, we prepare the reservoir $J$ steps before the observation time, in a state $\bx_{t-J}$ independent of the subsequent inputs, so that $\bx_t$ is given by Eq.~\eqref{eq:unroll}. Since the input sequence is infinite, the preparation can be arbitrarily pushed far into the past. Taking the limit $J\to\infty$, both parts of Eq.~\eqref{eq:unroll} converge in $L^2$. The partial sums of the first part form a Cauchy sequence, so that they have a finite limit, and the second part, the remainder of the preparation, vanishes,
\begin{equation}
  \begin{aligned}
    &\E\Big[\Big\|\sum_{j=1}^{J}\vect{\xi}_{t,j}-\sum_{j\ge1}\vect{\xi}_{t,j}\Big\|_2^2\Big]\xrightarrow{J\to\infty}0,\\
    &\E\big[\|A(u_{t-1})\cdots A(u_{t-J})\,\bx_{t-J}\|_2^2\big]\xrightarrow{J\to\infty}0 .
  \end{aligned}
  \label{eq:L2-limits}
\end{equation}
Both limits follow from the identities Eq.~\eqref{eq:moments} and from the convergence criterion Eq.~\eqref{eq:stability} introduced above. Combining them through the triangle inequality, it becomes straightforward to show that the state converges in $L^2$, independently of its preparation, to
\begin{equation}
  \bx_t = \sum_{j\ge1} \vect{\xi}_{t,j} .
  \label{eq:stationary-t}
\end{equation}
For state-affine systems, this limit corresponds to the stationary state assumed in Sec.~\ref{sec:definitions}: $\bx_t$ no longer depends on the initial state, and it is the same function of the input sequence at every time step, the time structure appearing only in the inputs. We therefore omit the time index $t$ and define the stationary state as
\begin{equation}
  \bx = \sum_{j\ge1} \vect{\xi}_{j},\qquad \vect{\xi}_j=A(u_{-1})\cdots A(u_{-j+1})\,\bb(u_{-j}) .
  \label{eq:stationary}
\end{equation}
The convergence criterion in Eq.~\eqref{eq:stability} thus implies the two standard stability properties of reservoir computing, the echo-state and fading-memory properties~\cite{Jaeger2001,BoydChua1985,GrigoryevaOrtega2018} in $L^2$: the state forgets its preparation, Eq.~\eqref{eq:stationary-t}, and the contribution of remote inputs fades, Eq.~\eqref{eq:L2-limits} (App.~\ref{app:stationary-state}). For completeness, we remind the reader that these properties are usually established under uniform contraction of the one-step map, $\sup_u\|A(u)\|<1$~\cite{Grigoryeva2018,ChenNurdin2019,MartinezPenaOrtega2023}. The convergence criterion Eq.~\eqref{eq:stability} is weaker than uniform contraction, but it is sufficient when assuming i.i.d. inputs. In App.~\ref{app:contraction}, we demonstrate this statement. Interestingly, for quantum reservoirs, $\spr(\T)\le1$ always holds, since quantum channels are non-expansive on traceless operators~\cite{Ruskai1994,PerezGarcia2006}. Therefore, the convergence criterion Eq.~\eqref{eq:stability} only excludes the marginal case $\spr(\T)=1$, which occurs when some direction of the state is not contracted, as for unitary dynamics. From Eq.~\eqref{eq:stationary}, we note that the stationary state is well centered, i.e., $\E[\bx]=\sum_{j\ge1}\E[\vect{\xi}_j]=0$. Therefore, its covariance reduces to its second moment, which we compute below.

\subsection{Generalized Lyapunov equations for the reservoir covariance}
\label{sec:lyapunov}

When full tomography is performed, the features are the components of the stationary state, $\bphi=\bx$, so that calculating the covariance $\Sigma$ of Sec.~\ref{sec:covariances} amounts to calculating the covariance of the state
\begin{equation}
    \Sigma := \E[\bphi \bphi^\top] = \E[\bx \bx^\top].
\end{equation}
Inserting the series Eq.~\eqref{eq:stationary} which converges in $L^2$, and using Eq.~\eqref{eq:moments}, the covariance matrix can be expressed in terms of two single-input averages $\mathcal{T}$ and $Q$ introduced in Eqs.~\eqref{eq:TQ}, % Contributions from different delays are uncorrelated \gh{GH: because they are iid?}\mj{MJ: yes}, so that %\gh{GH: this is very similar to Eq. (41) so we should not repeat it. Go directly to the geometric series, no?}
\begin{equation}
  \begin{aligned}
    \Sigma %:= \E\big[\bx \bx^{\top}\big]
    = \sum_{j,k\ge1}\E\big[\vect{\xi}_j\vect{\xi}_k^{\top}\big] = \sum_{j\ge1}\T^{j-1}[Q].
  \end{aligned}
  \label{eq:neumann}
\end{equation}
%\sout{Each term is the covariance contributed by a single past input \gh{GH:weird formulation, covariance contributed by ??}: the input received $j$ steps earlier injects $Q$, which is then propagated by $j-1$ applications of $\T$.} 
The sum being a geometric series in the superoperator $\T$, whose convergence is guaranteed by $\spr(\T)<1$, it can be explicitly computed,
\begin{equation}
  \Sigma = (\id-\T)^{-1}[Q].
  \label{eq:resolvent}
\end{equation}
Inverting this equation, we obtain the Lyapunov equation for the stationary covariance,
\begin{equation}
    \Sigma = \T[\Sigma] + Q.
  \label{eq:lyapunov}
\end{equation}
%\gh{GH: here do NOT mix the two lines in a single equation otherwise we loose the elegance of our two Lyapunv equations}
%The whole input sequence thus reduces to two single-input averages, $\T$ and $Q$, and one linear equation, without simulating any trajectory. \gh{GH: here it should be much better emphasized as it is a key step. with average over $u$ etc. And mention it is a key result. also mention that it avoids simulating all trajectories or so. recall that it only depends on $A$ and $\bb$ which are known as soon as the reservoir is written as a SAS.}
In terms of the propagator $A$ and the source $\bb$ of the SAS, it reads explicitly
\begin{equation}\label{eq:lyapunovAb}
    \Sigma  = \E_u\big[A(u)\,\Sigma\,A(u)^{\top}\big] + \E_u\big[\bb(u)\,\bb(u)^{\top}\big].
\end{equation}
Equations \eqref{eq:lyapunov} and \eqref{eq:lyapunovAb} constitute central results of this work. While the covariance $\Sigma$ is defined in general as an average over the entire infinite input sequence, we have shown here that it can be determined by only two single-input averages in the steady-state regime. Both averages $\T$ and $Q$ depend only on the input law $\mu$ and $A$ and $\bb$ which fully determine the SAS. Hence, setting the input law $\mu$ and characterizing the reservoir as a SAS, is sufficient to fully characterize the reservoir covariance. Remarkably, $\Sigma$ no longer needs to be estimated statistically by averaging over long simulated or measured trajectories; instead, it is obtained analytically from the dynamical equations alone, and therefore keeps an explicit relation to the equations of motion of the reservoir. \\

We also note that Eq.~\eqref{eq:lyapunovAb} is a generalized discrete-time Lyapunov equation~\cite{Stein1952}. If $A(u)$ is independent of $u$, it reduces to the standard Lyapunov equation $\Sigma=A\Sigma A^{\top}+Q$, which gives the stationary covariance of a stable linear system driven by white noise~\cite{AndersonMoore1979}. This linear form has already been used in reservoir computing to obtain the memory of linear reservoirs~\cite{White2004,Gonon2020,Ballarin2024}. The averaged form is the second-moment equation of linear systems with i.i.d.\ random coefficients~\cite{DeKoning1982,KubruslyCosta1985,CostaFragosoMarques2005}. It is the form required for the SAS reservoirs, whose propagator depends on the input. Its special case for state-reset reservoirs was derived independently by Cao, Xia and Li to compute the performance on products of two past inputs~\cite{CaoXiaLi2026}.

\subsection{Closed form for the individual information processing capacities}
\label{sec:ipc}

A first application of the generalized Lyapunov equation~\eqref{eq:lyapunov} is a closed form for the individual information processing capacities $C(P_{\bn})$, the capacities of the basis functions, which correspond to the finest grading of Sec.~\ref{sec:gradings}. Since any target expands on these basis functions, Eq.~\eqref{eq:poly_expansion}, this closed form extends by linearity to any $f\in\Hcal$ (App.~\ref{app:target}). We focus here on the basis functions. To obtain their capacities, we expand the propagator $A(u)$ and the source $\bb(u)$ on the orthonormal polynomials $P_n$ of a single input (Sec.~\ref{sec:definitions}),
\begin{equation}
  A(u)=\sum_{n\ge0}A_n\,P_n(u),
  \qquad
  \bb(u)=\sum_{n\ge1}\bb_n\,P_n(u),
 \label{eq:channels}
\end{equation}
with $A_n:=\E_u[A(u)P_n(u)]$ and $\bb_n:=\E_u[\bb(u)P_n(u)]$. The source has no term $n=0$ because it is centered, $\bb_0=\E_u[\bb(u)]=0$.

Each component of the stationary state is an element of $\Hcal$, and thus also expands on the basis functions as in Eq.~\eqref{eq:poly_expansion},
\begin{equation}
\bx=\sum_{\bn\neq\mathbf 0}\bc_{\bn}\,P_{\bn},\qquad \bc_{\bn}=\E_{\bu}[\bx P_{\bn}]=\mathcal XP_{\bn} .
  \label{eq:path-expansion}
\end{equation}
The coefficient $\bc_{\bn}$ therefore corresponds to the correlation vector $\bc_f$ of Eq.~\eqref{eq:corrop} for the function $f=P_{\bn}$. Since $\|P_{\bn}\|=1$, Eq.~\eqref{eq:capacity} gives the individual capacities
\begin{equation}
  C_{\bn}=C(P_{\bn})=\bc_{\bn}^{\top}\Sigma^+\bc_{\bn} .
  \label{eq:ipc}
\end{equation}
This quadratic form is that of Ref.~\cite{Dambre2012}.\\

\noindent Inserting the stationary state Eq.~\eqref{eq:stationary} and using the independence of the inputs, we show that $\bc_{\bn}$ takes the closed form (see App.~\ref{app:paths} for details)
\begin{equation}
  \bc_{\bn}=A_{n_1}\cdots A_{n_{J-1}}\,\bb_{n_J},\qquad J=\jmax(\bn).
  \label{eq:path-terms}
\end{equation}
We therefore have a closed form for all terms appearing in the quadratic expression for the individual capacities, fully determined by the SAS for the reservoir: Eq.~\eqref{eq:lyapunovAb} for the covariance matrix $\Sigma$ and $\Sigma^+$ and Eq.~\eqref{eq:path-terms} for the coefficients $\bc_{\bn}$. %\gh{Numerically, this result provides a clear computational advantage as it computes individual capacities without resorting to stochastic trajectories or regression techniques.} \mj{MJ: TO discuss but we cannot claim a numerical advantage, as the complexity is worse with our route (for large systems) (for small system this can be a pratical speed up), but we can claim a closed form, and exact capacities (This discussion should appear somewhere, I think in the discussion)}. Additionally, the vectors $\bc_{\bn}$ give the capacity of any target $f\in\Hcal$, whose correlation vector is $\bc_f=\sum_{\bn}f_{\bn}\bc_{\bn}$, with $f_{\bn}$ its coefficients in Eq.~\eqref{eq:poly_expansion} (App.~\ref{app:target}). \gh{GH: to discuss where to put this last sentence, not ideal here.}\mj{MJ: I agree that it does not read very well, but the rest of the section never comes back to the capacity of a single function. I put it here because it is where it damages the narrative the least.}

\subsection{Generalized Lyapunov equations for the graded covariances}
\label{sec:graded_lyapunov}

We now turn to coarser gradings and derive the generalized Lyapunov equations for the graded covariances $\Sigma_k$. Recall that the sector $\Hcal_k$ is spanned by the basis functions $P_{\bn}$ satisfying the condition $\ell(\bn)=k$, Eq.~\eqref{eq:sector-basis}. To simplify the notation, a sum over the multi-indices satisfying the condition for a given sector $\Hcal_k$ is denoted $\sum_{\bn\vert\ell(\bn)=k}$ from now on. Inserting the expansion Eq.~\eqref{eq:path-expansion} of the state and the projector Eq.~\eqref{eq:Pik-f} into the definition Eq.~\eqref{eq:Sigmak_def}, the orthonormality of the $P_{\bn}$ gives
\begin{equation}
  \begin{aligned}
    \Sigma_k &= \E_{\bu} \big[(\Pi_k \bx)(\Pi_k \bx)^\top\big]\\
    &= \sum_{\bn \vert \ell(\bn)=k}\;\sum_{ \bn' \vert \ell(\bn')=k } \E_{\bu} \big[ \bc_{\bn} P_{\bn} P_{\bn'} \bc_{\bn'}^\top \big]\\
    &= \sum_{\bn \vert \ell(\bn)=k}\;\sum_{ \bn' \vert \ell(\bn')=k } \bc_{\bn} \E_{\bu} \big[ P_{\bn} P_{\bn'}  \big]\bc_{\bn'}^\top\\
    &= \sum_{\bn \vert \ell(\bn)=k} \bc_{\bn} \bc_{\bn}^\top .
  \end{aligned}
  \label{eq:path-sum}
\end{equation}
This sum runs over infinitely many basis functions. To manipulate it, we distinguish the most recent entry $n_1$ of each multi-index from the older ones, which we write as $\bn=(n_1,\bn_{\ge2})$, with $\bn_{\ge2}:=(n_2,n_3,\dots)$. As an example, a multi-index with $\jmax(\bn)=1$ corresponds to the form $\bn=(n_1,0,0,\dots)$ with $n_1\ge1$, while a multi-index with $\jmax(\bn)\ge2$ corresponds to $\bn_{\ge2}\neq\mathbf 0$. This distinction allows us to provide two simplified expressions for the expansion of the coefficients $\bc_{\bn}$ in Eq.~\eqref{eq:path-terms}:
\begin{equation}
  \bc_{\bn}=
  \begin{cases}
    \bb_{n_1}, & \jmax(\bn)=1,\\
    A_{n_1}\,\bc_{\bn_{\ge2}}, & \jmax(\bn)\ge2 .
  \end{cases}
  \label{eq:prepend}
\end{equation}
The vectors $\bc_{\bn}$ are thus built one step at a time: the coefficient is either a source term, for a basis function of the most recent input alone, or the coefficient of an older basis function to which the most recent entry $n_1$ is prepended, through $A_{n_1}$.

To follow this construction sector by sector, we require the condition to be built in the same way, one entry at a time. We call a condition \emph{additive} when it is the sum of the contributions $\ell(n_j)$ of the entries of $\bn$, up to its oldest input,
\begin{equation}
  \ell(\bn)=\sum_{j=1}^{\jmax(\bn)}\ell(n_j) .
  \label{eq:additive-def}
\end{equation}
The three gradings of Sec.~\ref{sec:gradings} are additive, with the contributions for a single entry
\begin{equation}
  \ell_J(n)=1,\qquad \ell_S(n)=\mathds 1_{n\neq0},\qquad \ell_D(n)=n ,
  \label{eq:contributions}
\end{equation}
where $\mathds 1_{n\neq0}$ equals one for $n\neq0$ and zero otherwise. Summed up to $\jmax(\bn)$, they give back the conditions of the delay, the number of active inputs and the total degree, Eqs.~\eqref{eq:label-J}, \eqref{eq:label-S} and~\eqref{eq:label-D}. Equation~\eqref{eq:additive-def} splits in the same two cases as Eq.~\eqref{eq:prepend},
\begin{equation}
  \ell(\bn)=
  \begin{cases}
    \ell(n_1), & \jmax(\bn)=1,\\
    \ell(n_1)+\ell(\bn_{\ge2}), & \jmax(\bn)\ge2 .
  \end{cases}
  \label{eq:additive}
\end{equation}
All the equations derived below hold for any additive condition. We split the sum in Eq.~\eqref{eq:path-sum} according to Eq.~\eqref{eq:prepend} and use Eq.~\eqref{eq:additive}:
\begin{equation}
  \begin{aligned}
  \Sigma_k &=\sum_{\substack{\bn\vert\ell(\bn)=k\\ \jmax(\bn)=1}}\bc_{\bn}\bc_{\bn}^{\top}
   +\sum_{\substack{\bn\vert\ell(\bn)=k\\ \jmax(\bn)\ge2}}\bc_{\bn}\bc_{\bn}^{\top}\\
  &=\sum_{n_1\ge1\vert\ell(n_1)=k}\bb_{n_1}\bb_{n_1}^{\top}\\
  &\phantom{=}+\sum_{n_1\ge0}A_{n_1}\Bigg[\sum_{\substack{\bn_{\ge2}\vert\\ \ell(\bn_{\ge2})=k-\ell(n_1)}}\bc_{\bn_{\ge2}}\bc_{\bn_{\ge2}}^{\top}\Bigg]A_{n_1}^{\top} .
  \end{aligned}
  \label{eq:sector-split}
\end{equation}
In the second sum, $(n_1,\bn_{\ge2})$ runs over all $n_1\ge0$ and all $\bn_{\ge2}\neq\mathbf 0$, each pair exactly once. The bracket is therefore the sum of Eq.~\eqref{eq:path-sum} for the sector $k-\ell(n_1)$, that is $\Sigma_{k-\ell(n_1)}$, with $\Sigma_j=0$ for $j\le0$, since $\ell(\bn)\ge1$ for $\bn\neq\mathbf 0$. Finally, grouping the terms according to the sector $k'=k-\ell(n_1)$ that sources them, $\sum_{n_1\ge0}=\sum_{k'\le k}\sum_{n_1\vert\ell(n_1)=k-k'}$, and defining
\begin{equation}
  \begin{aligned}
    \T^{(k)}[X]&:=\sum_{n\vert\ell(n)=k}A_nXA_n^{\top},\\
    Q^{(k)}&:=\sum_{n\ge1\vert\ell(n)=k}\bb_n\bb_n^{\top},
  \end{aligned}
  \label{eq:grouped}
\end{equation}
we obtain the generalized Lyapunov equation for the graded covariances,
\begin{equation}
  \Sigma_k=\sum_{k'=1}^{k}\T^{(k-k')}\big[\Sigma_{k'}\big]+Q^{(k)} .
  \label{eq:graded-lyap}
\end{equation}
Equation~\eqref{eq:graded-lyap} is thus a recursive chain of Lyapunov equations, in which each $\Sigma_k$ is sourced by the sectors $k'\le k$. It is easy to show that summing over $k$, one recovers the Lyapunov equation for the covariance $\Sigma$. Indeed, using Eq.~\eqref{eq:channels} and the orthonormality of the $P_n$, the groups in Eq.~\eqref{eq:grouped} add up to the single-input averages of Eq.~\eqref{eq:TQ}, $\sum_k\T^{(k)}=\T$ and $\sum_kQ^{(k)}=Q$, leading directly to Eq.~\eqref{eq:lyapunov}.\\

The two generalized Lyapunov equations for the covariance Eq.~\eqref{eq:lyapunov} and for the graded covariance Eq.~\eqref{eq:graded-lyap} are two main results of this work. Assuming the reservoir to be an SAS driven by i.i.d.\ inputs, they allow one to precisely compute the relevant covariance matrices to assess the total capacity and the graded capacities, independently of any target. Their calculations only depend on the reservoir through its dynamics, Eq.~\eqref{eq:sas}. %This opens the way to a fundamental understanding of the role of the dynamics in the performances of reservoirs for learning processes. \gh{maybe we keep that last sentence for the conclusion or for later. A bit weird here, no?}\mj{MJ: I agree}\\

As a direct application, we derive below the generalized Lyapunov equation for the three gradings we introduced in Sec.~\ref{sec:capacities}.

\subsubsection{Lyapunov equations for the three gradings}

\paragraph{Delay.}
The contribution is $\ell_J(n)=1$ for every $n\ge0$, so that every entry falls into the group $k=1$ of Eq.~\eqref{eq:grouped},
\begin{equation}
  \T^{(1)}[X]=\sum_{n\vert\ell_J(n)=1}A_nXA_n^{\top}=\sum_{n\ge0}A_nXA_n^{\top}=\T[X] ,
  \nonumber
\end{equation}
where the last equality follows from Eq.~\eqref{eq:channels} and the orthonormality of the $P_n$. Similarly, $Q^{(1)}=Q$, and all the other groups vanish. Equation~\eqref{eq:graded-lyap} then becomes
\begin{equation}
  \Sigma_J=\T\big[\Sigma_{J-1}\big]+\delta_{J,1}\,Q ,
  \label{eq:delay-lyap}
\end{equation}
whose solution is explicit, $\Sigma_J=\T^{J-1}[Q]$.\\

\paragraph{Multi-time order.}
The contribution is $\ell_S(n)=\mathds 1_{n\neq0}$, so that the entry $n=0$ falls into the group $k=0$ and all the others into the group $k=1$ of Eq.~\eqref{eq:grouped},
\begin{equation}
  \begin{aligned}
    \T^{(0)}[X]&=A_0XA_0^{\top}=\bar AX\bar A^{\top},\\
    \T^{(1)}[X]&=\sum_{n\ge1}A_nXA_n^{\top}=\T[X]-\T^{(0)}[X],
  \end{aligned}
  \nonumber
\end{equation}
where $\bar A:=A_0=\E_u[A(u)]$ is the mean propagator, and the last equality follows as for the delay. Similarly, $Q^{(1)}=Q$, since the source has no term $n=0$, and all the other groups vanish. Equation~\eqref{eq:graded-lyap} then becomes
\begin{equation}
\Sigma_S=\T^{(0)}\big[\Sigma_S\big]+\big(\T-\T^{(0)}\big)\big[\Sigma_{S-1}\big]+\delta_{S,1}\,Q .
  \label{eq:multitime-lyap}
\end{equation}
Since $\Sigma_S$ appears on both sides, each sector solves a Lyapunov equation with the mean propagator, sourced by the previous one.\\

\paragraph{Degree.}
The contribution is $\ell_D(n)=n$, so that each group $k$ of Eq.~\eqref{eq:grouped} contains the single entry $n=k$,
\begin{equation}
  \T^{(k)}[X]=A_kXA_k^{\top},\qquad Q^{(k)}=\bb_k\bb_k^{\top}.
  \nonumber
\end{equation}
Equation~\eqref{eq:graded-lyap} then becomes
\begin{equation}
  \Sigma_D=\sum_{n=0}^{D-1}A_n\Sigma_{D-n}A_n^{\top}+\bb_D\bb_D^{\top} .
  \label{eq:degree-lyap}
\end{equation}
The term $n=0$, $\bar A\Sigma_D\bar A^{\top}$, makes each sector again the solution of a Lyapunov equation with the mean propagator, sourced by the lower sectors, and the sector $D$ only involves $A_0,\dots,A_{D-1}$ and $\bb_1,\dots,\bb_D$.\\

In the three cases, $\spr(\T^{(0)})<1$, with $\T^{(0)}=0$ for the delay and $\spr(\T^{(0)})=\spr(\bar A)^2\le\spr(\T)$ otherwise, Eq.~\eqref{eq:mean-bound}, so that each $\Sigma_k$ is the unique solution of its equation.

\subsubsection{Moments of the gradings}

The generalized Lyapunov equations can be directly used for assessing the moments of each grading as introduced in Sec.~\ref{sec:moments}. Interestingly, the moments $\langle k^q\rangle$ in Eq.~\eqref{eq:grading-moments} do not require summing the sectors one by one: multiplying Eq.~\eqref{eq:graded-lyap} by $k^q$ and summing over $k$ leads, for each moment, to a single Lyapunov equation with the same superoperator $\T$, sourced by the lower moments. We provide explicit expressions for the various gradings in App.~\ref{app:moments} and illustrate these moments with specific examples in the next section.

\section{Applications}
\label{sec:applications}
\label{sec:app_lindblad}

We now apply our framework to a paradigmatic model for standard quantum reservoirs, a dissipative Ising network first discussed in the context of reservoir computing in Ref.~\cite{Sannia2024}. The aim is three-fold. First, our objective is to compare the closed forms derived within our framework against the conventional trajectory-based estimates. Second, we discuss what the graded profiles and their moments reveal about a given reservoir. Third, we show that our framework allows to compare different reservoirs, obtained by varying the physical parameters and the size of the reference one, based on their graded capacities and moments. We emphasize that our framework is not specific to the dissipative Ising network. In App.~\ref{app:reset}, we apply it to a different architecture, the state-reset reservoir of Ref.~\cite{Fujii2017}, in which the input is written into the state of one qubit and the dynamics is unitary between resets. Throughout this section, we assume the readout to be ideal, corresponding to the situation considered in Secs.~\ref{sec:capacities} and \ref{sec:computation}, \textit{i.e.} full tomography and no noise.

\begin{figure*}[t]
\centering
\figpanel{0.45\textwidth}{a}{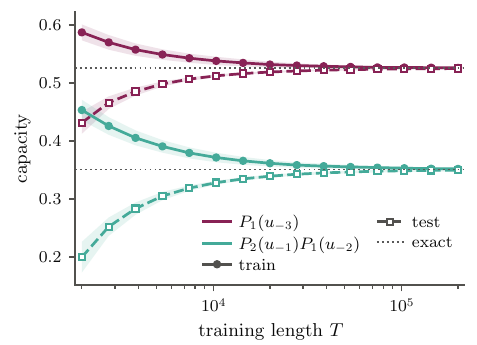}\hfill
\figpanel{0.45\textwidth}{b}{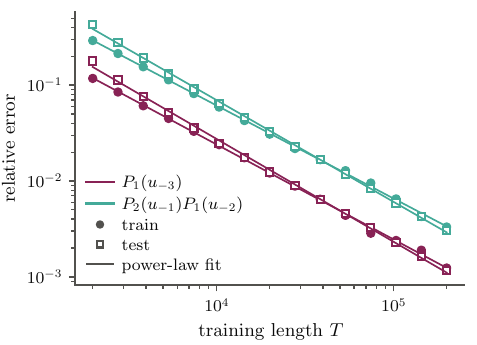}
\caption{Exact capacities against trajectory regression at the reference point ($n_q=4$, $(h,\Delta t,\gamma)=(1,1,0.1)$). Targets: the individual IPCs $P_1(u_{-3})$ and $P_2(u_{-1})P_1(u_{-2})$. (a)~Capacity estimated by least squares on the first $T$ steps of a trajectory, averaged over 100 independent input streams: in-sample (train, solid, filled circles) and on an independent stream (test, dashed, open squares); transparent bands are one standard deviation over the streams. Dashed horizontal lines: exact values from Eq.~\eqref{eq:ipc}, $C=0.5253$ and $0.3509$. (b)~Relative error of the stream average with respect to the exact value, with power-law fits of exponents between $-0.97$ and $-1.07$.}
\label{fig:verification}
\end{figure*}

\subsection{Model}

\noindent As the reservoir, we consider a dissipative Ising network of $n_q$ qubits whose dynamics is assessed by the following Lindblad master equation:
\begin{equation}
  \mathcal L(u)\rho=-i\big[H(u),\rho\big]+\gamma\sum_i\mathcal D[\sigma^-_i]\rho ,
\label{eq:app_lindblad_map}
\end{equation}
and a discrete dynamical map for time steps of duration $\Delta t$
\begin{equation}
    \rho(t+\Delta t) = e^{\mathcal{L}(u) \Delta t} \rho(t).
    \label{eq:app-step}
\end{equation}
Here, $H(u)$ is the system Hamiltonian of $n_q$ qubits driven by the inputs
\begin{equation}H(u)=\sum_{1\le i<j\le n_q}J_{ij}\,\sigma^x_i\sigma^x_j+h\sum_{i}\sigma^z_i+h(1+u)\sum_i\sigma^x_i.
  \label{eq:app_Hu}
\end{equation}
The first two terms describe an Ising network of resonant qubits, all with the same level splitting $2h$, with two-body interactions via the coupling strengths $J_{ij}$. The last term encodes the inputs into a driving term in $\sigma_i^x$ for each qubit. Local damping is assumed for each qubit, described by the dissipator $\mathcal{D}[\sigma_i^-]\rho := \sigma_i^- \rho\, \sigma_i^+ - \frac{1}{2} \{ \sigma_i^+ \sigma_i^- , \rho \}$ and the damping rate $\gamma$. Within this work, we emphasize that the input enters $\mathcal L(u)$ linearly, see Eq.~\eqref{eq:app_Hu}, so that any nonlinearity of the response is produced by the dynamics of the reservoir.
\\

We define a reference reservoir that we will characterize according to the gradings introduced in the previous sections and that we will compare to the different reservoirs obtained by varying the set of \textit{control} parameters, e.g., the time step $\Delta t$, the dissipation rate $\gamma$ and the number of qubits $n_q$.
Our reference reservoir corresponds to the following choice of parameters with fixed values:
\begin{eqnarray}
    && n_q = 4 \ (N=255), \nonumber \\
    && h = 1, \nonumber \\
    && J_{ij}\sim U[-\tfrac12,\tfrac12], \nonumber \\
    && \gamma = 0.1, \nonumber \\
    && \Delta t = 1 \nonumber .
\end{eqnarray}
The couplings are sampled once and then kept fixed: all the figures use the same sample, given in Eq.~\eqref{eq:app-couplings}. The inputs are i.i.d.\ with $\mu=U[0,1]$, so that the $P_n$ are the orthonormal shifted Legendre polynomials. With full tomography, the readout is a linear combination of the $N=4^{n_q}-1$ components of the generalized Bloch vector of $\rho$, i.e., of the state itself (App.~\ref{app:bloch}). For this reference reservoir, we verify that $\spr(\T)=0.843$, so that condition~\eqref{eq:stability} holds: the reservoir forgets its preparation and reaches the stationary regime of Sec.~\ref{sec:stationary_state}.

\begin{figure*}[t]
\centering
\figpanel{0.325\textwidth}{a}{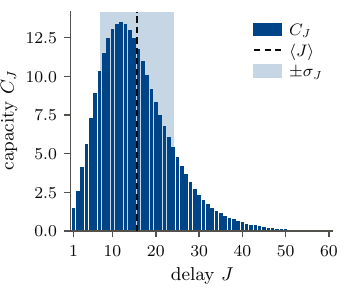}\hfill
\figpanel{0.325\textwidth}{b}{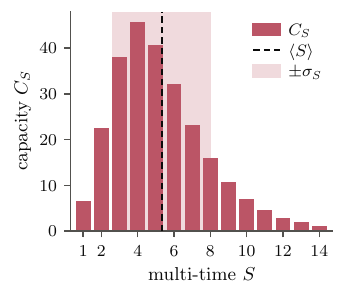}\hfill
\figpanel{0.325\textwidth}{c}{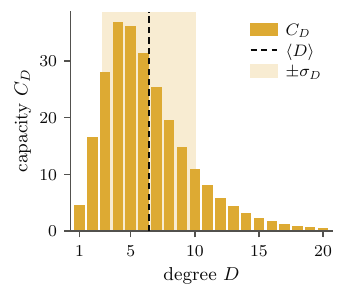}
\caption{Graded profiles of the Lindblad reservoir at the reference point ($n_q=4$, $(h,\Delta t,\gamma)=(1,1,0.1)$, couplings of Eq.~\eqref{eq:app-couplings}). (a)~Delay profile $C_J$, (b)~multi-time profile $C_S$ and (c)~degree profile $C_D$; summed over all sectors, each profile gives $R=255$. Dashed line: mean $\langle k\rangle$; shaded band: $\langle k\rangle\pm\sigma_k$, with $(\langle J\rangle,\sigma_J)=(15.6,8.5)$, $(\langle S\rangle,\sigma_S)=(5.3,2.7)$ and $(\langle D\rangle,\sigma_D)=(6.4,3.7)$.}
\label{fig:profiles}
\end{figure*}

\subsection{Verification against trajectory regression}
\label{sec:app_verification}

We first check the closed form of the individual capacities, Eq.~\eqref{eq:ipc}, with $\Sigma$ given by the Lyapunov equation Eq.~\eqref{eq:lyapunov} and $\bc_{\bn}$ by Eq.~\eqref{eq:path-terms}, against the conventional estimate: a least-squares readout trained on the first $T$ steps of a simulated trajectory, recorded after a washout of $500$ steps so that the reservoir has forgotten its preparation (App.~\ref{app:trajectories}). In Fig.~\ref{fig:verification}, we consider two individual IPCs at the reference point, $P_1(u_{-3})$ and $P_2(u_{-1})P_1(u_{-2})$. The train estimate (dots) and test  estimate (squares) approach the exact values (dashed line) from above and below, respectively, and their errors decay as $T^{-1}$ as expected from the finite-sample bias of least squares~\cite{Dambre2012,Saito2025}. The conventional estimate thus requires long trajectories, averaged over many input streams, for each target, whereas Eq.~\eqref{eq:ipc} gives the exact value from a covariance shared by all the targets. In terms of computational complexity, the closed-form route scales as $O(N^3)$ with the dimension $N=4^{n_q}-1$ of the state, whereas simulating a trajectory scales as $O(TN^2)$, with $T$ the length of the trajectory. For large systems, the closed-form route becomes impractical, but for small systems it can be faster.

\subsection{Characterization of the reference reservoir} %Graded profiles
\label{sec:app_profiles}

For the reference reservoir introduced above, we compute the graded capacities $C_J, C_S$ and $C_D$, corresponding to the gradings introduced in Sec.~\ref{sec:gradings}, the delay, the multi-time order and the degree respectively, see Fig.~\ref{fig:profiles}. The graded capacities take the form of profiles, showing how the total capacity $R=255$ is distributed as a function of $J,S,D$ according to the question we ask to characterize the reservoir. We recall that $\sum_{k} C_k= R$ for $k=J,S,D$. It is informative to discuss the averages (dashed black line) and standard deviations (shaded areas) of these profiles, to characterize the reservoir. For the reference reservoir, we learn that, on average, it spends its capacity on functions that reach $\langle J\rangle=15.6$ steps into the past, combine $\langle S\rangle=5.3$ input times and have degree $\langle D\rangle=6.4$. Remarkably, the last two averages tell us where the nonlinearity of this reference reservoir comes from. Each input time combined by a basis function enters it through a polynomial of degree at least one, so that $D\ge S$ for every basis function: for instance, $P_1(u_{-1})P_1(u_{-2})$ has $S=D=2$, whereas $P_2(u_{-1})$ has $S=1$ and $D=2$. Out of the mean degree $6.4$, a part $5.3$ comes from combining different input times, and only the remaining $\langle D\rangle-\langle S\rangle=1.1$, the excess degree, comes from higher powers of single inputs. The reservoir is therefore nonlinear mostly because it multiplies inputs received at different times, and only weakly because it reads each input nonlinearly.

The three profiles share the same shape: they exhibit a peak for intermediate values of the gradings, around $J=12$, $S=4$ and $D=4$, and then decay for larger values. This means that the reference reservoir spends almost none of its capacity beyond a finite delay, multi-time order and degree. According to these profiles, we can draw the following statements. A target that lies in sectors of small capacity cannot be well reconstructed, since its projection on $\Rcal$ is limited by the graded capacity of these sectors. A target lying in sectors of large capacity, however, may still be poorly reconstructed: a large $C_k$ means that the reservoir computes many functions of the sector, but not necessarily all of them. A profile therefore shows where the reservoir spends its capacity and which functions lie out of its reach, enabling the characterization and comparison of reservoirs.

\begin{figure}[b!]
\centering
\includegraphics[width=\columnwidth]{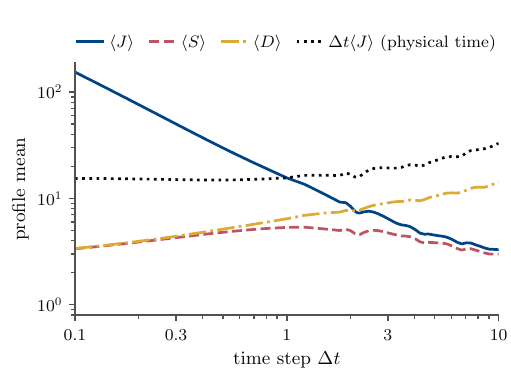}
\caption{Means $\langle J\rangle$, $\langle S\rangle$ and $\langle D\rangle$, and mean delay in physical time $\Delta t\langle J\rangle$, against the step time at $\gamma=0.1$ (parameters of Fig.~\ref{fig:control_dt}).}
\label{fig:means_dt}
\end{figure}

\begin{figure*}[t]
\centering
\figpanel{0.325\textwidth}{a}{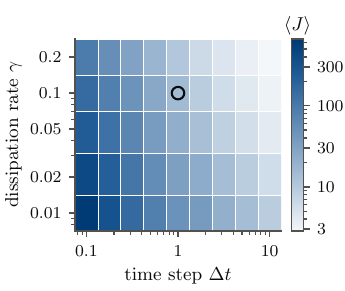}\hfill
\figpanel{0.325\textwidth}{b}{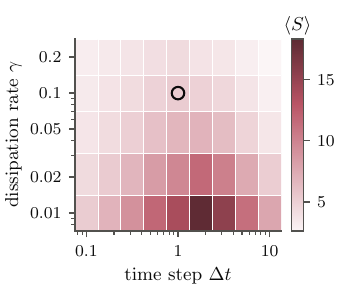}\hfill
\figpanel{0.325\textwidth}{c}{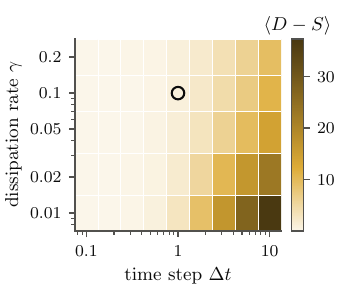}
\caption{Means of the profiles in the plane of step time and dissipation rate ($n_q=4$, $h=1$, couplings of Fig.~\ref{fig:profiles}): (a)~mean delay, (b)~mean multi-time order and (c)~mean excess degree. Circle: reference point.}
\label{fig:control_gamma}
\end{figure*}

\subsection{Comparison of reservoirs} 
\label{sec:app_control}

In this subsection, we exploit our framework to compare different reservoirs. Considering Lindblad reservoirs defined by their Lindblad equation and dynamical map, Eqs.~\eqref{eq:app_lindblad_map} and \eqref{eq:app-step}, the time step $\Delta t$ and the dissipation rate $\gamma$ are two natural control parameters that we can vary to design different reservoirs. Other control parameters can be chosen among the Hamiltonian parameters, for instance the inter-spin coupling strengths $J_{ij}$. In App.~\ref{app:profiles-dt}, we show the graded profiles as a function of the time step for each value of the gradings $J,S$ and $D$. Here, in the main text, for clarity and compactness, we discuss their averages shown in Fig.~\ref{fig:means_dt} as a function of the time step $\Delta t$, and in Fig.~\ref{fig:control_gamma}, over the plane of time step and dissipation rate $\gamma$. Over the whole range of parameters studied here, the total capacity remains $R=255$, so that it distinguishes none of these reservoirs, as observed for the information stored in an Ising reservoir~\cite{KeenanZambrini2026}, whereas the profiles and their means do. We discuss reservoirs with different numbers of qubits in the next subsection.

%Over the whole range studied here, the total capacity remains $R=255$, so that it distinguishes none of these operating points. The profiles do, and their moments make them usable across a parameter space.

%Figure~\ref{fig:control_dt} shows the profiles along a sweep of $\Delta t$ at $\gamma=0.1$. As the step grows, the delay capacity moves from long to short delays [Fig.~\ref{fig:control_dt}(a)] and the degree capacity from low to high degrees [Fig.~\ref{fig:control_dt}(c)], while the multi-time capacity concentrates on four input times or more at intermediate steps [Fig.~\ref{fig:control_dt}(b)]. The bars sum to $R=255$ at every $\Delta t$: the step time only redistributes the capacity. These shifts are more readable on the means where each profile reduce to one point $\langle k\rangle$ per grading [Fig.~\ref{fig:means_dt}].

The averages $\langle J \rangle, \langle S \rangle, \langle D \rangle$ reveal three regimes. For short time steps, the reservoir remembers many inputs, $\langle J\rangle\approx150$ at $\Delta t=0.1$, but reads each of them linearly, $\langle S\rangle\simeq\langle D\rangle$. Its memory is then fixed in physical times rather than in time steps. This can also be visualized through the plot of the product $\Delta t\langle J\rangle$ (dotted curve). At short time steps, we observe a clear plateau. This plateau means that the memory is set by the dynamics, through its relaxation times, rather than by the number of steps: the reservoir forgets an input after a fixed physical time, so that shortening the step only increases the number of inputs received within this time.

\begin{figure}[b]
\centering
\includegraphics[width=\columnwidth]{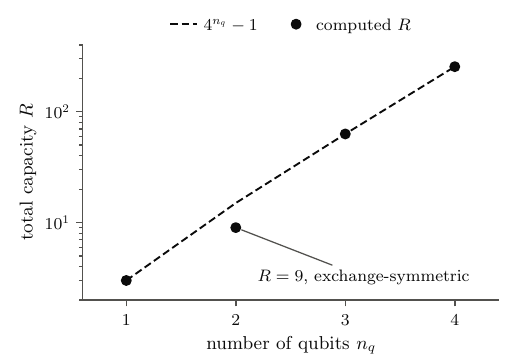}
\caption{Total capacity against the number of qubits: generic value $4^{n_q}-1$ (dashed) and computed $R$ (circles). Parameters are $(h,\Delta t,\gamma)=(1,1,0.1)$, with the couplings of the reference reservoir, Eq.~\eqref{eq:app-couplings}, restricted to the qubits present: no coupling for $n_q=1$, $J_{12}=0.2870$ for $n_q=2$, $(J_{12},J_{13},J_{23})=(0.2870,\,0.0464,\,0.0800)$ for $n_q=3$, and the reference reservoir itself for $n_q=4$. The two-qubit reservoir is symmetric under the exchange of the qubits, and $R=9$ reaches the bound of Eq.~\eqref{eq:R-symmetry}.}
\label{fig:size_R}
\end{figure}

At intermediate steps, around $\Delta t=1$ (corresponding to the reference reservoir), the averaged multi-time order reaches its maximum: the reservoir still holds several inputs, and each step is long enough to combine them. In contrast, at longer time steps, the memory of the corresponding reservoirs shrinks to a few inputs, $\langle S\rangle\simeq\langle J\rangle$, and the capacity moves to high powers of these inputs, $\langle D\rangle \sim 13$. At long $\Delta t$, the decrease of $\langle J\rangle$ and $\langle S\rangle$ is expected from the stationary state of the reservoir corresponding to the steady-state of $\mathcal{L}(u)$ that only depends on the last input $u$ (Markovian dynamics). As a consequence, $\langle J\rangle$ and $\langle S\rangle$ tend to one when $\Delta t \rightarrow \infty$.

\begin{figure*}[t!]
\centering
\figpanel{0.325\textwidth}{a}{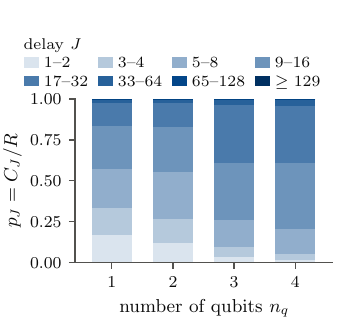}\hfill
\figpanel{0.325\textwidth}{b}{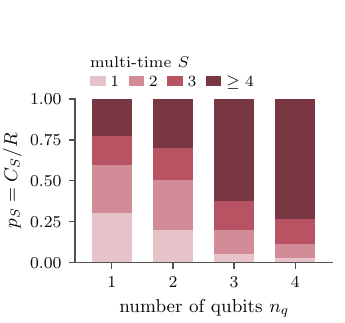}\hfill
\figpanel{0.325\textwidth}{c}{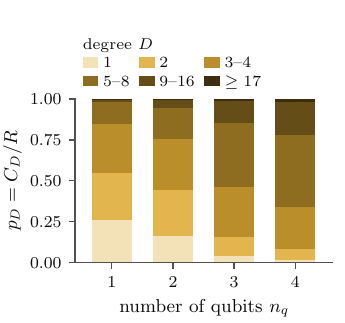}
\caption{Profiles against the number of qubits, $(h,\Delta t,\gamma)=(1,1,0.1)$: (a)~delay, (b)~multi-time and (c)~degree profiles, normalized by $R$ and grouped in classes, for the all-to-all couplings restricted to the qubits present with the values: $(J_{12},J_{13},J_{14})=(0.2870,\,0.0464,\,-0.0581)$ and $(J_{23},J_{24},J_{34})=(0.0800,\,0.4569,\,0.2374)$. }
\label{fig:size_profiles}
\end{figure*}

In Fig.~\ref{fig:control_gamma}, we show the averages $\langle J \rangle, \langle S \rangle$ and the difference $\langle D-S \rangle$ as a function of the time step $\Delta t$ and the dissipation rate $\gamma$ (the reference reservoir is marked by a black circle in the parameter space). From these density plots, it is clear that the dissipation rate acts on the three gradings in very different ways. A smaller $\gamma$ always extends the memory, at every time step, see panel (a). This is expected because the dissipation sets the relaxation times of the dynamics, and thus the memory time identified above. Smaller $\gamma$ values also allow the reservoir to combine more input times (the average multi-time order $\langle S \rangle$ is larger for small $\gamma$ than for large $\gamma$, exceeding $\langle S \rangle = 15$ for small $\gamma$). In panel (c), we show the difference $\langle D \rangle - \langle S \rangle$. This difference is particularly interesting as it allows for distinguishing a nonlinearity that would originate from combining different input times or from higher powers of single inputs. The difference corresponds to an \textit{excess} degree. It is nonnegative, since $D\ge S$ for every basis function, and vanishes only if every input enters linearly. Panel (c) shows that higher powers of single inputs only appear at long time steps. Indeed, for small $\Delta t$, the excess degree remains close to 0 for all values of $\gamma$. At long time steps, it shows that a small $\gamma$ will favor nonlinearity originating from higher powers of single inputs. From panel (c), it is clear that the reference reservoir (black circle) has a low excess degree, meaning that its nonlinearity mainly comes from combining input times, as found in Sec.~\ref{sec:app_profiles}.

%Over the $(\Delta t,\gamma)$ plane, only the means remain readable, and we show the excess degree rather than the degree itself, so that panels (b) and (c) separate the two origins of the nonlinearity. . The excess degree, by contrast, becomes appreciable only when the step is long and the dissipation weak, where it reaches about $30$ and exceeds the multi-time order [Fig.~\ref{fig:control_gamma}(c)]: there, the nonlinearity comes mostly from higher powers of single inputs, unlike at the reference point.

%\begin{figure*}[t]
%\centering
%\figpanel{0.325\textwidth}{a}{paper_figures/main/fig05a_budget_J}\hfill
%\figpanel{0.325\textwidth}{b}{paper_figures/main/fig05b_budget_S}\hfill
%\figpanel{0.325\textwidth}{c}{paper_figures/main/fig05c_budget_D}
%\caption{Redistribution of the capacity by the step time at $\gamma=0.1$ ($n_q=4$, $h=1$, couplings of Fig.~\ref{fig:profiles}): (a)~delay, (b)~multi-time and (c)~degree capacities against $\Delta t$, grouped in classes. The bars sum to $R=255$ at every $\Delta t$, and the class $D=1$ in (c) is the linear capacity.}
%\label{fig:control_dt}
%\end{figure*}

\subsection{Role of system size and symmetries}
\label{sec:app_size}

We now vary the number of qubits, from $n_q=1$ to $4$, keeping the other parameters fixed as for the reference reservoir, namely $(h,\Delta t,\gamma)=(1,1,0.1)$, with the couplings of Eq.~\eqref{eq:app-couplings} restricted to the qubits present. First of all, it is important to highlight that reservoirs with a different number of qubits will now be characterized by a different max value for their total capacity, $R\le N=4^{n_q}-1$. In Fig.~\ref{fig:size_R}, these values define the black dashed line. With the black circles, we show the effective values of the total capacity calculated from Eq.~\eqref{eq:R_rank}. While the circles correspond with the theoretical calculation $N = 4^{n_q}-1$ for $n_q=1,3,4$, the value for $n_q = 2$ clearly departs from this prediction.

For $n_q=2$, we obtain $R=9$ instead of $15$. This smaller total capacity can be explained through a symmetry argument. Indeed, for two identical qubits with the same drive $h$, coupled by a single bond and subject to the same dissipation rate $\gamma$, the reservoir remains invariant under the exchange of the two qubits. Symmetries are known to restrict the features of quantum reservoirs~\cite{CaoGong2026,Sannia2025concentration}; here we show that they reduce the total capacity. In general, a unitary $U$ is a weak symmetry of the reservoir if its conjugation commutes with every channel,
\begin{equation}U\Phi_u(X)U^\dagger=\Phi_u(UXU^\dagger),
\end{equation}
for all inputs $u$ and operators $X$. As we show in App.~\ref{app:symmetries}, the stationary state then also commutes with $U$. This state can therefore be written in a block-diagonal form according to the eigenspaces of $U$. Denoting by $d_\lambda$ the dimensions of these eigenspaces, one for each distinct eigenvalue of $U$, the total capacity of the reservoir is then upper bounded by:
\begin{equation}
  R\le\sum_\lambda d_\lambda^2-1 .
  \label{eq:R-symmetry}
\end{equation}
For the case of $n_q=2$, $U$ is the exchange of the two qubits. Its two eigenvalues, $+1$ and $-1$, have as eigenspaces the symmetric and antisymmetric subspaces, of dimensions $3$ and $1$, so that Eq.~\eqref{eq:R-symmetry} gives $R\le3^2+1^2-1=9$, and this bound is reached. Thus, a symmetric reservoir leaves part of its state space unused, and breaking such symmetries, for instance, with inhomogeneous couplings or fields, is a simple way to maximize $R$.

%For the case of $n_q=2$, the reservoir is invariant under the parity symmetry and the symmetric and antisymmetric subspaces have dimensions $3$ and $1$ respectively. \gh{GH: I don't undersatnd 100\% how you reach 9, as I don't fully understand the index $\lambda$} and the bound $R\le9$ is reached. Thus, a symmetric reservoir leaves part of its state space unused, and breaking such symmetries, for instance, with inhomogeneous couplings or fields, is a simple way to maximize $R$.

%We show in App.~\ref{app:symmetries} how symmetries\gh{, in general,} reduce the total capacity of a reservoir. In short, a unitary $U$ is a weak symmetry if its conjugation commutes with every channel \gh{GH: why do we focus on weak symmetries? could we consider other types of symmetries?}, $U\Phi_u(X)U^\dagger=\Phi_u(UXU^\dagger)$. The stationary state then also commutes with $U$, and is therefore block diagonal in the eigenspaces of $U$. With $d_\lambda$ the dimensions of these eigenspaces, the total capacity is bounded by
%\begin{equation}
%  R\le\sum_\lambda d_\lambda^2-1 .
%  \label{eq:R-symmetry}
%\end{equation}
%For the exchange of two qubits, the symmetric and antisymmetric subspaces have dimensions $3$ and $1$, and the bound $R\le9$ is reached. Thus, a symmetric reservoir leaves part of its state space unused, and breaking such symmetries, for instance, with inhomogeneous couplings or fields, is a simple way to maximize $R$.

We then compute the graded profiles to show how the capacity is allocated as a function of the number of qubits $n_q$. The results are shown in Fig.~\ref{fig:size_profiles}. Since $R$ changes with $n_q$, we compare the normalized profiles $p_k=C_k/R$. As $n_q$ grows, the capacity moves to longer delays, to more input times and to higher degrees. For instance, the linear share $p_{D=1}$ falls from about a quarter to a few percent, see Fig.~\ref{fig:size_profiles}(c), while the share of functions combining at least four input times grows from about a quarter to three quarters, see  Fig.~\ref{fig:size_profiles}(b). A larger reservoir thus does not only compute more functions, it computes different ones.

Similarly, we investigate in App.~\ref{app:topology} how the coupling configuration affects the graded capacities, considering the all-to-all coupling, an open chain and a ring of four qubits. This example shows how useful our framework is, to compare reservoirs and to compute efficiently and exactly their properties for a finite number of qubits. Importantly, these results are again task-independent. Defining a specific function to learn or an ensemble of functions would induce a choice of properties for the reservoir to satisfy.

\section{Measured capacities: effect of the choice of observables and of shot noise}
\label{sec:readout}

The capacities computed so far assume an ideal readout, in which the full state is known exactly, i.e., full tomography with infinitely many shots. Physical readouts are often restricted to few-body observables, such as single-qubit observables and two-qubit correlations~\cite{MartinezPena2021,Sannia2024,Kotoku2026}. In addition, each observable is estimated with a finite resolution. These limitations inevitably affect the properties of a reservoir and can only reduce its capacities, as already discussed in the literature~\cite{Dambre2012,Hu2023,Polloreno2025,Kotoku2026,Peng2026,KimBangKim2026}. In this section, we show how to account for a finite number of observables and for shot noise within the framework of graded capacities and their computation in terms of covariance matrices. We show below that both enter as an additional layer in the capacity formulas, on top of the exact covariances $\Sigma$ and $\Sigma_k$ of Sec.~\ref{sec:computation}. It is then remarkable that the presence of a finite number of observables or noise does not require solving new Lyapunov equations.

%The capacities computed so far assume an ideal readout, in which the full state is known exactly, also sometimes known as full tomography. \sout{This is an idealization. }Physical readouts are often restricted to few-body observables, such as single-qubit observables and two-qubit correlations~\cite{MartinezPena2021,Sannia2024,Kotoku2026}. In addition, each observable is estimated with a finite resolution. This inevitably affects the properties of a reservoir, reducing their overall capacity, as already discussed in the literature~\cite{Dambre2012,Hu2023,Polloreno2025,Kotoku2026,Peng2026}. In this section, we show how to account for a finite number of observables available and for shot noise within the framework of graded capacities and their computation in terms of covariance matrices. \mj{And all of this, is just an additional layer in the cpacities formula, over the exact covariances $\Sigma$ and $\Sigma_k$} % how our results fit with previous results: for any choice of measured observables and any level of noise, the capacities follow from the covariances $\Sigma$, $\Sigma_k$ of Sec.~\ref{sec:computation} without solving the Lyapunov equations again. 
\subsection{Restricted number of observables}
\label{sec:readout_obs}

\begin{figure*}[t]
\centering
\figpanel{0.325\textwidth}{a}{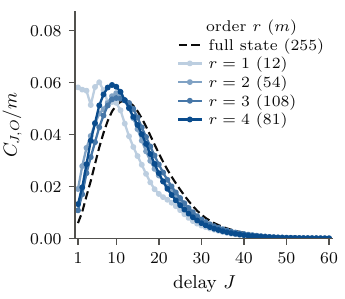}\hfill
\figpanel{0.325\textwidth}{b}{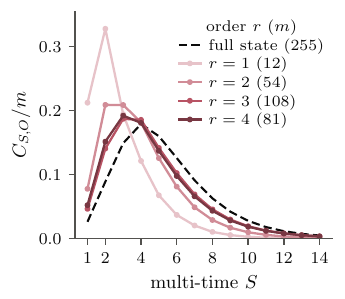}\hfill
\figpanel{0.325\textwidth}{c}{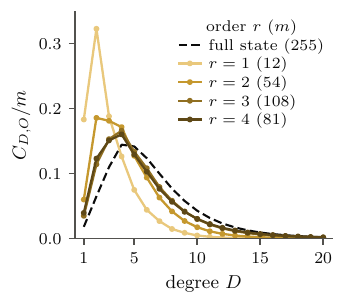}
\caption{Restricted observables without noise, reference point. Normalized capacities $C_{k,O}/m$, Eq.~\eqref{eq:Cobs}, for readouts of all Pauli strings of order exactly $r=1$ to $4$ ($12$, $54$, $108$ and $81$ observables) and for the full state ($255$, dashed): (a)~delay, (b)~multi-time and (c)~degree gradings. Legend in (a) applies to all panels.}
\label{fig:readout_obs}
\end{figure*}

We consider a set of $m$ observables $\{\hat O_a\}_{a=1}^m$ accessible in an experiment, used to extract the features from the state $\rho$ as
\begin{equation}
    \varphi_a = \tr[\hat O_a \rho].
\end{equation}
For a SAS, we can build a matrix $O\in\mathbb R^{m\times N}$ whose row $a$ contains the coefficients of $\hat O_a$ in the basis of the state, and the centered feature vector is then $\bphi = O \bx$ (see App.~\ref{app:observables} for more details). The reduced reservoir subspace can then be written as the linear span of:
\begin{equation}
  \Rcal_O:=\mathrm{span}\{(O\bx)_a\}_{a=1}^m.
  \label{eq:RO}
\end{equation}
Any function $f\in\Rcal_O$ can be written as $f=\bw^\top O\bx=(O^\top\bw)^\top\bx$, and is thus a linear combination of the components of the full state $\bx$. We therefore have $\Rcal_O\subseteq\Rcal$. Following the definitions in Sec.~\ref{sec:capacities}, it is straightforward to derive the expressions of the covariance matrices and correlation vectors for the case of a restricted number of observables: 
\begin{align}
  \Sigma_O&:=\E\big[(O\bx)(O\bx)^\top\big]=O\Sigma O^\top,\nonumber\\
  \Sigma_{k,O}&:=\E\big[(\Pi_kO\bx)(\Pi_kO\bx)^\top\big]=O\Sigma_kO^\top,
  \label{eq:obs-quantities}\\
  \bc_{f,O}&:=\E\big[(O\bx)f\big]=O\,\bc_f,\nonumber
\end{align}
where $\Pi_k$ acts on each feature as a function of the input sequence, and therefore commutes with $O$. We then use these quantities to compute the effectively observed capacities $C_O(f)$ and $C_{k,O}$.
\\
%\paragraph{Capacities.}
\noindent Inserting Eq.~\eqref{eq:obs-quantities} into Eqs.~\eqref{eq:capacity} and~\eqref{eq:Ck} gives the observed capacities
\begin{align}
  C_O(f)&=\frac{\bc_f^\top O^\top\big(O\Sigma O^\top\big)^+O\,\bc_f}{\|f\|^2},\nonumber\\
  C_{k,O}&=\tr\big[O^\top\big(O\Sigma O^\top\big)^+O\Sigma_k\big].
  \label{eq:Cobs}
\end{align}
Since $\Rcal_O\subseteq\Rcal$, every function that can be reconstructed from the measured features $\{ \varphi_a\}$ can also be reconstructed from the full state, which implies
\begin{equation}
  C_O(f)\le C(f),\qquad C_{k,O}\le C_k .
  \label{eq:obs-bound}
\end{equation}
Applying Eq.~\eqref{eq:R_rank} to the measured features, the total observed capacity is
\begin{equation}
  R_O=\dim\Rcal_O=\rank\Sigma_O\le\min\{m,R\},
  \label{eq:obs-total}
\end{equation}
and it equals $m$ when the measured features are linearly independent.
\\

%\paragraph{Results on the Lindblad reservoir.}

\noindent We now illustrate these results with the example of the reference reservoir introduced in the previous section, made of 4 qubits. We investigate the graded capacities as a function of the order of the readout observables, \textit{i.e.} the number of qubits on which a Pauli string acts in a non trivial way. For instance, order 1 corresponds to single-qubit observables only and order 2 to two-qubit observables. In the following, a readout of order $r$ consists of all Pauli strings of order exactly $r$. A system of 4 qubits allows for $m=12, 54, 108, 81$ observables for $r=1,2,3,4$ respectively. Full tomography corresponds to the union of these four readouts, with $m=12+54+108+81=255$ observables. For an instructive comparison of the reservoir when considering different readout orders, the graded capacities in Fig.~\ref{fig:readout_obs} are normalized by $m$. Compared to the reservoir when the full state is accessible, we observe the following differences: all graded profiles are shifted towards shorter delays, fewer input times and lower polynomial degrees, depending on the grading. This is most visible with single-qubit observables, for which the means fall to $\langle J\rangle=11.2$, $\langle S\rangle=2.8$ and $\langle D\rangle=3.0$, against $15.6$, $5.3$ and $6.4$ with full tomography.

%the profiles of every readout shift to shorter delays, fewer input times and lower degrees. This is most visible with single-qubit observables, for which the means fall to $\langle J\rangle=11.2$, $\langle S\rangle=2.8$ and $\langle D\rangle=3.0$, against $15.6$, $5.3$ and $6.4$ for the full state. The means grow with the order, with $\langle D\rangle=3.0$, $4.5$ and $5.5$ for $r=1$ to $3$, and the order-$4$ readout reaches the same $\langle D\rangle=5.6$ as the order-$3$ one with a quarter fewer observables. This suggests that correlations acting on more qubits carry more nonlinear functions per observable. However, the number of observables plays a role as well: from $r=1$ to $r=3$, $m$ grows together with the order, and the full state, which has the most observables, has the largest means. It is difficult to separate this two effects here.

\subsection{Restricted observables with shot noise}
\label{sec:readout_noise}

We now account for the finite resolution of the features, %which in quantum physics is mainly due to the number of shots with which each measured observable is estimated,
considering noise on the readout only; noise on the inputs or inside the dynamics would modify the state itself as already discussed in Refs.~\cite{Kotoku2026,Polloreno2025}. In the restarting protocol, the reservoir is prepared and measured repeatedly, and each expectation value is the average of a finite number of projective outcomes~\cite{Mujal2023,Hu2023}. With the matrix $O$ of Sec.~\ref{sec:readout_obs}, the features become
\begin{equation}
  \bphi=O\bx+\vect{\nu} ,
  \label{eq:noisy-features}
\end{equation}
where the shot noise $\vect{\nu}$ is the error of the estimate obtained from the measurement outcomes, whose distribution is fixed by the state $\rho(\bu)$ through the Born rule (App.~\ref{app:readout} derives the noise model from the measurement protocol). We denote by $\E_\mathrm{shot}[\,\cdot\,|\,\bu]$ the average over the outcomes at fixed input sequence, and by $\E:=\E_{\bu}\big[\E_\mathrm{shot}[\,\cdot\,|\,\bu]\big]$ the average over both, which reduces to $\E_{\bu}$ for functions of the input sequence alone. The estimate of each expectation value is unbiased, $\E_\mathrm{shot}[\vect{\nu}\,|\,\bu]=0$, and the noise has covariance $\Xi:=\E[\vect{\nu}\vect{\nu}^\top]$. For every function $g\in\Hcal$, averaging first over the outcomes gives $\E[\vect{\nu}\,g]=\E_{\bu}\big[g\,\E_\mathrm{shot}[\vect{\nu}\,|\,\bu]\big]=0$. In particular, $\E[\vect{\nu}x_i]=0$, $\E[\vect{\nu}f]=0$ and $\E[\vect{\nu}P_{\bn}]=0$, so that $\Pi_k\vect{\nu}=0$ by Eq.~\eqref{eq:Pik-basis}. These lead to the covariance matrices $\Sigma_\Xi$, $\Sigma_{k,\Xi}$ and the correlation vector $\bc_{f,\Xi}$ of the noisy features
\begin{align}
\Sigma_\Xi&:=\E\big[\bphi\bphi^\top\big]=O\Sigma O^\top+\Xi,\nonumber\\
\Sigma_{k,\Xi}&:=\E\big[(\Pi_k\bphi)(\Pi_k\bphi)^\top\big]=O\Sigma_kO^\top,
  \label{eq:noisy-quantities}\\
  \bc_{f,\Xi}&:=\E\big[\bphi f\big]=O\,\bc_f .\nonumber
\end{align}
Compared with Eq.~\eqref{eq:obs-quantities}, only the covariance of the features changes, by the noise covariance $\Xi$. We then use these quantities to compute the resolved capacities $C_{\Xi}(f)$ and $C_{k,\Xi}$. 
\\
\noindent Inserting Eq.~\eqref{eq:noisy-quantities} into Eqs.~\eqref{eq:capacity} and~\eqref{eq:Ck} gives the resolved capacities in presence of readout shot noise:
\begin{align}
  C_{\Xi}(f)&=\frac{\bc_f^\top O^\top\big(O\Sigma O^\top+\Xi\big)^{-1}O\,\bc_f}{\|f\|^2},\nonumber\\
  C_{k,\Xi}&=\tr\big[O^\top\big(O\Sigma O^\top+\Xi\big)^{-1}O\Sigma_k\big],
  \label{eq:Cnoisy}
\end{align}
where $O\Sigma O^\top+\Xi$ is invertible since $\Xi$ is positive definite. The noise acts as a regularizer of the pseudoinverse. The first expression is the capacity of a target under readout noise of Refs.~\cite{Hu2023,Polloreno2025,Kotoku2026}; the second extends it to a whole sector, as Eq.~\eqref{eq:Ck} does for the noiseless capacity. Noise can only increase the error of any readout~\cite{Dambre2012,Hu2023}, so that, with Eq.~\eqref{eq:obs-bound},
\begin{equation}
  C_{\Xi}(f)\le C_O(f)\le C(f),\qquad C_{k,\Xi}\le C_{k,O}\le C_k .
  \label{eq:noisy-bound}
\end{equation}
These inequalities separate three layers. The dynamics sets the intrinsic capacities $C_k$, the choice of observables can only reduce them to $C_{k,O}$, and the finite resolution further to $C_{k,\Xi}$. A target is thus well reconstructed only if the dynamics produces it, the observables capture it, and the number of shots suffices to resolve it. The total resolved capacity therefore takes the form:
\begin{align}
  R_{\Xi}&=\tr\big[\big(O\Sigma O^\top+\Xi\big)^{-1}O\Sigma O^\top\big]\nonumber\\
  &=\sum_i\frac{\mu_i}{1+\mu_i} ,
  \label{eq:Rnoisy}
\end{align}
with $\mu_i$ the generalized eigenvalues of the pair $(O\Sigma O^\top,\Xi)$. The total resolved capacity is no longer a rank but an effective rank. This is exactly the known resolvable expressive capacity of Ref.~\cite{Hu2023}. This contrasts with the noiseless case of Sec.~\ref{sec:app_control}, where the control parameters only redistribute a fixed budget $R$ among the sectors. Here, with noise, they also change the budget itself as seen below.
\\

\noindent Within the reference reservoir, we consider each Pauli string $\hat O_a$ to be estimated from $\Nshots$ shots of its own, so that the noise of different strings is independent and $\Xi$ is diagonal. Since a Pauli string is traceless and squares to the identity, a single shot has variance $1-\big(O(\bar\bx+\bx)\big)_a^2$ at fixed input sequence, with $\bar\bx$ the mean of the state removed by the centering of App.~\ref{app:mean-state}. Averaging over the input sequences gives (App.~\ref{app:readout})
\begin{equation}
  \Xi_{aa}=\frac{1-(O\bar\bx)_a^2-(O\Sigma O^\top)_{aa}}{\Nshots}.
  \label{eq:Xi}
\end{equation}
Both $\bar\bx$ and $\Sigma$ are consistently derived within our framework, so that the noise requires no additional specific treatment.\\

\begin{figure}[t]
\centering
\includegraphics[width=\columnwidth]{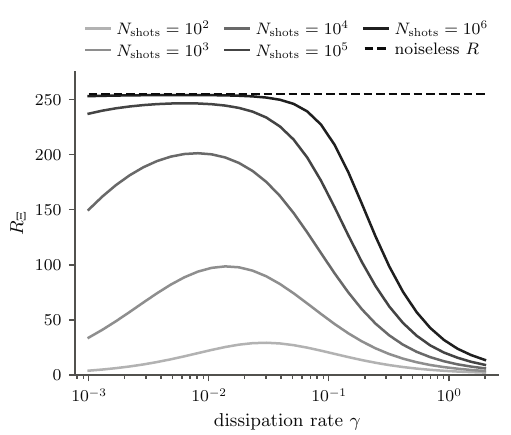}
\caption{Resolvable total capacity $R_{\Xi}$, Eq.~\eqref{eq:Rnoisy}, against the dissipation rate, full readout ($m=255$), $n_q=4$, $(h,\Delta t)=(1,1)$, for $\Nshots=10^2$ to $10^6$ shots per observable, with the noise covariance of Eq.~\eqref{eq:Xi}. Dashed: the noiseless $R=255$, computed at each $\gamma$ (App.~\ref{app:cutoff}).}
\label{fig:readout_noise_R}
\end{figure}

\noindent Figure~\ref{fig:readout_noise_R} shows the total resolved capacity against the dissipation rate for the full readout. The noiseless total capacity stays at $R=255$, whereas $R_{\Xi}$ varies strongly with $\gamma$. At strong dissipation, $R_{\Xi}$ collapses for every number of shots, to a few percent of $R$. The noiseless count thus includes directions with such a small variance that no realistic number of shots can resolve them. For a given number of shots, $R_{\Xi}$ is instead maximal at an intermediate dissipation rate, which moves to weaker dissipation as $\Nshots$ grows. The origin of the decrease of $R_{\Xi}$ at weak dissipation remains unclear.

\begin{figure*}[t]
\centering
\figpanel{0.325\textwidth}{a}{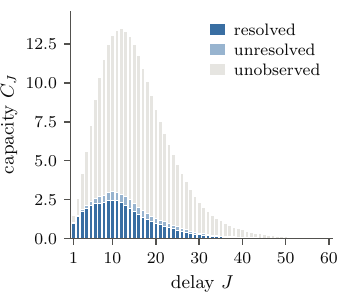}\hfill
\figpanel{0.325\textwidth}{b}{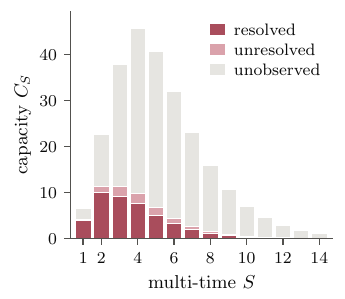}\hfill
\figpanel{0.325\textwidth}{c}{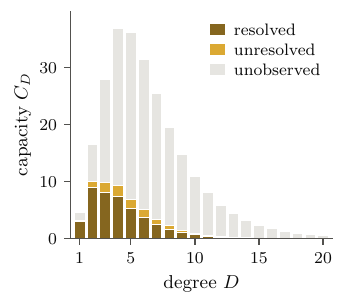}
\caption{Split of each sector, Eq.~\eqref{eq:noisy-bound}, at the reference point for the order-$2$ readout ($m=54$) with $\Nshots=10^4$ shots per observable: resolved, $C_{k,\Xi}$ (dark); observed but unresolved, $C_{k,O}-C_{k,\Xi}$ (light); unobserved, $C_k-C_{k,O}$ (grey). (a)~Delay, (b)~multi-time and (c)~degree gradings.}
\label{fig:readout_noise}
\end{figure*}

Figure~\ref{fig:readout_noise} splits each sector according to Eq.~\eqref{eq:noisy-bound}, for the order-$2$ readout ($m=54$) with $\Nshots=10^4$. Of the total capacity $R=255$, $R_O=54$ is observed, of which $R_{\Xi}=43.7$ is resolved and $10.3$ is lost because of the noise, while $201$ is not observed. For every grading, the fraction of capacity lost grows with the sector. The most recent inputs and the lowest orders are almost entirely observed and resolved, whereas the long delays and the high multi-time orders and degrees are mostly lost, in line with the shift of the profiles seen in Sec.~\ref{sec:readout_obs}. This trend, however, is not general. The noise leaves the graded covariances $\Sigma_k$ unchanged and only suppresses the directions of the observed features whose variance is small compared with it. A sector thus loses capacity because of the noise only if the reservoir produces its functions along these weak directions. This is consistent with the observation that part of the degree-resolved capacity can reside in low-variance modes vulnerable to noise~\cite{AbdallaRontani2026}.

%This trend, however, is not general. The noise enters only through the inverted matrix $O\Sigma O^\top+\Xi$, where it acts as a regularizer, and leaves the graded covariances $O\Sigma_kO^\top$ unchanged. The noise therefore only suppresses the weak directions of the observed features. These are the directions whose variance is small compared with the noise. The capacity of a sector is therefore lost \gh{due} to the noise only when the reservoir produces the functions of this sector through these weak directions. For this current reservoir, the long delays and high orders thus lie mostly along weak directions. \gh{GH: I have the impression we repeat ourselves? correct?}

\section{Conclusions and outlook}
\label{sec:discussion}

In this work, we have introduced gradings as a general concept for characterizing the computational structure of physical reservoirs. Building on the information processing capacity framework of Dambre et al.~\cite{Dambre2012}, gradings provide an intermediate level of description between the complete characterization of a reservoir through its projector in function space and the global characterization afforded by its total capacity. By partitioning the function space into orthogonal sectors sharing a chosen property, gradings provide a systematic way to formulate and answer questions about what a reservoir can compute, independently of any specific task. The delay, multi-time order, and polynomial degree considered here illustrate this concept rather than exhaust its possibilities.

Our mathematical results make this level of description accessible directly from the underlying dynamics. We express the capacity of an entire sector in terms of covariance matrices of the reservoir features, irrespective of the underlying dynamics. For stable state-affine systems driven by independent and identically distributed inputs, we further show that the individual capacities and the capacities of entire sectors associated with additive gradings can be determined exactly from the dynamical map through generalized Lyapunov equations, without generating reservoir trajectories or truncating the space of target functions. Although motivated and illustrated by quantum reservoir computing, the framework is equally applicable to classical state-affine reservoirs. Its extension to restricted and noisy readouts further distinguishes the computational capabilities generated by the dynamics from those that are experimentally accessible.

By solving the direct problem of deriving computational structure from physical dynamics, our framework opens the way to the inverse problem: identifying the physical dynamics that realize desired computational properties. Rather than optimizing reservoir architectures empirically on selected tasks, one could engineer their dynamics to achieve prescribed capacity profiles. This perspective complements recent developments in the design and training of physical neural networks~\cite{Wanjura2024,Wanjura2025,Momeni2025}, while providing a task-independent approach to the engineering of physical computing systems. A complementary direction is to develop experimental methods for accessing graded capacities without prior knowledge of the dynamical map, building on recent advances in the estimation of information processing capacities~\cite{RamachandranMassar2026}.

At a more fundamental level, our framework raises the question of which computational structures are accessible to different classes of physical dynamics and which physical mechanisms govern the distribution of capacity across function space. Recent advances in autonomous quantum machines illustrate how specific microscopic mechanisms can be exploited to engineer collective functional properties, as exemplified by the emergence of temporal correlations rooted in the Pauli exclusion principle in quantum clocks~\cite{MeierClocks2026}. It would be particularly interesting to investigate whether analogous quantum mechanisms can be harnessed to engineer specific computational properties of reservoirs. This question also connects to ongoing investigations into the classical simulability of quantum machine learning models~\cite{Cerezo2025}. By providing a common mathematical description of classical and quantum state-affine reservoirs, our framework offers a starting point for identifying which computational structures are accessible to classical and quantum dynamics, and at what resource cost.

Understanding the physical resources required to realize a given computational structure constitutes another fundamental direction. Recent advances in thermodynamic computing have demonstrated how dissipation, stochasticity, and non-equilibrium dynamics can be harnessed for computation and learning~\cite{LipkaBartosik2024,LipkaBartosik2026,SudermanRubino2026,Aifer2024}. In parallel, recent works on autonomous quantum computation and thermodynamic computing have addressed the physical limitations of computation and the trade-offs between energy, time, and accuracy~\cite{MeierAQPU2026,Rolandi2026,Cenedese2026}. Our framework brings a complementary perspective to these investigations by resolving computational capabilities into sectors associated with distinct computational properties. This raises the question of whether different forms of information processing entail fundamentally different physical costs, and whether these costs impose constraints on the distribution of computational capacities. Equally important is the cost of accessing these capabilities experimentally. In particular, it remains to be established whether, as the size of a quantum reservoir increases, its useful computational capacities can still be resolved with a realistic measurement budget.

Several challenges remain, including the scalability of the analytical approach to larger systems and its extension to temporally correlated inputs and measurement back-action. More broadly, by making computational structure accessible directly from physical dynamics, our framework opens a route towards addressing three fundamental questions within a common perspective: what physical systems can compute, how they can be engineered to compute it, and what physical resources such computation requires. \\

\section*{Data Availability}
The code and data that support the findings of this article are openly available~\cite{JeanfavreCode2026}.

\section*{Acknowledgements}

MJ and GH acknowledge support from the University of Geneva and the Geneva Quantum Centre. In addition, GH especially thanks the Sandoz Foundation for support through the FPFS-Monique de Meuron program for academic promotion. DM acknowledges support from the European Union (ERC, qDynnet, 101 076 898).

\section*{AI Use Disclosure}
Large language models were used in this work between March and December 2026: Claude (Anthropic; successive Claude models, mainly Claude Opus 5.5 in the final stages) and ChatGPT (OpenAI; successive GPT models). Under the direction of MJ, these tools wrote the numerical code and the scripts that produce the figures, helped to carry out and check derivations and proofs in the main text and the appendices, assisted with the literature search and helped to draft the appendices. The main text was written by all authors. All derivations were checked by the authors. The authors take full responsibility for the content of this article.

\appendix

%sssssssssssssssssssssssssssssssssssssssssssssssssssssssssssssssssssssssssssssssssssssssssssssss

\section{Capacity as a projection and covariance form}
\label{app:geometry}

This appendix details the steps behind Sec.~\ref{sec:capacities}; the first two subsections are standard~\cite{Dambre2012,Hastie2009}. Throughout, $\bphi\in\mathbb R^m$ denotes the vector of centered features and $f$ a centered target of nonzero variance, both square-integrable functions of the input sequence.

\subsection{Centering}
\label{app:centring}

Let $\tilde{\bphi}$ and $\tilde f$ be the features and the target before centering, and $\bphi:=\tilde{\bphi}-\E_{\bu}[\tilde{\bphi}]$ and $f:=\tilde f-\E_{\bu}[\tilde f]$ their centered versions. We denote by $\mathrm{MSE}(\tilde f;\bw,w_0)$ the mean square error of the affine readout $\bw^\top\tilde{\bphi}+w_0$ for the target $\tilde f$, and by $\mathrm{MSE}(f;\bw):=\E_{\bu}\big[(f-\bw^\top\bphi)^2\big]$ that of the linear readout $\bw^\top\bphi$ for the target $f$. Separating the centered parts from the means,
\begin{equation}
\begin{aligned}
&\mathrm{MSE}(\tilde f;\bw,w_0):=\E_{\bu}\big[(\tilde f-\bw^\top\tilde{\bphi}-w_0)^2\big]\\
&=\E_{\bu}\Big[\big((f-\bw^\top\bphi)+(\E_{\bu}[\tilde f]-\bw^\top\E_{\bu}[\tilde{\bphi}]-w_0)\big)^2\Big]\\
&=\mathrm{MSE}(f;\bw)+\big(\E_{\bu}[\tilde f]-\bw^\top\E_{\bu}[\tilde{\bphi}]-w_0\big)^2 ,
\end{aligned}
\label{eq:app-centring}
\end{equation}
the cross term vanishing because $f$ and $\bphi$ are centered. The second term is nonnegative and vanishes for the bias
\begin{equation}
w_0=\E_{\bu}[\tilde f]-\bw^\top\E_{\bu}[\tilde{\bphi}] .
\label{eq:app-bias}
\end{equation}
For every $\bw$, the error of the affine readout is therefore minimal at this bias, where it equals that of the linear readout, so that
\begin{equation}
\min_{\bw,w_0}\mathrm{MSE}(\tilde f;\bw,w_0)=\min_{\bw}\mathrm{MSE}(f;\bw) .
\end{equation}
The best affine readout of $\tilde{\bphi}$ thus has the error of the best linear readout of $\bphi$, and we can work with centered features and targets without loss of generality.

\subsection{Optimal readout}
\label{app:optimal}

We recall the standard least-squares results used in the main text~\cite{Dambre2012,Hastie2009,Penrose1956}. Expanding the square in $\mathrm{MSE}(f;\bw)$, with $\bc_f=\E_{\bu}[\bphi f]$ and $\Sigma=\E_{\bu}[\bphi\bphi^\top]$,
\begin{equation}
\mathrm{MSE}(f;\bw)=\|f\|^2-2\,\bw^\top\bc_f+\bw^\top\Sigma\,\bw .
\label{eq:app-quadratic}
\end{equation}
Since $\Sigma$ is positive semidefinite, this is a convex function of $\bw$. Its gradient, using that $\Sigma$ is symmetric,
\begin{equation}
\nabla_{\bw}\mathrm{MSE}(f;\bw)=-2\,\bc_f+2\,\Sigma\,\bw ,
\end{equation}
vanishes at the solutions of the normal equations
\begin{equation}
\Sigma\,\bw=\bc_f ,
\label{eq:app-normal}
\end{equation}
which are therefore the minimizers of $\mathrm{MSE}(f;\bw)$. Among these solutions, we take the one of minimal norm~\cite{Penrose1956},
\begin{equation}
\bw_f=\Sigma^+\bc_f ,
\label{eq:app-optimal-w}
\end{equation}
which is the optimal readout of Eq.~\eqref{eq:f_reconst}. Inserting it into Eq.~\eqref{eq:app-quadratic}, with $\Sigma^+\Sigma\Sigma^+=\Sigma^+$,
\begin{equation}
\min_{\bw}\mathrm{MSE}(f;\bw)=\|f\|^2-\bc_f^\top\Sigma^+\bc_f .
\end{equation}
Dividing by $\|f\|^2$ gives $\mathrm{NMSE}(f)$, Eq.~\eqref{eq:NMSE}, and $C(f)=1-\mathrm{NMSE}(f)$ is Eq.~\eqref{eq:capacity}.

\subsection{Projector}
\label{app:projection}

We verify that the correlation operator $\mathcal Xf:=\E_{\bu}[\bphi f]=\bc_f$ gives the formulas of Sec.~\ref{sec:covariances}.\\

\paragraph{Adjoint.}
The adjoint $\mathcal X^*:\mathbb R^m\to\Hcal$ is defined by
\begin{equation}
\bw^\top\mathcal Xf=\langle\mathcal X^*\bw,f\rangle
\qquad\text{for all } \bw\in\mathbb R^m,\ f\in\Hcal ,
\label{eq:app-adjoint-def}
\end{equation}
with the Euclidean product on the left and the inner product~\eqref{eq:inner-product} of $\Hcal$ on the right.

For any $\bw$ and $f$, the definition of $\mathcal X$ and the linearity of the expectation give
\begin{equation}
\bw^\top\mathcal Xf=\bw^\top\E_{\bu}[\bphi f]=\E_{\bu}\big[(\bw^\top\bphi)f\big]=\langle\bw^\top\bphi,f\rangle .
\label{eq:app-adjoint}
\end{equation}
Comparing with Eq.~\eqref{eq:app-adjoint-def},
\begin{equation}
\mathcal X^*\bw=\bw^\top\bphi,
\end{equation}
the adjoint sends a readout vector to the function it produces. Its range is therefore the reservoir subspace, $\Rcal=\operatorname{range}\mathcal X^*$.\\

\paragraph{Covariance and rank.}
Applying $\mathcal X$ to $\mathcal X^*\bw=\bw^\top\bphi$,
\begin{equation}
\mathcal X\mathcal X^*\bw=\E_{\bu}\big[\bphi\,(\bw^\top\bphi)\big]=\E_{\bu}[\bphi\,\bphi^\top]\,\bw=\Sigma\,\bw ,
\label{eq:app-gram}
\end{equation}
so that $\Sigma=\mathcal X\mathcal X^*$.

Moreover, $\bw^\top\Sigma\,\bw=\|\mathcal X^*\bw\|^2$, so $\Sigma$ and $\mathcal X^*$ have the same kernel, hence the same rank. Since the range of $\mathcal X^*$ is $\Rcal$,
\begin{equation}
R=\dim\Rcal=\rank\Sigma.
\end{equation}

\paragraph{Projector.}
We show that training the readout is equivalent to projecting the target onto the reservoir subspace. The optimal readout $\bw_f$ minimizes $\mathrm{MSE}(f;\bw)$, and thus attains $\mathrm{NMSE}(f)$, Eq.~\eqref{eq:NMSE}. The reconstructed function is $\hat f=\bw_f^\top\bphi$, which lies in $\Rcal$. The residual $f-\hat f$ is orthogonal to every element $\bv^\top\bphi$ of $\Rcal$,
\begin{equation}
\E_{\bu}\big[(\bv^\top\bphi)(f-\hat f)\big]=\bv^\top\big(\bc_f-\Sigma\,\bw_f\big)=0 ,
\end{equation}
where we used the normal equations~\eqref{eq:app-normal}. Hence $f-\hat f\in\Rcal^\perp$. The decomposition $f=\hat f+(f-\hat f)$ thus splits $f$ into a part in $\Rcal$ and a part orthogonal to $\Rcal$. By uniqueness of this decomposition, $\hat f$ is the orthogonal projection of $f$ onto $\Rcal$,
\begin{equation}
\hat f=\bw_f^\top\bphi=\Pi_\Rcal f .
\label{eq:app-fhat}
\end{equation}
Computing the NMSE is therefore equivalent to projecting the target onto $\Rcal$.

\subsection{Graded capacities}
\label{app:graded}

We show that the two expressions of the graded capacity in Eq.~\eqref{eq:Ck_def} coincide, and that the graded covariance~\eqref{eq:Sigmak_def} takes the form~\eqref{eq:Sigmak}.\\

\paragraph{Capacity of a sector.}
We show that the sum of the capacities over an orthonormal basis $\{e_{k,\alpha}\}_\alpha$ of the sector $\Hcal_k$ equals $\tr[\Pi_\Rcal\Pi_k]$, and therefore does not depend on the basis. We complete it into an orthonormal basis of the full space $\Hcal$ with an orthonormal basis $\{e^\perp_\beta\}_\beta$ of the orthogonal complement $\Hcal_k^\perp$. The projector onto $\Hcal_k$ keeps the first vectors and annihilates the others,
\begin{equation}
\Pi_k\,e_{k,\alpha}=e_{k,\alpha},\qquad \Pi_k\,e^\perp_\beta=0 .
\label{eq:app-Pik-e}
\end{equation}
The trace of an operator on $\Hcal$ is the sum of its diagonal elements over any orthonormal basis of $\Hcal$. In the basis $\{e_{k,\alpha}\}_\alpha\cup\{e^\perp_\beta\}_\beta$,
\begin{equation}
\begin{aligned}
\tr[\Pi_\Rcal\Pi_k]
&=\sum_\alpha\langle e_{k,\alpha},\Pi_\Rcal\Pi_k\,e_{k,\alpha}\rangle\\
&\quad+\sum_\beta\langle e^\perp_\beta,\Pi_\Rcal\Pi_k\,e^\perp_\beta\rangle\\
&=\sum_\alpha\langle e_{k,\alpha},\Pi_\Rcal\,e_{k,\alpha}\rangle\\
&=\sum_\alpha\|\Pi_\Rcal\,e_{k,\alpha}\|^2
=\sum_\alpha C(e_{k,\alpha}) ,
\end{aligned}
\label{eq:app-Ck-trace}
\end{equation}
where the second equality uses Eq.~\eqref{eq:app-Pik-e}, the third $\Pi_\Rcal^*=\Pi_\Rcal=\Pi_\Rcal^2$, and the last Eq.~\eqref{eq:angle} with $\|e_{k,\alpha}\|=1$. The left-hand side depends only on the sector $\Hcal_k$, through $\Pi_k$, and not on the basis chosen in it.
\\

\paragraph{Graded covariance.}
We show that the graded covariance, defined in Eq.~\eqref{eq:Sigmak_def} as the covariance of the components of the features in $\Hcal_k$, takes the form $\Sigma_k=\mathcal X\,\Pi_k\,\mathcal X^*$.

The projector $\Pi_k$ acts componentwise on $\bphi$, each feature being an element of $\Hcal$. It is linear, so it commutes with the readout, and since $\mathcal X^*\bw=\bw^\top\bphi$,
\begin{equation}
  \Pi_k(\bw^\top\bphi)=\bw^\top\Pi_k\bphi=\Pi_k\mathcal X^*\bw .
  \label{eq:app-Pik-readout}
\end{equation}
Let $\bv,\bw\in\mathbb R^m$. By the definition~\eqref{eq:Sigmak_def} and Eq.~\eqref{eq:app-Pik-readout},
\begin{equation}
\begin{aligned}
  \bv^\top\Sigma_k\,\bw
  &=\E_{\bu}\big[(\Pi_k\,\bv^\top\bphi)(\Pi_k\,\bw^\top\bphi)\big]\\
  &=\langle\Pi_k\mathcal X^*\bv,\,\Pi_k\mathcal X^*\bw\rangle\\
  &=\langle\mathcal X^*\bv,\,\Pi_k\mathcal X^*\bw\rangle ,
\end{aligned}
\end{equation}
where the last equality uses $\Pi_k^*=\Pi_k=\Pi_k^2$. Finally, the definition~\eqref{eq:app-adjoint-def} of the adjoint, applied to the function $\Pi_k\mathcal X^*\bw$, gives
\begin{equation}
  \langle\mathcal X^*\bv,\,\Pi_k\mathcal X^*\bw\rangle
  =\bv^\top\mathcal X\,\Pi_k\,\mathcal X^*\bw .
  \label{eq:app-Sigmak}
\end{equation}
Since this holds for all $\bv,\bw\in\mathbb R^m$,
\begin{equation}
  \Sigma_k=\mathcal X\,\Pi_k\,\mathcal X^* ,
\end{equation}
which is Eq.~\eqref{eq:Sigmak}.

\section{State-affine system}
\label{app:sas}
This appendix details the steps behind Sec.~\ref{sec:computation} for a centered state-affine system, Eq.~\eqref{eq:sas}. We construct its stationary state, compare the convergence criterion~\eqref{eq:stability} with other stability conditions, show that any state-affine system can be centered, and derive the coefficients of the stationary state in the polynomial chaos basis. Nothing here is specific to quantum reservoirs.

\subsection{Stationary state}
\label{app:stationary-state}

We prove the second-moment identities~\eqref{eq:moments} of Sec.~\ref{sec:sas} and the construction of the stationary state of Sec.~\ref{sec:stationary_state}. We write Eq.~\eqref{eq:unroll} for a reservoir prepared at time $t-J$ in a square-integrable state $\vect{z}$, independent of the subsequent inputs,
\begin{equation}
  \bx_t^{(J,\vect{z})}=\sum_{j=1}^{J}\vect{\xi}_{t,j}+M_J\vect{z} ,
  \label{eq:app-unroll}
\end{equation}
with $M_J:=A(u_{t-1})\cdots A(u_{t-J})$ and $M_0=\id$, so that $\vect{\xi}_{t,j}=M_{j-1}\bb(u_{t-j})$. Norms of random vectors are $L^2$ norms, $\|\vect{Y}\|^2:=\E\big[\|\vect{Y}\|_2^2\big]$.\\

\paragraph{Second-moment identities.} All identities follow from one mechanism: the oldest input enters the product at one end only, and is independent of everything else, so that it can be averaged first. For the remainder, $M_J\vect{z}=M_{J-1}A(u_{t-J})\vect{z}$, where $u_{t-J}$ is independent of $\vect{z}$ and of $M_{J-1}$, which only involves the more recent inputs $u_{t-1},\dots,u_{t-J+1}$. Averaging first over $\vect{z}$ and $u_{t-J}$ makes the definition of $\T$, Eq.~\eqref{eq:TQ}, appear,
\begin{equation}
\begin{aligned}
&\E\big[M_J\vect{z}\vect{z}^\top M_J^\top\big]\\
&\quad=\E\Big[M_{J-1}\,\E_u\big[A(u)\,\E[\vect{z}\vect{z}^\top]\,A(u)^\top\big]\,M_{J-1}^\top\Big]\\
&\quad=\E\Big[M_{J-1}\,\T\big[\E[\vect{z}\vect{z}^\top]\big]\,M_{J-1}^\top\Big] .
\end{aligned}
\label{eq:app-one-step}
\end{equation}
The right-hand side has the same form as the left-hand side, with one propagator less and $\E[\vect{z}\vect{z}^\top]$ replaced by $\T\big[\E[\vect{z}\vect{z}^\top]\big]$. Repeating this step $J$ times gives
\begin{equation}
  \E\big[M_J\vect{z}\vect{z}^\top M_J^\top\big]=\T^J\big[\E[\vect{z}\vect{z}^\top]\big].
  \label{eq:app-MJ}
\end{equation}
Taking the trace, with $\tr[\bv\bv^\top]=\|\bv\|_2^2$, yields
\begin{equation}
  \|M_J\vect{z}\|^2=\tr\Big[\T^J\big[\E[\vect{z}\vect{z}^\top]\big]\Big].
  \label{eq:app-MJ-trace}
\end{equation}
The contribution of an input, $\vect{\xi}_{t,j}=M_{j-1}\bb(u_{t-j})$, has the same form as $M_J\vect{z}$, with $j-1$ propagators and the source $\bb(u_{t-j})$ in place of the preparation: it is independent of the more recent inputs, with zero mean and second moment $\E_u[\bb(u) \bb(u)^\top]=Q$. Hence
\begin{equation}
  \E\big[\vect{\xi}_{t,j}\vect{\xi}_{t,j}^\top\big]=\T^{j-1}[Q] .
  \label{eq:app-xi-diag}
\end{equation}
For $j<k$, the oldest input of the pair is $u_{t-k}$, which enters
$\vect{\xi}_{t,j}\vect{\xi}_{t,k}^\top$ only through $\bb(u_{t-k})^\top$.
Averaging over it first gives
\begin{equation}
  \E\big[\vect{\xi}_{t,j}\vect{\xi}_{t,k}^\top\big]=\E\big[\vect{\xi}_{t,j}\,\E_{u_{t-k}}[\bb(u_{t-k})]^\top M_{k-1}^\top\big]=0,
  \label{eq:app-xi-offdiag}
\end{equation}
and the case $j>k$ follows by transposition. Thus the terms $\vect{\xi}_{t,j}$
have finite second moments and are uncorrelated across delays, which
establishes Eq.~\eqref{eq:moments}.\\

\paragraph{Convergence of the input series.} From now on, we assume the convergence criterion~\eqref{eq:stability}. Because $\T$ acts on a finite-dimensional space, $\spr(\T)<1$ implies that $\id-\T$ is invertible and
\begin{equation}
  \T^m\longrightarrow0
  \qquad (m\to\infty)
  \label{eq:app-power-decay}
\end{equation}
in operator norm~\cite{HornJohnson2013}. For $K>J$, the second-moment identities give
\begin{equation}
\begin{aligned}
\Big\|\sum_{j=1}^{K}\vect{\xi}_{t,j}-&\sum_{j=1}^{J}\vect{\xi}_{t,j}\Big\|^2
=\Big\|\sum_{j=J+1}^{K}\vect{\xi}_{t,j}\Big\|^2\\
&=\sum_{j=J+1}^{K}\|\vect{\xi}_{t,j}\|^2
=\sum_{j=J+1}^{K}\tr\big[\T^{j-1}[Q]\big]\\
&=\tr\big[(\T^J-\T^K)(\id-\T)^{-1}[Q]\big] ,
\end{aligned}
\label{eq:app-cauchy}
\end{equation}
where the second equality holds because the $\vect{\xi}_{t,j}$ are uncorrelated across delays, Eq.~\eqref{eq:app-xi-offdiag}, so that the cross terms of the squared norm vanish, and the last equality is the finite geometric-series identity. Taking the limit $J,K\to\infty$, the right-hand side tends to zero. Hence the partial sums $\sum_{j=1}^{J}\vect{\xi}_{t,j}$ form a Cauchy sequence in $L^2$. By completeness, they have a limit,
\begin{equation}
  \bx_t:=\lim_{J\to\infty}\sum_{j=1}^{J}\vect{\xi}_{t,j}=\sum_{j\ge1}\vect{\xi}_{t,j},
  \label{eq:app-series-limit}
\end{equation}
with finite second moment and zero mean.\\

\paragraph{Forgetting the preparation.} For every initial state $\vect{z}$ independent of the driving inputs, Eqs.~\eqref{eq:app-MJ-trace} and~\eqref{eq:app-power-decay} give
\begin{equation}
  \|M_J\vect{z}\|^2=\tr\Big[\T^J\big[\E[\vect{z}\vect{z}^\top]\big]\Big]\longrightarrow0.
  \label{eq:app-forget}
\end{equation}
Combining this with Eq.~\eqref{eq:app-unroll}, and using $\|\vect a+\vect b\|\le\|\vect a\|+\|\vect b\|$,
\begin{equation}
  \begin{aligned}
    \big\|\bx_t^{(J,\vect{z})}-\bx_t\big\|
    &\le \Big\|\sum_{j=1}^{J}\vect{\xi}_{t,j}-\bx_t\Big\|\\
    &\quad+\,\|M_J\vect{z}\|\longrightarrow0.
  \end{aligned}
  \label{eq:app-preparation-limit}
\end{equation}
Thus every preparation approaches the same input-dependent limit $\bx_t$ in $L^2$. This is the echo-state property, in $L^2$. Moreover, since each $\vect{\xi}_{t,j}$ is the same function of $u_{t-1},\dots,u_{t-j}$ at every time, $\bx_t$ is the same function of the input sequence at every time $t$, and, since the inputs are i.i.d., its law does not depend on $t$. It is therefore the stationary state of Eq.~\eqref{eq:stationary-t}.\\

\paragraph{Contribution of remote inputs.} Letting $K\to\infty$ in Eq.~\eqref{eq:app-cauchy} gives
\begin{equation}
  \begin{aligned}
    \Big\|\bx_t-\sum_{j=1}^{J}\vect{\xi}_{t,j}\Big\|^2
    &=\sum_{m\ge J}\tr\big[\T^m[Q]\big]\\
    &=\tr\big[\T^J[(\id-\T)^{-1}[Q]]\big]\longrightarrow0.
  \end{aligned}
  \label{eq:fmp}
\end{equation}
Thus the stationary state can be approximated in $L^2$ using only the last $J$ inputs. This is the fading-memory property, in $L^2$: the contribution of remote inputs fades.

\subsection{Relation to other stability conditions}
\label{app:contraction}

Condition~\eqref{eq:stability} lies between two other conditions: uniform contraction, under which the echo-state property is usually established, and stability of the mean dynamics, $\spr(\bar A)<1$, which the centering of App.~\ref{app:centring-sas} and the graded Lyapunov equations require.

Uniform contraction, $\sup_u\|A(u)\|\le q<1$ in some operator norm, implies condition~\eqref{eq:stability}. Indeed, the product of $J$ propagators then satisfies $\|M_J\|\le q^J$, so that $\T^J[X]=\E[M_JXM_J^\top]$, Eq.~\eqref{eq:app-MJ}, decays as $q^{2J}$, up to a constant independent of $J$ set by the choice of norm. The spectral radius formula then gives
\begin{equation}
\spr(\T)\le q^2<1 .
\label{eq:contraction-bound}
\end{equation}

Condition~\eqref{eq:stability} in turn implies stability of the mean dynamics. Since the inputs are independent, $\E[M_J]=\bar A^J$, and for any vector $\bv$, Jensen's inequality and Eq.~\eqref{eq:app-MJ} give
\begin{equation}
\|\bar A^J\bv\|_2^2 \le \|M_J\bv\|^2 = \tr[\T^J[\bv\bv^\top]] \le \|\T^J\|_1\,\|\bv\|_2^2 ,
\end{equation}
with $\|\cdot\|_1$ the trace norm and the norm it induces on maps, since $\|\bv\bv^\top\|_1=\|\bv\|_2^2$. Hence $\|\bar A^J\|_2^2\le\|\T^J\|_1$, and the spectral radius formula gives
\begin{equation}
\spr(\bar A)^2\le\spr(\T) .
\label{eq:mean-bound}
\end{equation}

\subsection{Centering}
\label{app:centring-sas}

A state-affine system
\begin{equation}
  \tilde\bx_t = A(u_{t-1})\,\tilde\bx_{t-1} + \boldsymbol\beta(u_{t-1}),
  \label{eq:sas-uncentered}
\end{equation}
with in general $\E_u[\boldsymbol\beta(u)]\neq0$, is brought to the centered form~\eqref{eq:sas} by a constant shift of the state. With the mean propagator $\bar A=\E_u[A(u)]$ and $\bar{\boldsymbol\beta} := \E_u[\boldsymbol\beta(u)]$, the shift requires $\id-\bar A$ to be invertible, which holds since $\spr(\bar A)^2\le\spr(\T)<1$, Eq.~\eqref{eq:mean-bound}.

We therefore define $\bar\bx$ as the unique solution of $\bar\bx = \bar A\bar\bx + \bar{\boldsymbol\beta}$,
\begin{equation}
  \bar\bx := (\id-\bar A)^{-1}\bar{\boldsymbol\beta},
\end{equation}
and the shifted state $\bx_t := \tilde\bx_t - \bar\bx$. Substituting $\tilde\bx_t = \bx_t + \bar\bx$ into Eq.~\eqref{eq:sas-uncentered},
\begin{align}
  \bx_t &= A(u_{t-1})\,\bx_{t-1} + \bb(u_{t-1}), \nonumber\\
  \bb(u) &:= A(u)\bar\bx + \boldsymbol\beta(u) - \bar\bx,
\end{align}
with the same propagator, hence the same $\T$, and a centered source, $\E_u[\bb(u)] = \bar A\bar\bx + \bar{\boldsymbol\beta} - \bar\bx = 0$. This is the centered system~\eqref{eq:sas}, whose stationary state has zero mean (App.~\ref{app:stationary-state}). The original system therefore has a stationary state as well, $\tilde\bx = \bx + \bar\bx$, with mean $\E[\tilde\bx]=\bar\bx$.

\subsection{Coefficients of the stationary state}
\label{app:paths}

Let $\bn\neq\mathbf 0$ and $J=\jmax(\bn)$, the position of its oldest input. Inserting $\bx=\sum_{j\ge1}\vect\xi_j$, Eq.~\eqref{eq:stationary}, into $\bc_{\bn}=\E_{\bu}[\bx P_{\bn}]$,
\begin{equation}
  \bc_{\bn}=\sum_{j\ge1}\E_{\bu}\big[\vect\xi_j P_{\bn}\big] .
  \label{eq:app-cn-sum}
\end{equation}
In each term, we group the factors by input,
\begin{equation}
\begin{aligned}
  \vect\xi_jP_{\bn}
  ={}&\big[A(u_{-1})P_{n_1}(u_{-1})\big]\cdots\big[A(u_{-j+1})P_{n_{j-1}}(u_{-j+1})\big]\\
  &\times\big[\bb(u_{-j})P_{n_j}(u_{-j})\big]\prod_{i>j}P_{n_i}(u_{-i}) .
\end{aligned}
\end{equation}
Each bracket depends on a single input. Since the inputs are independent, the expectation of the product is the product of the expectations, in the same order, and Eq.~\eqref{eq:channels} gives
\begin{equation}
  \E_{\bu}\big[\vect\xi_jP_{\bn}\big]=A_{n_1}\cdots A_{n_{j-1}}\,\bb_{n_j}\prod_{i>j}\E_u[P_{n_i}] ,
\end{equation}
and $\E_u[P_n]=\delta_{n,0}$. If $j<J$, the factor $\E_u[P_{n_J}]$ vanishes, since $n_J\neq0$. If $j>J$, then $n_j=0$ and $\bb_0=\E_u[\bb]=0$, since the source is centered. If $j=J$, all entries beyond $J$ vanish and the product equals one. Only $j=J$ contributes, and
\begin{equation}
  \bc_{\bn}=A_{n_1}\cdots A_{n_{J-1}}\,\bb_{n_J},
\end{equation}
which is Eq.~\eqref{eq:path-terms}.

\section{Quantum reservoirs as centered state-affine systems}
\label{app:quantum}

App.~\ref{app:stationary-state} applies to any centered state-affine system~\eqref{eq:sas}. We show here how a quantum reservoir, defined by its channels $\Phi_u$, is brought to this form. We write it as a state-affine system (App.~\ref{app:bloch}) and center it by a shift of the state (App.~\ref{app:mean-state}).

\subsection{Generalized Bloch representation}
\label{app:bloch}

A density matrix is first written as a real vector. Let $D$ be the dimension of the Hilbert space and $\{\Lambda_k\}_{k=1}^{N}$, $N=D^2-1$, an orthonormal basis of the traceless Hermitian operators, $\tr[\Lambda_k\Lambda_l]=\delta_{kl}$; for qubits we take the Pauli strings divided by $\sqrt D$. A state is then
\begin{equation}
\rho=\frac{\id}{D}+\sum_{k=1}^{N}\tilde x_k\,\Lambda_k ,\qquad \tilde x_k=\tr[\rho\,\Lambda_k] ,
\label{eq:app-bloch}
\end{equation}
with $\tilde{\bx}\in\mathbb R^N$ its generalized Bloch vector. Since $\Phi_u$ is linear and preserves Hermiticity and the trace, inserting this form into $\rho_{t+1}=\Phi_{u_t}(\rho_t)$ and projecting onto $\Lambda_k$ gives~\cite{Grigoryeva2018,MartinezPenaOrtega2023}
\begin{equation}
\begin{gathered}
\tilde{\bx}_{t+1}=A(u_t)\,\tilde{\bx}_t+\vect{\beta}(u_t),\\
A_{kl}(u)=\tr[\Lambda_k\Phi_u(\Lambda_l)],\qquad
\beta_k(u)=\tfrac1D\tr[\Lambda_k\Phi_u(\id)] .
\end{gathered}
\label{eq:sas-general}
\end{equation}
The propagator $A(u)$ is the action of the channel on the traceless part of the state, and the source $\vect{\beta}(u)$ is the image of the identity. This is a state-affine system, but its source has in general a nonzero mean, i.e. it is not centered.

\subsection{Mean state and centered coordinates}
\label{app:mean-state}

The Bloch representation~\eqref{eq:sas-general} has the form~\eqref{eq:sas-uncentered}, and App.~\ref{app:centring-sas} centers it. Since the average channel $\E_u[\Phi_u]$ acts on Bloch vectors as $\tilde\bx\mapsto\bar A\tilde\bx+\bar{\boldsymbol\beta}$, the shift $\bar\bx$ is the Bloch vector of its fixed point, the mean state
\begin{equation}
  \bar\rho := \E[\rho_t] = \frac{\mathds 1}{D} + \sum_{k=1}^N \bar x_k\Lambda_k, \qquad \bar\rho = \E_u\Phi_u(\bar\rho),
  \label{eq:mean-state}
\end{equation}
and the centered state gives the density matrix as
\begin{equation}
  \rho_t = \bar\rho + \sum_{k=1}^N x_{t,k}\Lambda_k .
  \label{eq:rho-x}
\end{equation}

\section{Capacity of an arbitrary target}

\label{app:target}

We derive the capacity of any function $f\in\Hcal$, for instance a NARMA task, from the coefficients $\bc_{\bn}$ and the covariance $\Sigma$ of Sec.~\ref{sec:ipc}. H\"ulser \emph{et al.}~\cite{Hulser2023} asked whether the individual capacities of the polynomial chaos basis predict the performance of a reservoir on a given task. They expanded the target function $f$ in the polynomial basis and approximated its capacity by a weighted sum of the individual capacities. We show that this sum is only the diagonal part of an exact expression, whose off-diagonal part does not vanish in general.\\

\paragraph{Capacity of a target.}
We expand $f$ as in Eq.~\eqref{eq:poly_expansion}, with $f_{\bn}=\langle P_{\bn},f\rangle$. The correlation of the target with the state is $\bc_f=\sum_{\bn}f_{\bn}\bc_{\bn}$. Equation~\eqref{eq:capacity} then becomes
\begin{equation}
  C(f)=\frac{1}{\|f\|^2}\sum_{\bn,\bn'}f_{\bn}K_{\bn\bn'}f_{\bn'},
  \qquad
  K_{\bn\bn'}:=\bc_{\bn}^{\top}\Sigma^+\bc_{\bn'} .
  \label{eq:kernel}
\end{equation}
By Eq.~\eqref{eq:projector}, $K_{\bn\bn'}=\langle P_{\bn},\Pi_\Rcal P_{\bn'}\rangle$: the kernel $K$ is the projector $\Pi_\Rcal$ written in the basis $\{P_{\bn}\}$. It separates the target from the reservoir. The coefficients $f_{\bn}$ depend only on the target and the input law, while $K$ depends only on the reservoir, so that changing the target requires no new reservoir calculation. The kernel has infinitely many entries, so in practice, the sums run over a finite set of basis functions.\\

\paragraph{Diagonal and off-diagonal parts.}
The diagonal of $K$ contains the individual capacities, $K_{\bn\bn}=C_{\bn}$, Eq.~\eqref{eq:ipc}. Splitting Eq.~\eqref{eq:kernel} accordingly,
\begin{equation}
  C(f)=\sum_{\bn}\frac{f_{\bn}^2}{\|f\|^2}\,C_{\bn}
  +\sum_{\bn\neq\bn'}\frac{f_{\bn}f_{\bn'}}{\|f\|^2}\,K_{\bn\bn'} ,
  \label{eq:diag-split}
\end{equation}
where the first term is the estimate of Ref.~\cite{Hulser2023}, built from the individual capacities alone. Since $\Pi_\Rcal$ is an orthogonal projector, $K$ is symmetric and idempotent, and the diagonal entries of $K^2=K$ read
\begin{equation}
\begin{aligned}
  C_{\bn}=(K^2)_{\bn\bn}&=\sum_{\bn'}K_{\bn\bn'}^2\\
  &=C_{\bn}^2+\sum_{\bn'\neq\bn}K_{\bn\bn'}^2 ,
\end{aligned}
\end{equation}
so that
\begin{equation}
  \sum_{\bn'\neq\bn}K_{\bn\bn'}^2=C_{\bn}\,(1-C_{\bn}) .
  \label{eq:app-offdiag}
\end{equation}
The off-diagonal term of Eq.~\eqref{eq:diag-split} thus vanishes for every target if and only if every individual capacity is $0$ or $1$, that is, if every basis function lies either in $\Rcal$ or in $\Rcal^\perp$. This is not the case in general. The individual capacities alone therefore do not determine the capacity of a given target, whereas the kernel does.

\subsection{Application to NARMA}
\label{app:narma}

We apply Eq.~\eqref{eq:kernel} to the standard NARMA($L$) target of Refs.~\cite{Sannia2024,AtiyaParlos2000},
\begin{equation}
  y_t=0.3\,y_{t-1}+0.05\,y_{t-1}\sum_{j=1}^{L}y_{t-j}+1.5\,\tilde u_{t-L}\tilde u_{t-1}+0.1 ,
  \label{eq:narma}
\end{equation}
with $\tilde u=0.02\,u$, read at time $t+1$ as in Ref.~\cite{Sannia2024}, for the Lindblad reservoir of Sec.~\ref{sec:app_lindblad} at its reference point. Once centered, this target is not a basis function but a combination of many of them. The target contains the linear terms $P_1(u_{-j})$, $j\ge2$, which carry most of its variance since the inputs are not centered, and the products $P_1(u_{-i})P_1(u_{-i-L+1})$, $i\ge2$, whose coefficients $f_{\bn}$ are fitted on a long input stream (App.~\ref{app:computation}). Table~\ref{tab:narma} compares the closed form, Eq.~\eqref{eq:kernel}, the estimate of Ref.~\cite{Hulser2023} from the individual capacities alone, and least-squares regression on simulated trajectories. The closed form agrees with the trajectories up to the finite-sample error of the regression. The individual capacities alone overestimate the capacity by $13$ to $27\%$, meaning that the off-diagonal term of Eq.~\eqref{eq:diag-split} is not negligible.
\begin{table}[h]
\begin{ruledtabular}
\begin{tabular}{rccc}
$L$ & Kernel & Individual capacities only & Trajectory \\
\hline
2  & 0.445 & 0.564 & 0.444 \\
5  & 0.367 & 0.433 & 0.366 \\
10 & 0.283 & 0.331 & 0.282 \\
15 & 0.247 & 0.280 & 0.246 \\
20 & 0.214 & 0.246 & 0.213 \\
\end{tabular}
\end{ruledtabular}
\caption{Capacity of the NARMA($L$) target, Eq.~\eqref{eq:narma}, for the Lindblad reservoir at its reference point: from the kernel, Eq.~\eqref{eq:kernel}, from the individual capacities alone, the first term of Eq.~\eqref{eq:diag-split}, and from least-squares regression on $T=2\times10^{5}$ simulated steps, evaluated on an independent stream and averaged over 100 input streams.}
\label{tab:narma}
\end{table}

\section{Moments of the gradings}
\label{app:moments}

This appendix derives the Lyapunov equations for the moments of a profile, Eq.~\eqref{eq:grading-moments}, announced in Sec.~\ref{sec:graded_lyapunov}. Summing the sectors one by one would require infinitely many of them, and a truncation. Instead, we build their weighted sum directly. With $C_k=\tr[\Sigma^+\Sigma_k]$, Eq.~\eqref{eq:Ck}, the moments read
\begin{equation}
  \langle k^q\rangle=\frac{1}{R}\tr\big[\Sigma^+\Sigma^{\langle q\rangle}\big],\qquad
  \Sigma^{\langle q\rangle}:=\sum_k k^q\,\Sigma_k ,
  \label{eq:Mq}
\end{equation}
with $\Sigma^{\langle0\rangle}=\sum_k\Sigma_k=\Sigma$.\\

\paragraph{Starting point.}
We start from Eq.~\eqref{eq:sector-split}, in which the bracket is $\Sigma_{k-\ell(n_1)}$. Writing $n$ for $n_1$,
\begin{equation}
  \Sigma_k=\sum_{n\ge0}A_n\,\Sigma_{k-\ell(n)}\,A_n^\top+\sum_{n\ge1\,\vert\,\ell(n)=k}\bb_n\bb_n^\top ,
  \label{eq:app-ungrouped}
\end{equation}
with $\Sigma_j=0$ for $j\le0$. We define the weighted maps
\begin{equation}
\begin{aligned}
  \T_r[X]&:=\sum_{n\ge0}\ell(n)^r A_nXA_n^\top=\sum_k k^r\,\T^{(k)}[X],\\
  Q_r&:=\sum_{n\ge1}\ell(n)^r\,\bb_n\bb_n^\top=\sum_k k^r\,Q^{(k)},
\end{aligned}
\label{eq:weighted-maps}
\end{equation}
with the groups of Eq.~\eqref{eq:grouped}. For $r=0$, with $\ell(n)^0=1$, they reduce to the single-input averages, $\T_0=\T$ and $Q_0=Q$ (Sec.~\ref{sec:graded_lyapunov}).\\

\paragraph{First moment.}
We multiply Eq.~\eqref{eq:app-ungrouped} by $k$ and sum over $k$,
\begin{equation}
  \Sigma^{\langle1\rangle}=\sum_{n\ge0}A_n\Big[\sum_k k\,\Sigma_{k-\ell(n)}\Big]A_n^\top+\sum_k k\!\!\sum_{n\ge1\,\vert\,\ell(n)=k}\!\!\bb_n\bb_n^\top .
\end{equation}
In the source term, each $n\ge1$ appears once, in the sector $k=\ell(n)$, with the weight $\ell(n)$, which gives $Q_1$. In the propagation term, at fixed $n$, we split the weight into the sector of the older part and the contribution of the most recent entry, $k=j+\ell(n)$ with $j=k-\ell(n)$. Since $\Sigma_j=0$ for $j\le0$,
\begin{equation}
  \sum_k k\,\Sigma_{k-\ell(n)}=\sum_{j\ge1}\big(j+\ell(n)\big)\,\Sigma_j=\Sigma^{\langle1\rangle}+\ell(n)\,\Sigma .
\end{equation}
Inserting this between $A_n$ and $A_n^\top$ and summing over $n$ gives $\T[\Sigma^{\langle1\rangle}]+\T_1[\Sigma]$, so that
\begin{equation}
  \Sigma^{\langle1\rangle}=\T\big[\Sigma^{\langle1\rangle}\big]+\T_1[\Sigma]+Q_1 .
  \label{eq:moment1}
\end{equation}
This is a Lyapunov equation with the same superoperator $\T$ as Eq.~\eqref{eq:lyapunov}. Since $\spr(\T)<1$, it has a unique solution.\\

\paragraph{Second moment.}
We proceed in the same way with the weight $k^2=\big(j+\ell(n)\big)^2=j^2+2\,\ell(n)\,j+\ell(n)^2$, so that $\sum_k k^2\,\Sigma_{k-\ell(n)}=\Sigma^{\langle2\rangle}+2\,\ell(n)\,\Sigma^{\langle1\rangle}+\ell(n)^2\,\Sigma$, and the source term gives $Q_2$. Hence
\begin{equation}
  \Sigma^{\langle2\rangle}=\T\big[\Sigma^{\langle2\rangle}\big]+2\,\T_1\big[\Sigma^{\langle1\rangle}\big]+\T_2[\Sigma]+Q_2 ,
  \label{eq:moment2}
\end{equation}
again a Lyapunov equation with the same $\T$, sourced by the lower moments. The variance of the profile follows as $\sigma_k^2=\tr[\Sigma^+\Sigma^{\langle2\rangle}]/R-\langle k\rangle^2$. Higher moments follow in the same way: expanding $k^q=\big(j+\ell(n)\big)^q$ by the binomial formula gives $\Sigma^{\langle q\rangle}=\sum_{p=0}^{q}\tbinom{q}{p}\,\T_{q-p}\big[\Sigma^{\langle p\rangle}\big]+Q_q$.\\

\paragraph{Truncation for the degree.}
For the delay and the multi-time order, the weighted maps are single-input averages, $\T_r=\T$ or $\T-\bar A\,\cdot\,\bar A^\top$, and $Q_r=Q$, computed exactly (Table~\ref{tab:weighted-maps}). For the degree, $\T_r[X]=\sum_{n\ge1}n^r A_nXA_n^\top$ and $Q_r=\sum_{n\ge1}n^r\,\bb_n\bb_n^\top$ are infinite series over the polynomial coefficients of $A(u)$ and $\bb(u)$, which must be truncated at a finite degree. 

\begin{table}[h]
\begin{ruledtabular}
\begin{tabular}{lccc}
Grading & $\ell(n)^r$ & $\T_r[X]$ & $Q_r$ \\
\hline
Delay $J$ & $1$ & $\T[X]$ & $Q$ \\[4pt]
Multi-time $S$ & $\mathds 1_{n\neq0}$ & $\T[X]-\bar AX\bar A^\top$ & $Q$ \\[4pt]
Degree $D$ & $n^r$ & $\sum_{n}n^r A_nXA_n^\top$ & $\sum_{n}n^r\,\bb_n\bb_n^\top$ \\
\end{tabular}
\end{ruledtabular}
\caption{Weighted maps of order $r\ge1$, Eq.~\eqref{eq:weighted-maps}, for the three gradings. They enter the moment equations~\eqref{eq:moment1} and~\eqref{eq:moment2}. For the delay and the multi-time order, they are single-input averages and do not depend on $r$. For the degree, they are series over the polynomial coefficients of the propagator and the source.}
\label{tab:weighted-maps}
\end{table}

\section{Profiles along the time-step sweep}
\label{app:profiles-dt}

\begin{figure*}[t]
\centering
\figpanel{0.325\textwidth}{a}{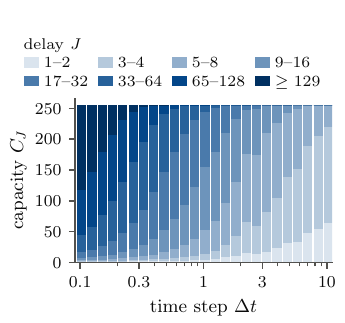}\hfill
\figpanel{0.325\textwidth}{b}{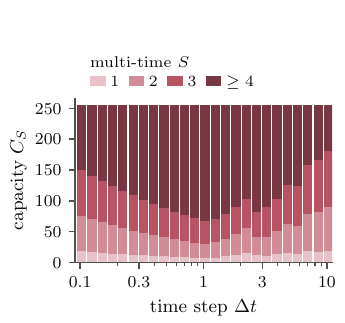}\hfill
\figpanel{0.325\textwidth}{c}{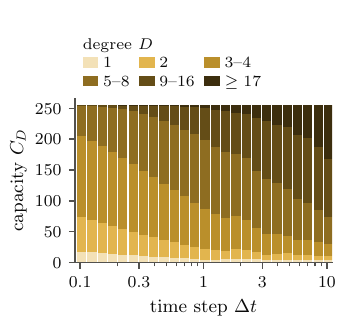}
\caption{Redistribution of the capacity by the time step at $\gamma=0.1$ ($n_q=4$, $h=1$, couplings of Eq.~\eqref{eq:app-couplings}): (a)~delay, (b)~multi-time and (c)~degree capacities against $\Delta t$, grouped in classes. The bars sum to $R=255$ at every $\Delta t$, and the class $D=1$ in (c) is the linear capacity.}
\label{fig:control_dt}
\end{figure*}

Figure~\ref{fig:control_dt} shows the full profiles behind the means of Fig.~\ref{fig:means_dt}, along a sweep of $\Delta t$ at $\gamma=0.1$, the other parameters being those of the reference reservoir (Sec.~\ref{sec:app_lindblad}). As the step grows, the delay capacity moves from long to short delays [Fig.~\ref{fig:control_dt}(a)] and the degree capacity from low to high degrees [Fig.~\ref{fig:control_dt}(c)], while the multi-time capacity concentrates on four input times or more at intermediate steps [Fig.~\ref{fig:control_dt}(b)]. 

\section{Symmetries and total capacity}
\label{app:symmetries}

This appendix derives the bound~\eqref{eq:R-symmetry}. It only uses the channels of the reservoir and the fact that the reservoir forgets its preparation.

A unitary $U$ is a weak symmetry of the reservoir~\cite{BucaProsen2012,AlbertJiang2014} if the conjugation $\mathcal U[X]:=UXU^\dagger$ commutes with every channel, $[\Phi_u,\mathcal U]=0$, that is,
\begin{equation}
  U\,\Phi_u(X)\,U^\dagger=\Phi_u\big(UXU^\dagger\big)\qquad\text{for all } u \text{ and } X .
  \label{eq:app-covariance}
\end{equation}
This is a property of the channels. We now show that, under condition~\eqref{eq:stability}, it implies that the state itself commutes with $U$.

We prepare the reservoir in a fixed state $\rho_0$ and, separately, in $\tilde\rho_0=U\rho_0U^\dagger$, and drive both with the same inputs. After $J$ inputs, applying Eq.~\eqref{eq:app-covariance} once per channel,
\begin{equation}
  \begin{aligned}
    \tilde\rho_J
    &=\Phi_{u_{-1}}\circ\cdots\circ\Phi_{u_{-J}}\big(U\rho_0U^\dagger\big)\\
    &=U\,\Phi_{u_{-1}}\circ\cdots\circ\Phi_{u_{-J}}(\rho_0)\,U^\dagger
    =U\rho_JU^\dagger .
  \end{aligned}
\end{equation}
The reservoir forgets its preparation (App.~\ref{app:stationary-state}): as $J\to\infty$, both $\rho_J$ and $\tilde\rho_J$ converge in $L^2$ to the same stationary state $\rho(\bu)$. Since the conjugation preserves the Hilbert--Schmidt norm, $\tilde\rho_J=U\rho_JU^\dagger$ also converges to $U\rho(\bu)U^\dagger$. The two limits coincide, hence
\begin{equation}
  U\rho(\bu)\,U^\dagger=\rho(\bu)
  \qquad\Longleftrightarrow\qquad
  \big[\rho(\bu),U\big]=0
  \label{eq:app-invariant-state}
\end{equation}
for almost every input sequence.

We write $U=\sum_\lambda e^{i\theta_\lambda}\Pi_\lambda$, with distinct eigenvalues and $d_\lambda=\rank\Pi_\lambda$. Since $\rho(\bu)$ commutes with $U$, it maps each eigenspace of $U$ into itself, so that it is block diagonal, $\rho(\bu)=\bigoplus_\lambda\rho_\lambda(\bu)$, with blocks of size $d_\lambda$, for almost every input sequence. The mean state $\bar\rho$ is block diagonal as well, so that the centered state $\rho(\bu)-\bar\rho$ is a traceless block-diagonal Hermitian operator. These operators form a space of dimension $\sum_\lambda d_\lambda^2-1$. Since the features are linear in $\rho(\bu)-\bar\rho$, Eq.~\eqref{eq:rho-x}, their covariance has at most this rank, and Eq.~\eqref{eq:R_rank} gives
\begin{equation}
  R\le\sum_\lambda d_\lambda^2-1 .
  \tag{\ref{eq:R-symmetry}}
\end{equation}
A weak symmetry thus limits the number of linearly independent features that the reservoir can produce.

Equation~\eqref{eq:R-symmetry} restricts where the state can lie, not whether the inputs explore this whole space. For the two-qubit reservoir of Sec.~\ref{sec:app_size}, the bound is reached.

\section{Coupling topology}
\label{app:topology}

\begin{figure}[b]
\centering
\begin{tikzpicture}[
    qubit/.style={circle, draw, line width=0.6pt, fill=gray!12,
                  minimum size=4.4mm, inner sep=0pt, font=\scriptsize},
    bond/.style={line width=0.8pt}]
  \def\side{0.95}
  \foreach \dx/\name/\bonds in {%
      0/All-to-all/{1/2,2/3,3/4,4/1,1/3,2/4},%
      2.6/Ring/{1/2,2/3,3/4,4/1},%
      5.2/Chain/{1/2,2/3,3/4}}{%
    \begin{scope}[xshift=\dx cm]
      \coordinate (p1) at (0,\side);     \coordinate (p2) at (\side,\side);
      \coordinate (p3) at (\side,0);     \coordinate (p4) at (0,0);
      \foreach \i/\j in \bonds {\draw[bond] (p\i) -- (p\j);}
      \foreach \i in {1,...,4} {\node[qubit] at (p\i) {\i};}
      \node[font=\footnotesize, anchor=north] at (\side/2,-0.32) {\name};
    \end{scope}}
\end{tikzpicture}
\caption{Coupling topologies compared in this appendix. Qubits are numbered as in Eq.~\eqref{eq:app-couplings}, and each line is an active bond with $J_{ij}\neq0$.}\label{fig:topology_sketch}
\end{figure}
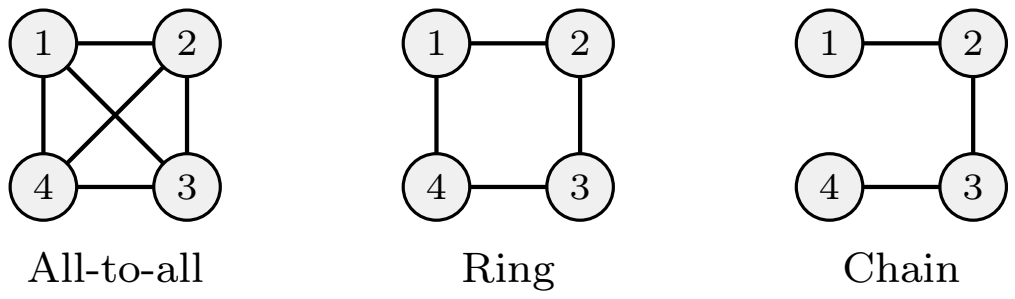

\begin{figure*}[t]
\centering
\figpanel{0.325\textwidth}{a}{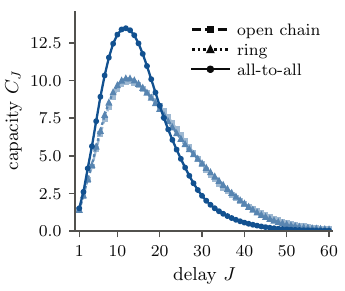}\hfill
\figpanel{0.325\textwidth}{b}{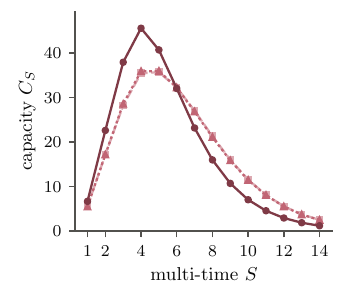}\hfill
\figpanel{0.325\textwidth}{c}{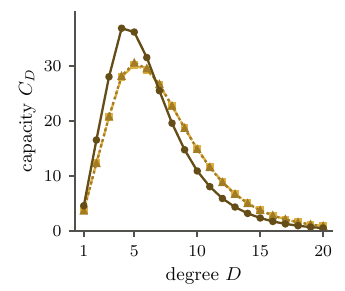}
\caption{Profiles of the open chain, the ring and the all-to-all topology at the reference point ($n_q=4$, $(h,\Delta t,\gamma)=(1,1,0.1)$, couplings of Eq.~\eqref{eq:app-couplings}, absent bonds set to zero): (a)~delay, (b)~multi-time and (c)~degree profiles. The legend in (a) applies to all panels.}
\label{fig:topology}
\end{figure*}

The reservoir of Sec.~\ref{sec:app_lindblad} is fully connected, i.e., it couples every pair of qubits. We now study the effect of changing the coupling topology and consider the all-to-all, ring and chain topologies shown in Fig.~\ref{fig:topology_sketch}. We keep the couplings of Eq.~\eqref{eq:app-couplings}, but remove some of the bonds. With these couplings, none of the three topologies has a permutation symmetry, and the total capacity remains $R=255$ for all of them. To study how their computational properties change, we show the profiles of the three gradings at the reference point in Fig.~\ref{fig:topology}.

For this draw of the couplings $J_{ij}$, the chain and the ring are almost identical, since they differ only by the weak bond $1$--$4$, $|J_{14}|=0.058$. The only significant change comes with the all-to-all topology, whose profiles shift to lower sectors in the three gradings. One might expect more bonds to mix the qubits more, and thus to combine the inputs into more nonlinear functions. We observe the opposite. The profiles of the all-to-all topology are also narrower, i.e., its capacity is concentrated on fewer sectors. We cannot tell whether adding bonds necessarily narrows the profiles, since adding bonds also adds coupling strength: this comparison does not separate the topology from the strength of the couplings. Moreover, these results concern a single draw of the couplings, from which we do not extract a general rule. However, they show that the couplings $J_{ij}$ reshape the profiles at fixed total capacity, and are therefore relevant parameters to optimize a reservoir for specific targets.

\section{State-reset reservoir}
\label{app:reset}

To show the generality of our tools, we apply the analytical framework to another architecture of QRC: the state-reset reservoir of Refs.~\cite{Fujii2017,Sannia2024}, in which the input does not drive the Hamiltonian but is written into the state of one qubit. The $n_q$ qubits evolve under $H_0=\sum_{i<j}J_{ij}\,\sigma^x_i\sigma^x_j+h\sum_i\sigma^z_i$, the Hamiltonian of Eq.~\eqref{eq:app_Hu} without the drive, and without damping. At each step, qubit 1 is reset to an input-dependent state $\rho_E(u)$, and the system then evolves unitarily for a time $\Delta t$,
\begin{equation}
  \Phi_u(\rho)=U\big(\rho_E(u)\otimes\tr_1\rho\big)U^{\dagger},\qquad U=e^{-iH_0\Delta t}.
  \label{eq:app_reset_map}
\end{equation}
We keep $n_q=4$, $(h,\Delta t)=(1,1)$, the couplings of Eq.~\eqref{eq:app-couplings} and the full Bloch vector as features, $N=255$. Since $\Phi_u$ is a quantum channel, the results of Secs.~\ref{sec:capacities} and~\ref{sec:computation} apply without modification.\\

\paragraph{Encodings and stability.}
We consider two encodings of the input in the reset qubit,
\begin{equation}
  \begin{aligned}
    \rho_E^\mathrm{mixed}(u)&=(1-u)\,|0\rangle\langle0|+u\,|1\rangle\langle1|,\\
    |\psi_E^\mathrm{pure}(u)\rangle&=\sqrt{1-u}\,|0\rangle+\sqrt u\,|1\rangle ,
  \end{aligned}
  \label{eq:app_encodings}
\end{equation}
the second being the one of Refs.~\cite{Fujii2017,Sannia2024}. They have the same populations and differ only by the coherence of the pure state. In terms of the Bloch vector of the reset qubit,
\begin{equation}
  \rho_E(u)=\tfrac12\big[\id+r_z(u)\,\sigma^z+r_x(u)\,\sigma^x\big],
  \label{eq:app_reset_bloch}
\end{equation}
with $r_z=1-2u$ for both encodings, $r_x=0$ for the mixed one and $r_x=2\sqrt{u(1-u)}$ for the pure one. The reset is the only source of dissipation, and it suffices to make the memory fade: condition~\eqref{eq:stability} holds for both encodings, with $\spr(\T)=0.963$ and $0.970$, respectively.\\

\begin{figure*}[t]
\centering
\figpanel{0.49\textwidth}{a}{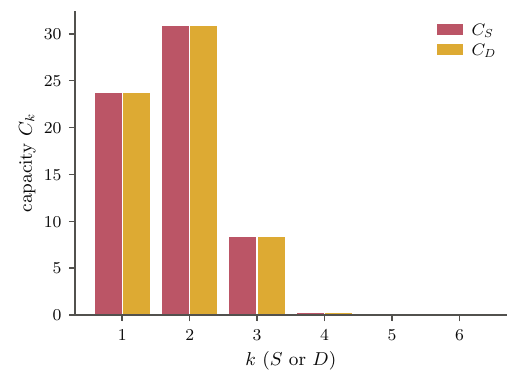}\hfill
\figpanel{0.49\textwidth}{b}{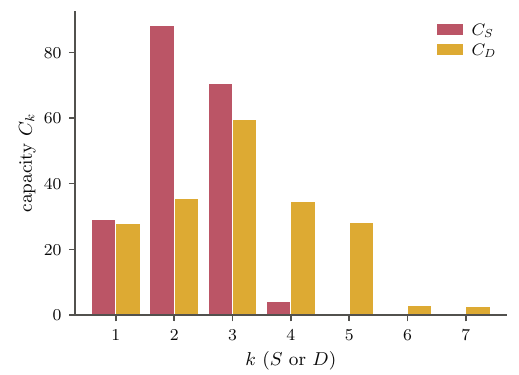}
\caption{State-reset reservoir ($n_q=4$, $(h,\Delta t)=(1,1)$, couplings of Eq.~\eqref{eq:app-couplings}): multi-time profile $C_S$ and degree profile $C_D$ for the two encodings of Eq.~\eqref{eq:app_encodings}, with the same unitary. (a)~Mixed encoding ($R=63$): the two profiles coincide. (b)~Pure encoding ($R=191$): the profiles separate.}
\label{fig:reset}
\end{figure*}

\paragraph{Profiles.}
Figure~\ref{fig:reset} shows the multi-time and degree profiles of the two encodings, and Table~\ref{tab:reset} gives their total capacity, their spectral radius $\spr(\T)$ and the means of their three profiles, together with those of the Lindblad reservoir at its reference point. With $\spr(\T)$ closer to one, the state-reset reservoir remembers longer than the Lindblad reservoir, $\langle J\rangle=24.6$ and $32.1$ against $15.6$, but it combines fewer input times, $\langle S\rangle\approx2$ against $5.3$. Two further features follow from the structure of the channel, as we show below: the total capacity is smaller than the number of features, $R=63$ and $191$ instead of $N=255$, and the multi-time and degree profiles coincide for the mixed encoding, whereas they separate for the pure one.\\

\paragraph{Total capacity.}
The reduction $R<N$ is an exact property of the dynamics. After each step, the state is $U\big(\rho_E(u)\otimes\tau\big)U^\dagger$, with $\tau$ a state of the other $n_q-1$ qubits. Since the conjugation by $U$ is linear and invertible, the state lies in a space of operators of dimension $d_E\,4^{\,n_q-1}$, with $d_E$ the dimension of the span of the reset states and $4^{\,n_q-1}$ the dimension of the operators on the $n_q-1$ other qubits. The features are linear in the centered state $\rho-\bar\rho$, Eq.~\eqref{eq:rho-x}, which is traceless, so that the number of linearly independent features is bounded by
\begin{equation}
R\le d_E\,4^{\,n_q-1}-1 .
\label{eq:app-reset-rank}
\end{equation}
For the pure encoding, the reset states span $\{\id,\sigma^z,\sigma^x\}$, so that $d_E=3$ and $R^\mathrm{pure}\le3\cdot4^{\,n_q-1}-1=191$. For the mixed encoding, they span $\{\id,\sigma^z\}$, so that $d_E=2$. In addition, since $\rho_E^\mathrm{mixed}$ is diagonal, the parity $\prod_i\sigma^z_i$ is conserved by $H_0$ and by the reset: it is a weak symmetry of the reservoir (App.~\ref{app:symmetries}). The stationary state is then even under this parity, so that the state $\tau$ of the other qubits is restricted to the $4^{\,n_q-1}/2$ even operators, and $R^\mathrm{mixed}\le2\cdot4^{\,n_q-1}/2-1=63$. Both bounds are reached, $R^\mathrm{pure}=191$ and $R^\mathrm{mixed}=63$ (Table~\ref{tab:reset}).\\

\paragraph{Degree.}
The reset state enters the map~\eqref{eq:app_reset_map} linearly and is itself affine in $r_z(u)$ and $r_x(u)$, Eq.~\eqref{eq:app_reset_bloch}, so that the map $\Phi_u$ is affine in $r_z(u)$ and $r_x(u)$. The propagator $A(u)$ and the source $\bb(u)$, which are affine in the channel, Eq.~\eqref{eq:sas-general} and App.~\ref{app:centring-sas}, are therefore also affine in $r_z(u)$ and $r_x(u)$,
\begin{equation}
\begin{aligned}
  A(u)&=A^{\id}+r_z(u)\,A^{z}+r_x(u)\,A^{x},\\
  \bb(u)&=\bb^{\id}+r_z(u)\,\bb^{z}+r_x(u)\,\bb^{x},
\end{aligned}
\label{eq:app_reset_affine}
\end{equation}
with matrices $A^{a}$ and vectors $\bb^{a}$ that do not depend on the input. The dynamics enters only through these fixed matrices, and the input only through the two scalar functions $r_z$ and $r_x$. Since each input enters the reservoir at a single time step, the fixed unitary dynamics can multiply functions of different inputs, such as $r_z(u_{-1})\,r_z(u_{-2})$, but never multiplies functions of the same input, as $r_z(u_{-1})^2$ would. This means that the degree at which each input is processed is set by the encoding alone, as shown in Ref.~\cite{Xia2026}; input encodings are indeed a common source of nonlinearity in QRC~\cite{Mujal2021JPC,Govia2022}. The mixed encoding is linear in $u$, so that every input is processed linearly, $D=S$, and the two profiles coincide [Fig.~\ref{fig:reset}(a)], whereas the pure encoding is nonlinear, through $\sqrt{u(1-u)}$, so that the multi-time and degree profiles separate [Fig.~\ref{fig:reset}(b)]. This is the opposite of the Lindblad reservoir, where the input enters the generator linearly but the channel $\Phi_u=e^{\mathcal L(u)\Delta t}$, and with it $A(u)$, is not polynomial in $u$: there, the nonlinearity in each input is produced by the dynamics~\cite{Xia2026}, whereas here it is set by the encoding. The same equations describe both.

\begin{table}[h]
\begin{ruledtabular}
\begin{tabular}{lccccc}
Reservoir & $R$ & $\spr(\T)$ & $\langle J\rangle$ & $\langle S\rangle$ & $\langle D\rangle$ \\
\hline
Lindblad & 255 & 0.843 & 15.6 & 5.3 & 6.4 \\
Reset, mixed encoding & 63 & 0.963 & 24.6 & 1.8 & 1.8 \\
Reset, pure encoding & 191 & 0.970 & 32.1 & 2.3 & 3.1 \\
\end{tabular}
\end{ruledtabular}
\caption{Total capacity, spectral radius and means of the three profiles for the state-reset reservoir with the two encodings of Eq.~\eqref{eq:app_encodings}, $(h,\Delta t)=(1,1)$, and for the Lindblad reservoir at its reference point (Sec.~\ref{sec:app_lindblad}), both with $n_q=4$ and the couplings of Eq.~\eqref{eq:app-couplings}.}
\label{tab:reset}
\end{table}

\section{Measured features}
\label{app:measured}

This appendix details the measured features of Sec.~\ref{sec:readout} for a quantum reservoir. We express the measured observables in the centered coordinates of App.~\ref{app:quantum} (App.~\ref{app:observables}), and derive the shot-noise model from the measurement protocol (App.~\ref{app:readout}).

\subsection{Observables}
\label{app:observables}

With the state of Eq.~\eqref{eq:rho-x}, the expectation value of an observable $\hat O_i$ is
\begin{equation}
\tr[\hat O_i\rho_t]=\tr[\hat O_i\bar\rho]+\sum_{k=1}^{N}\tr[\hat O_i\Lambda_k]\,x_{t,k} .
\label{eq:app-observable}
\end{equation}
The expectation value of $\hat O_i$ is thus its value in the mean state, plus a linear function of the centered state, with coefficients $\tr[\hat O_i\Lambda_k]$. The constant can be absorbed by the intercept of the readout (App.~\ref{app:centring}), so that the centered features of $m$ observables $\{\hat O_a\}_{a=1}^m$ are
\begin{equation}
\varphi_a=\tr[\hat O_a\rho]-\tr[\hat O_a\bar\rho]=\sum_{k=1}^{N}O_{ak}\,x_k,
\label{eq:app-obs-x}
\end{equation}
with $O_{ak}:=\tr[\hat O_a\Lambda_k]$. This gives
\begin{equation}
    \bphi=O\bx ,
    \label{eq:app-features}
\end{equation}
with $O\in\mathbb R^{m\times N}$ the matrix of Sec.~\ref{sec:readout} and $\bx$ the Bloch vector.

\subsection{Shot-noise model}
\label{app:readout}

This subsection derives the noise model of Sec.~\ref{sec:readout_noise} from the measurement protocol, and expresses its covariance, Eq.~\eqref{eq:Xi}, with the quantities of the framework. We write the traces explicitly and use the averages $\E_\mathrm{shot}[\,\cdot\,|\,\bu]$, $\E_{\bu}$ and $\E$ of Sec.~\ref{sec:readout_noise}.\\

\paragraph{Measurement protocol.}
Each observable is measured projectively on $\Nshots$ independent preparations of the same state $\rho$, and different observables use different preparations. Each measurement ends its run, so that the dynamics that produces $\rho(\bu)$, and with it $\bx$ and $\Sigma$, is unchanged~\cite{Mujal2023}. The $\Nshots$ shots thus repeat the same input sequence, and the average over the input sequences is a second, separate operation.\\

\paragraph{Measurement outcomes and sampling fluctuations.}
Writing the spectral decomposition of the observable as $\hat O_a=\sum_\lambda\lambda\,\hat\Pi_{a,\lambda}$, the Born rule assigns probability $\tr[\hat\Pi_{a,\lambda}\rho]$ to the outcome $o_a^{(r)}=\lambda$ of shot $r$. Its first two moments are therefore
\begin{equation}
\begin{aligned}
\E_\mathrm{shot}[o_a^{(r)}\,|\,\bu]
&=\sum_\lambda\lambda\,\tr[\hat\Pi_{a,\lambda}\rho]
=\tr[\hat O_a\rho],\\
\E_\mathrm{shot}[(o_a^{(r)})^2\,|\,\bu]
&=\sum_\lambda\lambda^2\,\tr[\hat\Pi_{a,\lambda}\rho]
=\tr[\hat O_a^2\rho],
\end{aligned}
\label{eq:app-shot-moments}
\end{equation}
where the second identity uses the orthogonality of the spectral projectors. The variance of one shot is consequently $\tr[\hat O_a^2\rho]-\tr[\hat O_a\rho]^2$.

We estimate the expectation value by averaging the $\Nshots$ independent outcomes, and define the shot noise as the estimation error,
\begin{equation}
\tilde\varphi_a:=\frac{1}{\Nshots}\sum_{r=1}^{\Nshots} o_a^{(r)},
\qquad
\nu_a:=\tilde\varphi_a-\tr[\hat O_a\rho].
\label{eq:app-noise-def}
\end{equation}
The estimate is unbiased, $\E_\mathrm{shot}[\nu_a\,|\,\bu]=0$. Since the shots are independent at fixed $\bu$, the variance of their average is the sum of their $\Nshots$ variances divided by $\Nshots^2$, that is, the variance of one shot divided by $\Nshots$. Different observables are measured on different runs, so that their estimation errors are uncorrelated. Together, these results give
\begin{equation}
\E_\mathrm{shot}[\nu_a\nu_b\,|\,\bu]
=
\frac{\delta_{ab}}{\Nshots}\Big(
\tr[\hat O_a^2\rho]-\tr[\hat O_a\rho]^2
\Big).
\label{eq:app-noise-conditional}
\end{equation}

The estimate $\tilde\varphi_a$ is the uncentered feature of App.~\ref{app:centring}. To obtain the centered feature used by the readout, we subtract its mean over both input sequences and measurement outcomes. Since the estimate is unbiased, this mean is
\begin{equation}
\E[\tilde\varphi_a]
=
\E_{\bu}\big[\tr[\hat O_a\rho]\big]
=
\tr[\hat O_a\bar\rho],
\label{eq:app-mean-feature}
\end{equation}
a constant absorbed by the readout intercept (App.~\ref{app:centring}). Using Eq.~\eqref{eq:app-obs-x}, the centered feature is therefore
\begin{equation}
\varphi_a
:=
\tilde\varphi_a-\E[\tilde\varphi_a]
=
(O\bx)_a+\nu_a,
\label{eq:app-noisy-features}
\end{equation}
which recovers Eq.~\eqref{eq:noisy-features}. Here $(O\bx)_a$ describes the variation of the exact expectation value between input sequences, while $\nu_a$ describes the sampling fluctuations at a fixed input sequence.\\

\paragraph{Averaged noise covariance.}
Averaging Eq.~\eqref{eq:app-noise-conditional} over the input sequences, the noise covariance $\Xi=\E_{\bu}\big[\E_\mathrm{shot}[\vect{\nu}\vect{\nu}^\top\,|\,\bu]\big]$ is diagonal. Its entries follow by averaging the two terms of the conditional variance separately. The second moment of a shot is linear in the state, so that
\begin{equation}
\E_{\bu}\big[\tr[\hat O_a^2\rho]\big]
=\tr[\hat O_a^2\bar\rho].
\label{eq:app-second-moment}
\end{equation}
For the second term of Eq.~\eqref{eq:app-noise-conditional}, we use Eq.~\eqref{eq:app-obs-x}. Since $\E_{\bu}[\bx]=0$ and $\E_{\bu}[\bx\bx^\top]=\Sigma$,
\begin{equation}
\begin{aligned}
\E_{\bu}\big[\tr[\hat O_a\rho]^2\big]
&=\E_{\bu}\big[\big(\tr[\hat O_a\bar\rho]+(O\bx)_a\big)^2\big]\\
&=\tr[\hat O_a\bar\rho]^2+(O\Sigma O^\top)_{aa}.
\end{aligned}
\label{eq:app-squared-mean}
\end{equation}
The cross term vanishes upon averaging, while the quadratic term in $\bx$ gives the signal variance. Substituting into Eq.~\eqref{eq:app-noise-conditional} yields
\begin{equation}
\Nshots\,\Xi_{aa}
=\tr[\hat O_a^2\bar\rho]-\tr[\hat O_a\bar\rho]^2
-(O\Sigma O^\top)_{aa}.
\label{eq:app-Xi-general}
\end{equation}
Since $\Xi=\E[\vect\nu\vect\nu^\top]$ is diagonal, its entries are the variances of the shot noise, $\Xi_{aa}=\E[\nu_a^2]\ge0$. An entry vanishes only if the estimate of $\tr[\hat O_a\rho]$ is exact, that is, if all the shots give the same outcome. This does not occur generically, so that $\Xi$ is positive definite.\\

\paragraph{Pauli measurements.}
In the applications of Sec.~\ref{sec:readout}, the measured observables are the Pauli strings. A Pauli string squares to the identity, $\hat O_a^2=\id$, so that the first term of Eq.~\eqref{eq:app-Xi-general} is $\tr[\bar\rho]=1$. Pauli strings are also traceless, $\tr\hat O_a=0$, so that, with Eq.~\eqref{eq:mean-state} and $O_{ak}=\tr[\hat O_a\Lambda_k]$, the second term contains
\begin{equation}
\tr[\hat O_a\bar\rho]=\frac{\tr\hat O_a}{2^{n_q}}+(O\bar\bx)_a=(O\bar\bx)_a .
\end{equation}
The noise covariance then reduces to\begin{equation}
\Nshots\,\Xi_{aa}=1-(O\bar\bx)_a^2-(O\Sigma O^\top)_{aa},
\label{eq:app-Xi-pauli}
\end{equation}
which is Eq.~\eqref{eq:Xi}.

\section{Numerical methods}
\label{app:numerics}
\label{app:computation}
\label{app:cutoff}
\label{app:trajectories}

\paragraph{Model.}
The couplings of Eq.~\eqref{eq:app_Hu}, drawn once from $U[-\tfrac12,\tfrac12]$, are
\begin{equation}
\begin{aligned}
(J_{12},J_{13},J_{14})&=(0.2870,\,0.0464,\,-0.0581),\\
(J_{23},J_{24},J_{34})&=(0.0800,\,0.4569,\,0.2374).
\end{aligned}
\label{eq:app-couplings}
\end{equation}
For $n_q<4$, they are restricted to the qubits present. The inputs are i.i.d.\ with $\mu=U[0,1]$, and the $P_n$ are the orthonormal shifted Legendre polynomials. Operators are expanded on the Pauli strings divided by $2^{n_q/2}$ (App.~\ref{app:quantum}), so that $N=4^{n_q}-1$, and the channel $\Phi_u$ is the exponential of $\Delta t$ times the matrix of $\mathcal L(u)$.\\

\paragraph{Closed-form route.}
The coefficients $A_n$, $\bb_n$ are computed by $128$-node Gauss--Legendre quadrature on $\mu$, the polynomial expansion being truncated once its coefficients become negligible ($n=18$ at the reference point). Equation~\eqref{eq:lyapunov} and the moment equations are solved by GMRES~\cite{SaadSchultz1986} with matrix-free maps, preconditioned by the one-term equation $X-\bar AX\bar A^\top=Y$. The latter is solved exactly from the Schur decomposition of $\bar A$, which also yields the sector covariances of the multi-time and degree gradings; those of the delay grading follow by applying $\T$ alone.\\

\paragraph{Pseudoinverse.}
The pseudoinverse $\Sigma^+$ discards the eigenvalues of $\Sigma$ below a cutoff relative to the largest one, and we checked that the reported capacities change by less than $10^{-3}$ when this cutoff is varied. Where $\Sigma$ is too badly conditioned to be formed in double precision, at large $\gamma\Delta t$ and for $\gamma\ge0.54$ in Fig.~\ref{fig:readout_noise_R}, we compute instead a factor $Z$ with $\Sigma=ZZ^\top$~\cite{Hammarling1982}, whose condition number is only $\kappa(\Sigma)^{1/2}$. The noisy capacities need no cutoff, since $\Xi$ is positive definite.\\

\paragraph{Trajectory regression.}
The trajectory estimates of Fig.~\ref{fig:verification} and Table~\ref{tab:narma} use $100$ independent input streams, each driving the reservoir from the maximally mixed state for a washout of $500$ steps, followed by $2\times10^5$ recorded steps. For each target, an affine readout of the full Bloch vector is fitted by least squares on the first $T$ recorded steps. The train capacity is evaluated on these steps, and the test capacity on the next stream. The coefficients of the NARMA targets (App.~\ref{app:narma}) are fitted by least squares on $4\times10^6$ steps of an i.i.d.\ input stream.

\bibliography{references}

@article{MeierClocks2026,
  title = {Exponential gain in clock precision using
           quantum correlated ticks},
  author = {Meier, Florian and
            Minoguchi, Yuri and
            Blasi, Gianmichele and
            Haack, G{\'e}raldine and
            Huber, Marcus},
  journal = {Physical Review X},
  year = {2026},
  doi = {10.1103/ftym-1117}
}

@article{MeierAQPU2026,
  title = {Autonomous quantum processing unit:
           an autonomous thermal computing machine
           \& its physical limitations},
  author = {Meier, Florian and
            Huber, Marcus and
            Erker, Paul and
            Xuereb, Jake},
  journal = {Reports on Progress in Physics},
  volume = {89},
  pages = {077601},
  year = {2026},
  doi = {10.1088/1361-6633/ae7b82}
}

@article{Wanjura2025,
  title = {Quantum equilibrium propagation for efficient training of quantum systems based on Onsager reciprocity},
  volume = {16},
  ISSN = {2041-1723},
  url = {http://dx.doi.org/10.1038/s41467-025-61665-6},
  DOI = {10.1038/s41467-025-61665-6},
  number = {1},
  journal = {Nature Communications},
  publisher = {Springer Science and Business Media LLC},
  author = {Wanjura,  Clara C. and Marquardt,  Florian},
  year = {2025},
  pages = {6595},
  month = jul 
}

@article{Cerezo2025,
  title = {Does provable absence of barren plateaus imply classical simulability?},
  volume = {16},
  ISSN = {2041-1723},
  url = {http://dx.doi.org/10.1038/s41467-025-63099-6},
  DOI = {10.1038/s41467-025-63099-6},
  number = {1},
  journal = {Nature Communications},
  publisher = {Springer Science and Business Media LLC},
  author = {Cerezo,  M. and Larocca,  Martin and García-Martín,  Diego and Diaz,  N. L. and Braccia,  Paolo and Fontana,  Enrico and Rudolph,  Manuel S. and Bermejo,  Pablo and Ijaz,  Aroosa and Thanasilp,  Supanut and Anschuetz,  Eric R. and Holmes,  Zoë},
  year = {2025},
  pages = {7907},
  month = aug 
}

@article{Aifer2024,
  title = {Thermodynamic linear algebra},
  volume = {1},
  ISSN = {3004-8672},
  url = {http://dx.doi.org/10.1038/s44335-024-00014-0},
  DOI = {10.1038/s44335-024-00014-0},
  number = {1},
  journal = {npj Unconventional Computing},
  publisher = {Springer Science and Business Media LLC},
  author = {Aifer,  Maxwell and Donatella,  Kaelan and Gordon,  Max Hunter and Duffield,  Samuel and Ahle,  Thomas and Simpson,  Daniel and Crooks,  Gavin and Coles,  Patrick J.},
  year = {2024},
  pages = {13},
  month = nov 
}

@misc{Rolandi2026,
  doi = {10.48550/ARXIV.2601.04358},
  url = {https://arxiv.org/abs/2601.04358},
  author = {Rolandi,  Alberto and Abiuso,  Paolo and Lipka-Bartosik,  Patryk and Aifer,  Maxwell and Coles,  Patrick J. and Perarnau-Llobet,  Martí},
  title = {Energy-Time-Accuracy Tradeoffs in Thermodynamic Computing},
  publisher = {arXiv},
  note = {arXiv:2601.04358},
  year = {2026},
  copyright = {Creative Commons Attribution 4.0 International}
}

@misc{LipkaBartosik2026,
  doi = {10.48550/ARXIV.2605.15985},
  url = {https://arxiv.org/abs/2605.15985},
  author = {Lipka-Bartosik,  Patryk and Blasi,  Gianmichele and Puértolas,  Javier Lalueza and Haack,  Géraldine and Perarnau-Llobet,  Martí and Brunner,  Nicolas},
  title = {Thermodynamic Networks: Harnessing Non-Equilibrium Steady States for Computation},
  publisher = {arXiv},
  note = {arXiv:2605.15985},
  year = {2026},
  copyright = {arXiv.org perpetual,  non-exclusive license}
}

@misc{Cenedese2026,
  doi = {10.48550/ARXIV.2608.08279},
  url = {https://arxiv.org/abs/2608.08279},
  author = {Cenedese,  Gabriele and Manzano,  Gonzalo and Giorgi,  Gian Luca and Zambrini,  Roberta},
  title = {Energetic Cost of Temporal Information Processing in Quantum Reservoirs},
  publisher = {arXiv},
  note = {arXiv:2608.08279},
  year = {2026},
  copyright = {Creative Commons Attribution 4.0 International}
}

@misc{SudermanRubino2026,
  title = {Interpretable rule-based learning in an autonomous
           thermodynamic network},
  author = {Suderman, Sparrow and Rubino, Giulia},
  note = {arXiv:2606.26220},
  year = {2026},
  doi = {10.48550/arXiv.2606.26220}
}

@article{Markovic2020physics,
  author  = {Markovi{\'c}, Danijela and Mizrahi, Alice and Querlioz, Damien and Grollier, Julie},
  title   = {Physics for neuromorphic computing},
  journal = {Nat. Rev. Phys.},
  volume  = {2},
  pages   = {499--510},
  year    = {2020},
  doi     = {10.1038/s42254-020-0208-2}
}

@article{Wright2022,
  author  = {Wright, Logan G. and Onodera, Tatsuhiro and Stein, Martin M. and Wang, Tianyu and Schachter, Darren T. and Hu, Zoey and McMahon, Peter L.},
  title   = {Deep physical neural networks trained with backpropagation},
  journal = {Nature},
  volume  = {601},
  pages   = {549--555},
  year    = {2022},
  doi     = {10.1038/s41586-021-04223-6}
}

@article{Wanjura2024,
  title = {Fully nonlinear neuromorphic computing with linear wave scattering},
  volume = {20},
  ISSN = {1745-2481},
  url = {http://dx.doi.org/10.1038/s41567-024-02534-9},
  DOI = {10.1038/s41567-024-02534-9},
  number = {9},
  journal = {Nature Physics},
  publisher = {Springer Science and Business Media LLC},
  author = {Wanjura,  Clara C. and Marquardt,  Florian},
  year = {2024},
  month = jul,
  pages = {1434--1440}
}

@article{LipkaBartosik2024,
  title = {Thermodynamic computing via autonomous quantum thermal machines},
  volume = {10},
  ISSN = {2375-2548},
  url = {http://dx.doi.org/10.1126/sciadv.adm8792},
  DOI = {10.1126/sciadv.adm8792},
  number = {36},
  journal = {Science Advances},
  publisher = {American Association for the Advancement of Science (AAAS)},
  author = {Lipka-Bartosik,  Patryk and Perarnau-Llobet,  Martí and Brunner,  Nicolas},
  year = {2024},
  pages = {eadm8792},
  month = sep 
}

@article{Momeni2025,
  title = {Training of physical neural networks},
  volume = {645},
  ISSN = {1476-4687},
  url = {http://dx.doi.org/10.1038/s41586-025-09384-2},
  DOI = {10.1038/s41586-025-09384-2},
  number = {8079},
  journal = {Nature},
  publisher = {Springer Science and Business Media LLC},
  author = {Momeni,  Ali and Rahmani,  Babak and Scellier,  Benjamin and Wright,  Logan G. and McMahon,  Peter L. and Wanjura,  Clara C. and Li,  Yuhang and Skalli,  Anas and Berloff,  Natalia G. and Onodera,  Tatsuhiro and Oguz,  Ilker and Morichetti,  Francesco and del Hougne,  Philipp and Le Gallo,  Manuel and Sebastian,  Abu and Mirhoseini,  Azalia and Zhang,  Cheng and Marković,  Danijela and Brunner,  Daniel and Moser,  Christophe and Gigan,  Sylvain and Marquardt,  Florian and Ozcan,  Aydogan and Grollier,  Julie and Liu,  Andrea J. and Psaltis,  Demetri and Alù,  Andrea and Fleury,  Romain},
  year = {2025},
  month = sep,
  pages = {53--61}
}

@article{Dambre2012,
  author  = {Dambre, Joni and Verstraeten, David and Schrauwen, Benjamin and Massar, Serge},
  title   = {Information Processing Capacity of Dynamical Systems},
  journal = {Scientific Reports}, volume = {2}, pages = {514}, year = {2012}}

@article{Kubota2021,
  author  = {Kubota, Tomoyuki and Takahashi, Hirokazu and Nakajima, Kohei},
  title   = {Unifying Framework for Information Processing in Stochastically Driven Dynamical Systems},
  journal = {Physical Review Research}, volume = {3}, pages = {043135}, year = {2021}}

@article{MartinezPena2021,
  author  = {Mart{\'\i}nez-Pe{\~n}a, Rodrigo and Giorgi, Gian Luca and Nokkala, Johannes and Soriano, Miguel C. and Zambrini, Roberta},
  title   = {Dynamical Phase Transitions in Quantum Reservoir Computing},
  journal = {Physical Review Letters}, volume = {127}, pages = {100502}, year = {2021}}

@article{Wiener1938,
  author  = {Wiener, Norbert},
  title   = {The Homogeneous Chaos},
  journal = {American Journal of Mathematics}, volume = {60}, number = {4}, pages = {897--936}, year = {1938}}

@article{CameronMartin1947,
  author  = {Cameron, Robert H. and Martin, William T.},
  title   = {The Orthogonal Development of Non-Linear Functionals in Series of {F}ourier--{H}ermite Functionals},
  journal = {Annals of Mathematics}, volume = {48}, number = {2}, pages = {385--392}, year = {1947}}

@article{Ernst2012,
  author  = {Ernst, Oliver G. and Mugler, Antje and Starkloff, Hans-J{\"o}rg and Ullmann, Elisabeth},
  title   = {On the Convergence of Generalized Polynomial Chaos Expansions},
  journal = {ESAIM: Mathematical Modelling and Numerical Analysis}, volume = {46}, number = {2}, pages = {317--339}, year = {2012}}

@book{HornJohnson2013,
  author    = {Horn, Roger A. and Johnson, Charles R.},
  title     = {Matrix Analysis}, edition = {2},
  publisher = {Cambridge University Press}, address = {Cambridge}, year = {2013}}

@techreport{Jaeger2001,
  author      = {Jaeger, Herbert},
  title       = {The ``Echo State'' Approach to Analysing and Training Recurrent Neural Networks},
  institution = {German National Research Center for Information Technology}, type = {GMD Report}, number = {148},
  address     = {Sankt Augustin}, year = {2001}}

@techreport{Jaeger2002,
  author      = {Jaeger, Herbert},
  title       = {Short Term Memory in Echo State Networks},
  institution = {German National Research Center for Information Technology}, type = {GMD Report}, number = {152},
  address     = {Sankt Augustin}, year = {2002}}

@article{AtiyaParlos2000,
  author  = {Atiya, Amir F. and Parlos, Alexander G.},
  title   = {New Results on Recurrent Network Training: Unifying the Algorithms and Accelerating Convergence},
  journal = {IEEE Transactions on Neural Networks}, volume = {11}, number = {3}, pages = {697--709}, year = {2000}}

@article{MackeyGlass1977,
  author  = {Mackey, Michael C. and Glass, Leon},
  title   = {Oscillation and Chaos in Physiological Control Systems},
  journal = {Science}, volume = {197}, number = {4300}, pages = {287--289}, year = {1977}}

@article{Lorenz1963,
  author  = {Lorenz, Edward N.},
  title   = {Deterministic Nonperiodic Flow},
  journal = {Journal of the Atmospheric Sciences}, volume = {20}, number = {2}, pages = {130--141}, year = {1963}}

@article{Inubushi2017,
  author  = {Inubushi, Masanobu and Yoshimura, Kazuyuki},
  title   = {Reservoir Computing Beyond Memory-Nonlinearity Trade-off},
  journal = {Scientific Reports}, volume = {7}, pages = {10199}, year = {2017}}

@misc{Cindrak2026,
  author = {{\v{C}}indrak, Saud and Giebeler, Lara and G{\"o}tting, Niclas and Gies, Christopher and L{\"u}dge, Kathy},
  title  = {Memory-Nonlinearity Trade-off across Quantum Reservoir Computing Frameworks},
  note   = {arXiv:2603.21371}, year = {2026}}

@article{BoydChua1985,
  author  = {Boyd, Stephen and Chua, Leon O.},
  title   = {Fading Memory and the Problem of Approximating Nonlinear Operators with {V}olterra Series},
  journal = {IEEE Transactions on Circuits and Systems}, volume = {32}, number = {11}, pages = {1150--1161}, year = {1985}}

@article{GononOrtega2020,
  author  = {Gonon, Lukas and Ortega, Juan-Pablo},
  title   = {Reservoir Computing Universality with Stochastic Inputs},
  journal = {IEEE Transactions on Neural Networks and Learning Systems}, volume = {31}, number = {1}, pages = {100--112}, year = {2020}}

@article{Fujii2017,
  author  = {Fujii, Keisuke and Nakajima, Kohei},
  title   = {Harnessing Disordered-Ensemble Quantum Dynamics for Machine Learning},
  journal = {Physical Review Applied}, volume = {8}, pages = {024030}, year = {2017}}

@article{ChenNurdin2019,
  author  = {Chen, Jiayin and Nurdin, Hendra I.},
  title   = {Learning Nonlinear Input--Output Maps with Dissipative Quantum Systems},
  journal = {Quantum Information Processing}, volume = {18}, pages = {198}, year = {2019}}

@article{MartinezPenaOrtega2023,
  author  = {Mart{\'\i}nez-Pe{\~n}a, Rodrigo and Ortega, Juan-Pablo},
  title   = {Quantum Reservoir Computing in Finite Dimensions},
  journal = {Physical Review E}, volume = {107}, pages = {035306}, year = {2023}}

@article{Sannia2024,
  author  = {Sannia, Antonio and Mart{\'\i}nez-Pe{\~n}a, Rodrigo and Soriano, Miguel C. and Giorgi, Gian Luca and Zambrini, Roberta},
  title   = {Dissipation as a Resource for Quantum Reservoir Computing},
  journal = {Quantum}, volume = {8}, pages = {1291}, year = {2024}}

@article{Ruskai1994,
  author  = {Ruskai, Mary Beth},
  title   = {Beyond Strong Subadditivity? {I}mproved Bounds on the Contraction of Generalized Relative Entropy},
  journal = {Reviews in Mathematical Physics}, volume = {6}, number = {5a}, pages = {1147--1161}, year = {1994}}

@article{PerezGarcia2006,
  author  = {P{\'e}rez-Garc{\'\i}a, David and Wolf, Michael M. and Petz, D{\'e}nes and Ruskai, Mary Beth},
  title   = {Contractivity of Positive and Trace-Preserving Maps under {$L_p$} Norms},
  journal = {Journal of Mathematical Physics}, volume = {47}, pages = {083506}, year = {2006}}

@article{Stein1952,
  author  = {Stein, P.},
  title   = {Some General Theorems on Iterants},
  journal = {Journal of Research of the National Bureau of Standards}, volume = {48}, number = {1}, pages = {82--83}, year = {1952}}

@book{AndersonMoore1979,
  author    = {Anderson, Brian D. O. and Moore, John B.},
  title     = {Optimal Filtering},
  publisher = {Prentice-Hall}, address = {Englewood Cliffs, NJ}, year = {1979}}

@article{DeKoning1982,
  author  = {De Koning, Willem L.},
  title   = {Infinite Horizon Optimal Control of Linear Discrete Time Systems with Stochastic Parameters},
  journal = {Automatica}, volume = {18}, number = {4}, pages = {443--453}, year = {1982}}

@article{KubruslyCosta1985,
  author  = {Kubrusly, Carlos S. and Costa, Oswaldo L. V.},
  title   = {Mean Square Stability Conditions for Discrete Stochastic Bilinear Systems},
  journal = {IEEE Transactions on Automatic Control}, volume = {30}, number = {11}, pages = {1082--1087}, year = {1985}}

@book{CostaFragosoMarques2005,
  author    = {Costa, Oswaldo L. V. and Fragoso, Marcelo D. and Marques, Ricardo P.},
  title     = {Discrete-Time {M}arkov Jump Linear Systems},
  series    = {Probability and Its Applications},
  publisher = {Springer}, address = {London}, year = {2005}}

@article{Hu2023,
  author  = {Hu, Fangjun and Angelatos, Gerasimos and Khan, Saeed A. and Vives, Marti and T{\"u}reci, Esin and Bello, Leon and Rowlands, Graham E. and Ribeill, Guilhem J. and T{\"u}reci, Hakan E.},
  title   = {Tackling Sampling Noise in Physical Systems for Machine Learning Applications: Fundamental Limits and Eigentasks},
  journal = {Phys. Rev. X},
  volume  = {13},
  pages   = {041020},
  year    = {2023}
}

@article{Hulser2023,
  author  = {H{\"u}lser, Tobias and K{\"o}ster, Felix and L{\"u}dge, Kathy and Jaurigue, Lina},
  title   = {Deriving task specific performance from the information processing capacity of a reservoir computer},
  journal = {Nanophotonics},
  volume  = {12},
  number  = {5},
  pages   = {937--947},
  year    = {2023},
  doi     = {10.1515/nanoph-2022-0415}
}

@article{Hammarling1982,
  author  = {Hammarling, S. J.},
  title   = {Numerical Solution of the Stable, Non-negative Definite {L}yapunov Equation},
  journal = {IMA Journal of Numerical Analysis},
  volume  = {2},
  number  = {3},
  pages   = {303--323},
  year    = {1982},
  doi     = {10.1093/imanum/2.3.303}
}

@article{Maass2002,
  author = {Maass, Wolfgang and Natschl{\"a}ger, Thomas and Markram, Henry},
  title = {Real-Time Computing Without Stable States: A New Framework for Neural Computation Based on Perturbations},
  journal = {Neural Computation}, volume = {14}, pages = {2531--2560}, year = {2002}}

@article{Mujal2021,
  author = {Mujal, Pere and Mart{\'\i}nez-Pe{\~n}a, Rodrigo and Nokkala, Johannes and Garc{\'\i}a-Beni, Jorge and Giorgi, Gian Luca and Soriano, Miguel C. and Zambrini, Roberta},
  title = {Opportunities in Quantum Reservoir Computing and Extreme Learning Machines},
  journal = {Advanced Quantum Technologies}, volume = {4}, pages = {2100027}, year = {2021}}

@misc{Tariq2026,
  author = {Tariq, Shehbaz and Talha, Muhammad and Ali, Arshid and Diyan, Muhammad and Chatzinotas, Symeon},
  title = {Quantum Reservoir Computing: Recent Advances and Future Directions},
  note = {arXiv:2607.18552}, year = {2026}}

@article{Senanian2024,
  author = {Senanian, Alen and Prabhu, Sridhar and Kremenetski, Vladimir and Roy, Saswata and Cao, Yingkang and Kline, Jeremy and Onodera, Tatsuhiro and Wright, Logan G. and Wu, Xiaodi and Fatemi, Valla and McMahon, Peter L.},
  title = {Microwave Signal Processing Using an Analog Quantum Reservoir Computer},
  journal = {Nature Communications}, volume = {15}, pages = {7490}, year = {2024}}

@article{Paparelle2026,
  author = {Paparelle, Iris and Henaff, Johan and Garc{\'\i}a-Beni, Jorge and Gillet, {\'E}milie and Montesinos, Daniel and Giorgi, Gian Luca and Soriano, Miguel C. and Zambrini, Roberta and Parigi, Valentina},
  title = {Experimental Memory Control in Continuous-Variable Optical Quantum Reservoir Computing},
  journal = {Nature Photonics}, volume = {20}, pages = {413--420}, year = {2026}}

@misc{Schutte2025,
  author = {Sch{\"u}tte, Nils-Erik and G{\"o}tting, Niclas and M{\"u}ntinga, Hauke and List, Meike and Brunner, Daniel and Gies, Christopher},
  title = {Expressivity of Quantum Reservoir Computers},
  note = {arXiv:2501.15528}, year = {2025}}

@misc{Saito2025,
  author = {Saito, Yohei},
  title = {Asymptotic Evaluation of the Information Processing Capacity in Reservoir Computing},
  note = {arXiv:2502.15769}, year = {2025}}

@misc{RamachandranMassar2026,
  author = {Ramachandran, Rahul Uma and Massar, Serge},
  title = {Information Processing Capacity of Stationary Physical Systems: Theory, Data-Efficient Estimation Methods, and Photonic Demonstration},
  note = {arXiv:2605.19152}, year = {2026}}

@misc{Kotoku2026,
  author = {Kotoku, Shun and Mart{\'\i}nez-Pe{\~n}a, Rodrigo and Mihana, Takatomo and K{\"o}ster, Felix and Nokkala, Johannes and Jaurigue, Lina and Horisaki, Ryoichi and R{\"o}hm, Andr{\'e}},
  title = {Reconstructing the Information Processing Capacity of Physical Systems from Noisy Observations},
  note = {arXiv:2609.11268}, year = {2026}}

@misc{Benavoli2026,
  author = {Benavoli, Alessio and Binder, Felix and Chen, Cangxiong},
  title = {Efficiently and Reliably Measuring Information Processing Capacity in Dynamical Systems via Kernels},
  note = {arXiv:2610.03281}, year = {2026}}

@misc{CaoXiaLi2026,
  author = {Cao, Shuaifan and Xia, Wei and Li, Xiaopeng},
  title = {Theory of the Edge-of-Chaos Advantage in Quantum Reservoir Computing},
  note = {arXiv:2610.05213}, year = {2026}}

@misc{CaoGong2026,
  author = {Cao, Jiande and Gong, Rui-Yang and Lin, Zhongjin and Zeng, Yexiong and Xiang, Ze-Liang},
  title = {{L}iouvillian Response for Temporal Information in Quantum Reservoir Computing},
  note = {arXiv:2609.23429}, year = {2026}}

@misc{Nokkala2026,
  author = {Nokkala, Johannes and Centrone, Federico and Arzani, Francesco},
  title = {A Hidden Bottleneck in Classical and Quantum Linear Reservoir Computing},
  note = {arXiv:2605.29071}, year = {2026}}

@misc{Soh2026,
  author = {Soh, Daniel},
  title = {A Charge Selection Rule Fixes What a Squeezed-Light Reservoir Computer Can Compute and Afford},
  note = {arXiv:2608.19668}, year = {2026}}

@article{Polloreno2025,
  author = {Polloreno, Anthony M.},
  title = {Restrictions on Physical Stochastic Reservoir Computers},
  journal = {Physical Review Applied}, volume = {24}, pages = {014031}, year = {2025}}

@article{Mujal2023,
  author = {Mujal, Pere and Mart{\'\i}nez-Pe{\~n}a, Rodrigo and Giorgi, Gian Luca and Soriano, Miguel C. and Zambrini, Roberta},
  title = {Time-Series Quantum Reservoir Computing with Weak and Projective Measurements},
  journal = {npj Quantum Information}, volume = {9}, pages = {16}, year = {2023}}

@article{Grigoryeva2018,
  author  = {Grigoryeva, Lyudmila and Ortega, Juan-Pablo},
  title   = {Universal discrete-time reservoir computers with stochastic inputs and linear readouts using non-homogeneous state-affine systems},
  journal = {J. Mach. Learn. Res.},
  volume  = {19},
  number  = {24},
  pages   = {1--40},
  year    = {2018},
  url     = {https://jmlr.org/papers/v19/18-020.html}
}

@article{Tanaka2019,
  author = {Tanaka, Gouhei and Yamane, Toshiyuki and H{\'e}roux, Jean Benoit and Nakane, Ryosho and Kanazawa, Naoki and Takeda, Seiji and Numata, Hidetoshi and Nakano, Daiju and Hirose, Akira},
  title = {Recent Advances in Physical Reservoir Computing: A Review},
  journal = {Neural Networks}, volume = {115}, pages = {100--123}, year = {2019}}

@article{Markovic2020,
  author = {Markovi{\'c}, Danijela and Grollier, Julie},
  title = {Quantum Neuromorphic Computing},
  journal = {Applied Physics Letters}, volume = {117}, pages = {150501}, year = {2020}}

@book{Hastie2009,
  author    = {Hastie, Trevor and Tibshirani, Robert and Friedman, Jerome},
  title     = {The Elements of Statistical Learning},
  edition   = {2nd},
  publisher = {Springer},
  address   = {New York},
  year      = {2009}
}

@article{Penrose1956,
  author  = {Penrose, Roger},
  title   = {On best approximate solutions of linear matrix equations},
  journal = {Mathematical Proceedings of the Cambridge Philosophical Society},
  volume  = {52},
  number  = {1},
  pages   = {17--19},
  year    = {1956}
}

@article{White2004,
  author  = {White, Olivia L. and Lee, Daniel D. and Sompolinsky, Haim},
  title   = {Short-Term Memory in Orthogonal Neural Networks},
  journal = {Phys. Rev. Lett.},
  volume  = {92},
  number  = {14},
  pages   = {148102},
  year    = {2004},
  doi     = {10.1103/PhysRevLett.92.148102}
}

@article{Gonon2020,
  author  = {Gonon, Lukas and Grigoryeva, Lyudmila and Ortega, Juan-Pablo},
  title   = {Memory and forecasting capacities of nonlinear recurrent networks},
  journal = {Physica D},
  volume  = {414},
  pages   = {132721},
  year    = {2020},
  doi     = {10.1016/j.physd.2020.132721}
}

@article{Ballarin2024,
  author  = {Ballarin, Giovanni and Grigoryeva, Lyudmila and Ortega, Juan-Pablo},
  title   = {Memory of recurrent networks: Do we compute it right?},
  journal = {J. Mach. Learn. Res.},
  volume  = {25},
  number  = {243},
  pages   = {1--38},
  year    = {2024},
  url     = {https://jmlr.org/papers/v25/23-0568.html}
}

@article{Koster2020,
  author  = {K{\"o}ster, Felix and Ehlert, Dominik and L{\"u}dge, Kathy},
  title   = {Limitations of the Recall Capabilities in Delay-Based Reservoir Computing Systems},
  journal = {Cognitive Computation}, volume = {15}, number = {5}, pages = {1419--1426}, year = {2023},
  doi     = {10.1007/s12559-020-09733-5}}

@article{Goldmann2020,
  author  = {Goldmann, Mirko and K{\"o}ster, Felix and L{\"u}dge, Kathy and Yanchuk, Serhiy},
  title   = {Deep Time-Delay Reservoir Computing: Dynamics and Memory Capacity},
  journal = {Chaos}, volume = {30}, number = {9}, pages = {093124}, year = {2020},
  doi     = {10.1063/5.0017974}}

@article{Grigoryeva2015,
  author  = {Grigoryeva, Lyudmila and Henriques, Julie and Larger, Laurent and Ortega, Juan-Pablo},
  title   = {Optimal Nonlinear Information Processing Capacity in Delay-Based Reservoir Computers},
  journal = {Scientific Reports}, volume = {5}, pages = {12858}, year = {2015},
  doi     = {10.1038/srep12858}}

@misc{Wang2026,
  author = {Wang, Ce},
  title  = {Emergent Recursive Kernels in Quantum Reservoir Computing},
  note   = {arXiv:2610.34430}, year = {2026}}

@article{BucaProsen2012,
  author  = {Bu{\v{c}}a, Berislav and Prosen, Toma{\v{z}}},
  title   = {A Note on Symmetry Reductions of the {L}indblad Equation: Transport in Constrained Open Spin Chains},
  journal = {New Journal of Physics}, volume = {14}, pages = {073007}, year = {2012}}

@article{AlbertJiang2014,
  author  = {Albert, Victor V. and Jiang, Liang},
  title   = {Symmetries and Conserved Quantities in {L}indblad Master Equations},
  journal = {Physical Review A}, volume = {89}, pages = {022118}, year = {2014}}

@article{SaadSchultz1986,
  author  = {Saad, Youcef and Schultz, Martin H.},
  title   = {{GMRES}: A Generalized Minimal Residual Algorithm for Solving Nonsymmetric Linear Systems},
  journal = {SIAM J. Sci. Stat. Comput.},
  volume  = {7}, number = {3}, pages = {856--869}, year = {1986},
  doi     = {10.1137/0907058}}

@misc{Peng2026,
  author = {Peng, Yang},
  title  = {Task-Resolved {F}isher Spectroscopy for Quantum Reservoir Computing},
  note   = {arXiv:2609.29570}, year = {2026}}

@misc{Li2026,
  author = {Li, Haochen Jay and Xiong, Weijie and Chotibut, Thiparat and Thanasilp, Supanut and Berk, Graeme D. and Tacchino, Francesco and Thompson, Jayne and Gu, Mile and Suzuki, Yudai},
  title  = {Learning Capacity of Noisy Quantum Temporal Processors},
  note   = {arXiv:2612.07737}, year = {2026}}

@article{GrigoryevaOrtega2018,
  author  = {Grigoryeva, Lyudmila and Ortega, Juan-Pablo},
  title   = {Echo State Networks Are Universal},
  journal = {Neural Networks}, volume = {108}, pages = {495--508}, year = {2018},
  doi     = {10.1016/j.neunet.2018.08.025}}

@article{Carles2026,
	title = {Experimental quantum reservoir computing with a circuit-quantum-electrodynamics system},
	volume = {25},
	doi = {10.1103/fmm7-3qm9},
	number = {5},
	urldate = {2026-05-18},
	journal = {Physical Review Applied},
	author = {Carles, B. and Dudas, J. and Balembois, L. and Grollier, J. and Marković, D.},
	year = {2026},
	pages = {054005},

}

@misc{Sannia2025concentration,
  author = {Sannia, Antonio and Giorgi, Gian Luca and Zambrini, Roberta},
  title  = {Exponential Concentration and Symmetries in Quantum Reservoir Computing},
  note   = {arXiv:2505.10062}, year = {2025}}

@misc{KimBangKim2026,
  author = {Minwoo James Kim and Jeongho Bang and Taehyun Kim},
  title  = {The power of quantum reservoir computing},
  year   = {2026},
  note   = {arXiv:2611.38598}
}

@misc{Xia2026,
  author = {Wei Xia and Shuaifan Cao and Xingze Qiu and Xiaopeng Li},
  title  = {Quantum magic and non-commutativity as computational resources in quantum reservoir computing},
  year   = {2026},
  note   = {arXiv:2607.12035}
}

@misc{Kornjaca2024,
      title={Large-scale quantum reservoir learning with an analog quantum computer}, 
      author={Milan Kornjača and Hong-Ye Hu and Chen Zhao and Jonathan Wurtz and Phillip Weinberg and Majd Hamdan and Andrii Zhdanov and Sergio H. Cantu and Hengyun Zhou and Rodrigo Araiza Bravo and Kevin Bagnall and James I. Basham and Joseph Campo and Adam Choukri and Robert DeAngelo and Paige Frederick and David Haines and Julian Hammett and Ning Hsu and Ming-Guang Hu and Florian Huber and Paul Niklas Jepsen and Ningyuan Jia and Thomas Karolyshyn and Minho Kwon and John Long and Jonathan Lopatin and Alexander Lukin and Tommaso Macrì and Ognjen Marković and Luis A. Martínez-Martínez and Xianmei Meng and Evgeny Ostroumov and David Paquette and John Robinson and Pedro Sales Rodriguez and Anshuman Singh and Nandan Sinha and Henry Thoreen and Noel Wan and Daniel Waxman-Lenz and Tak Wong and Kai-Hsin Wu and Pedro L. S. Lopes and Yuval Boger and Nathan Gemelke and Takuya Kitagawa and Alexander Keesling and Xun Gao and Alexei Bylinskii and Susanne F. Yelin and Fangli Liu and Sheng-Tao Wang},
      year={2024},
      eprint={2407.02553},
      archivePrefix={arXiv},
      primaryClass={quant-ph},
      url={https://arxiv.org/abs/2407.02553}, 
}

@article{Hu2024NISQRC,
  author  = {Hu, Fangjun and Khan, Saeed A. and Bronn, Nicholas T. and Angelatos, Gerasimos and Rowlands, Graham E. and Ribeill, Guilhem J. and T{\"u}reci, Hakan E.},
  title   = {Overcoming the coherence time barrier in quantum machine learning on temporal data},
  journal = {Nat. Commun.}, volume = {15}, pages = {7491}, year = {2024},
  doi     = {10.1038/s41467-024-51162-7}}

@article{MartinezPena2023,
  author  = {Mart{\'\i}nez-Pe{\~n}a, Rodrigo and Nokkala, Johannes and Giorgi, Gian Luca and Zambrini, Roberta and Soriano, Miguel C.},
  title   = {Information Processing Capacity of Spin-Based Quantum Reservoir Computing Systems},
  journal = {Cognitive Computation}, volume = {15}, pages = {1440--1451}, year = {2023},
  doi     = {10.1007/s12559-020-09772-y}}

@article{Cindrak2025Krylov,
  author  = {{\v{C}}indrak, Saud and Jaurigue, Lina and L{\"u}dge, Kathy},
  title   = {Engineering Quantum Reservoirs through {K}rylov Complexity, Expressivity, and Observability},
  journal = {Physical Review Research}, volume = {7}, pages = {043190}, year = {2025},
  doi     = {10.1103/84f3-63mz}}

@article{Cindrak2025Observability,
  author  = {{\v{C}}indrak, Saud and L{\"u}dge, Kathy and Jaurigue, Lina},
  title   = {From {K}rylov Complexity to Observability: Capturing Phase Space Dimension with Applications in Quantum Reservoir Computing},
  journal = {Physical Review Research}, volume = {7}, pages = {L042039}, year = {2025},
  doi     = {10.1103/m9kq-wrln}}

@misc{ChenLIPC2026,
  author = {Chen, Jiaxuan and Nishioka, Daiki and Song, Yicheng and Iguchi, Ryo and Hikasa, Sota and Kitano, Hina and Hirose, Akira and Tsuchiya, Takashi},
  title  = {Local Information Processing Capacity: Anatomy of Computation in Neuromorphic Systems},
  note   = {arXiv:2611.05959}, year = {2026}}

@misc{ZhangSNAP2026,
  author = {Zhang, Lu-Fan and Wu, Yusen and Gao, Yong-Pan and Wang, Chuan},
  title  = {Task-Aligned Bosonic Quantum Reservoir Computing with {SNAP} Encoding},
  note   = {arXiv:2611.35726}, year = {2026}}

@misc{KeenanZambrini2026,
  author = {Keenan, Nathan and Zambrini, Roberta},
  title  = {Storage, Scrambling, and Loss of Information in Quantum Reservoir Computing},
  note   = {arXiv:2608.07677}, year = {2026}}

@misc{AbdallaRontani2026,
  author = {Abdalla, Mohab and Rontani, Damien},
  title  = {Organization of Computation in Reservoir Computing},
  note   = {arXiv:2607.17858}, year = {2026}}

@misc{WerlangValente2026,
  author = {Werlang, Thiago and Valente, Daniel},
  title  = {Thermally-Driven Quantum Reservoir Computing},
  note   = {arXiv:2611.07187}, year = {2026}}

@misc{ZhangYin2026,
  author = {Zhang, Da and Yin, Zhang-Qi},
  title  = {Dissipative Phase Transitions in Quantum Reservoir Computing},
  note   = {arXiv:2609.20345}, year = {2026}}

@article{Mujal2021JPC,
  author  = {Mujal, Pere and Nokkala, Johannes and Mart{\'\i}nez-Pe{\~n}a, Rodrigo and Giorgi, Gian Luca and Soriano, Miguel C. and Zambrini, Roberta},
  title   = {Analytical Evidence of Nonlinearity in Qubits and Continuous-Variable Quantum Reservoir Computing},
  journal = {Journal of Physics: Complexity}, volume = {2}, pages = {045008}, year = {2021},
  doi     = {10.1088/2632-072X/ac340e}}

@article{Govia2022,
  author  = {Govia, L. C. G. and Ribeill, G. J. and Rowlands, G. E. and Ohki, T. A.},
  title   = {Nonlinear Input Transformations Are Ubiquitous in Quantum Reservoir Computing},
  journal = {Neuromorphic Computing and Engineering}, volume = {2}, pages = {014008}, year = {2022},
  doi     = {10.1088/2634-4386/ac4fcd}}

@article{MartinezPenaOrtega2025,
  author  = {Mart{\'\i}nez-Pe{\~n}a, Rodrigo and Ortega, Juan-Pablo},
  title   = {Input-Dependence in Quantum Reservoir Computing},
  journal = {Physical Review E}, volume = {111}, pages = {065306}, year = {2025},
  doi     = {10.1103/3775-4hfd}}

@misc{JeanfavreCode2026,
  author       = {Jeanfavre, Maxime and Markovi{\'c}, Danijela and Haack, G{\'e}raldine},
  title = {{qrc-capacities}: companion code to ``{W}hat can a reservoir compute? {R}evealing computational structure from quantum dynamics''},
  year         = {2026}, version = {1.0.0},
  howpublished = {\url{https://github.com/maxjeanfavre/qrc-capacities}}}

\end{document}